\documentclass[
aps,
prd,
reprint,
superscriptaddress,
floatfix, dvipsnames
]{revtex4-2}

\usepackage[T1]{fontenc}
\usepackage{graphicx}
\usepackage{dcolumn}
\usepackage{bm}
\usepackage{amsmath}
\usepackage{amssymb}
\usepackage{mathtools}

\usepackage{ragged2e}
\usepackage{tabularx}
\usepackage{booktabs}
\usepackage{makecell}
\usepackage[table,dvipsnames]{xcolor}
\usepackage{enumitem}

\usepackage{hyperref}

\hypersetup{
    colorlinks=true,
    linkcolor=blue,
    citecolor=blue,
    urlcolor=blue
}

\usepackage{cleveref}
\usepackage{orcidlink}

\usepackage{xparse}
\usepackage{soul}

\NewDocumentCommand{\sotwo}{O{red}O{black}+m}
{%
    \begingroup
    \setulcolor{#1}%
    \setul{-.5ex}{.4pt}%
    \def\SOUL@uleverysyllable{%
        \rlap{%
            \color{#2}\the\SOUL@syllable
            \SOUL@setkern\SOUL@charkern}%
        \SOUL@ulunderline{%
            \phantom{\the\SOUL@syllable}}%
    }%
    \ul{#3}%
    \endgroup
}

\providecommand{\apj}{Astrophys. J.}
\providecommand{\apjl}{Astrophys. J. Lett.}

\providecommand{\mnras}{Mon. Not. R. Astron. Soc.}

\providecommand{\araa}{Annu. Rev. Astron. Astrophys.}

\begin{document}

\preprint{APS/123-QED}

\title{
Testing the viability of Rotating Teo Wormholes as a Source of Astrophysical Flares under-various Multi-Source Observations
}
 \author{Abhinav Jaguri \orcidlink{0009-0008-4197-6006}
}
\email{abhinav\_21134424002@hnbgu.edu.in}
\affiliation{Department of Physics, Hemvati Nandan Bahuguna Garhwal Central University, Srinagar Garhwal, Uttarakhand 246174, India}

 \author{Hemwati Nandan
\orcidlink{0000-0002-1183-4727}
}
\email{hnandan@associates.iucaa.in}
\affiliation{Department of Physics, Hemvati Nandan Bahuguna Garhwal Central University, Srinagar Garhwal, Uttarakhand 246174, India}
\affiliation{Center for Space Research, North-West University, Potchefstroom 2520, South Africa}

 \author{Pankaj Sheoran
 \orcidlink{0000-0001-8283-8744}}
\email{pankaj.sheoran@vit.ac.in}
\affiliation{Department of Physics, School of Advanced Sciences, Vellore Institute of Technology, Tiruvalam Rd, Katpadi, Vellore, Tamil Nadu 632014, India}

\author{Raid M Suleiman\orcidlink{0000-0003-1937-1189}}
\email{rsuleiman@cfa.harvard.edu}
\affiliation{Center for Astrophysics $|$ Harvard \& Smithsonian, Cambridge, MA 02138,  US.}

\author{Shanshan Rodriguez 
\orcidlink{0000-0003-2944-0424}}
\email{rodrigue14@grinnell.edu}
\affiliation{Physics Department, Grinnell College, Grinnell, IA 50112, US.}
\affiliation{Center for Astrophysics $|$ Harvard \& Smithsonian, Cambridge, MA 02138, US.}

\author{Leo Rodriguez
\orcidlink{0000-0003-4800-2921}}
\email{rodrigue15@grinnell.edu}
\affiliation{Physics Department, Grinnell College, Grinnell, IA 50112, US.}

\date{\today}

\begin{abstract}
 In this work, we investigate whether rotating Teo wormholes (TWHs) can power astrophysical flares. Unlike Kerr black holes, TWHs have an unbounded spin parameter. We consider energy extraction via magnetic reconnection (MR) in stable circular and plunging accretion flows.
We start by analyzing the underlying metric and show that the ADM mass (\(m_{\text{ADM}}\)) and far-field mass (\(M_\infty\)) are unequal for a rotating TWH, differing by \(\lambda \equiv M_\infty/m_{\text{ADM}}\). Thus, the dimensionless spin normalized by \(M_\infty\) is suppressed by \(1/\lambda^2\), which is critical for Kerr comparisons. We show that in stable accretion, the MR efficiency and extracted power can exceed those of a rotating black hole counterpart (say Kerr black hole) for certain WH parameters. However, for the plunging plasma case the maximum efficiency and extracted power occur at different radii. We also examine the radiative properties of Sgr A$^*$ and M87$^*$ using the relativistic thin-disk formalism; we find that the theoretically predicted bolometric luminosity of Sgr A$^*$ exceeds its observed quiescent luminosity by approximately a factor of $3600$, highlighting the limitation of the radiative accreting thin-disk approximation. We further compare the near-throat  extracted power using multi-source (i.e. Sgr A$^*$, M87$^*$, Cygnus X-1, PKS 2155-304 and 3C 279) observational benchmarks. To analyze the physical viability of the TWH, we derive a finite spin ceiling that depends on the background geometry. This ceiling follows from requiring that the integrated negative energy supporting the TWH does not exceed $m_{\rm ADM}$. Under this $m_{\rm ADM}$ energy condition, we find that the calculated MR power can account for typical Sgr A$^*$ flares across most parameter combinations. Under adopted plasma conditons, MR power constitutes ($0.22\%$-$1.35\%$) of observed bolometric luninosity $L_{\rm{bol}}$, while exceeding the max spectral luminosity $L_{\rm{max}}$ by factor $(1.5$-$94)$. In fact, $19$ out of $20$ parameter configurations we tested satisfy the energy limit when the magnetic field in the incoming plasma flow is $100\; G$. In contrast, the remaining observational benchmarks we consider require more energy than the MR can supply. For example, the M87$^*$ very high energy (VHE) flare would require an exotic-matter of about $5.6\times 10^4\; m_{\rm{ADM}}$ when $B_0=1G$. Hence, our results with the considered parameter space give an observationally constrained framework for testing rotating TWH as a potential source of astrophysical flares. This framework also helps in separating the energy extraction signature of rotating TWH from those of rotating black holes.
\end{abstract}
\newpage

\maketitle

\section{Introduction}\label{sec:Intro}
{ Most of the high-energy astrophysical phenomena (e.g. relativistic jets \cite{Mirabel:1999fy,Blandford:2001xy,2002Sci...295.1688K,Kino:2003gz,Nemmen_2012,Blandford:2018iot,Pasham:2022oee,Gottlieb:2023est,1988ApJ...332..678J}, rapid flares \cite{Baganoff:2001kw,Perna:2005tv,Shields:2008va,Trakhtenbrot:2019seb,vanVelzen:2021zsm}, quasi-periodic variability \cite{DiMatteo:1999qu,Psaltis:2000xu,Pappas:2012nt,Boos:2025dgb}, and luminous X-ray outbursts \cite{1986LNP...255..198T,1993SSRv...62..223L,1996ARA&A..34..607T,2006csxs.book.....L,Soderberg:2008uh,Troja:2022yya}) in cosmos are frequently associated with compact objects that are surrounded by magnetized plasma. In these types of astrophysical (accreting) systems, mostly the gravitational energy is transformed into radiation and the motion of plasma. Additionally, the rotation and the charge of a black hole is considered as an extra source of energy, as shown in \cite{Penrose:1971uk,Bekenstein:1973mi}. In this regard, in recent times, several mechanisms such as Blandford–Znajek mechanism \cite{Blandford1977}, magnetohydrodynamic versions of the Penrose process \cite{Komissarov2009}, and magnetic reconnection (MR) within the ergoregion \cite{Koide2012,ComissoAsenjo2021Reconnection}  have been proposed in order to better understand how energy is released and transported in the vicinity of rotating compact objects. However, all these mechanisms are different from one another in their physical descriptions and how the spacetime geometry, plasma motion and electromagnetic fields interacting with each other. In rotating compact objects, frame dragging influences the motion of nearby plasma and the configuration of magnetic fields \cite{Schroven:2018agz,Torres:2023cbx}. Also, in these rotating compact objects within ergoregion, negative-energy states are allowed and hence permit extraction of rotational energy \cite{Cardoso:2019rvt}. 

Among various existing energy-extraction mechanisms stated above, MR has gain a lot of interest in recent times in the context of compact objects \cite{2009ARA&A..47..291Z,Kagan:2014hea,Fraschetti:2016bpm,Beloborodov:2017njh,Ripperda:2020bpz,Ji:2022oyu,Khodadi:2022dff,Li:2023htz,Guo:2023ybt,Sironi:2025kgn} because of the fact that it provides the simplest direct way of converting the magnetic energy into the plasma energy. MR occurs when magnetic field lines of different orientations interact and change their connectivity. These interactions let magnetic energy to be converted into heating of the particles, bulk motion, and, under suitable conditions leads to non-thermal particle acceleration \cite{Sironi:2014jfa,Melzani:2014jsa,Guo:2015cua,Guo:2023ybt}. MR becomes specifically important in the context of accreting compact objects \cite{Beloborodov:2017njh,2020JPlPh..86f5301P}, where magnetic fields are continuously formed, transformed and amplified  because of the plasma flow. When compared with the standard Penrose process, MR will work in magnetized plasma and may used to understand high energetic outflows \cite{2020PhRvE.102c3202L,Sironi:2019sxv} which are not possible to explain by the earlier due to its limitations, as it can only extract rotational energy. Similar to the standard Penrose process for a rotating BH, MR within the ergoregion separate the plasma into two components: one that carries negative energy relative to the asymptotic observer and falls into the black hole and the other component (escaping one) carries positive energy which because of the conservation of the energy is more than the initial energy. However, this gain in energy comes not only at the expense of the black hole's rotational energy but is also boosted by the reconnection of the magnetic field \cite{ComissoAsenjo2018,ComissoAsenjo2021Reconnection}. Therefore, the efficiency of this process not only depends on the spin of the black hole but also on parameters such as plasma magnetization, reconnection-layer configuration, and orientation of the reconnecting magnetic field lines. It is worth noting here that, because of this extra dependence on these parameters MR process is not assumed to supersede every other energy extraction mechanism under all conditions. Hence, it needs a detailed comparison with other processes simultaneously, which is at present beyond the scope and aim of this work. Instead, MR may prove useful in astrophysically relevant magnetic environments, where it can be regarded as an efficient way of energizing the plasma in the vicinity of a BH \cite{ComissoAsenjo2018,Sironi:2019sxv}. At the same time the limitation of MR is that it does not account for the origin of the magnetic field for all aspects of angular-momentum transport in an accretion disk.

However, the importance of MR is supported by both theoretical modeling and numerical studies of relativistic plasmas \cite{Sironi:2025kgn,Kagan:2014hea,Melzani:2014jsa}. Studies like \cite{Melzani:2014jsa,Sironi2015,Guo:2015cua} using particle-in-cell simulations have shown that the relativistic MR can transfer a significant of amount of magnetic energy to the particles. Although the resulting particle distribution depends on plasma magnetization and other local conditions as well, as shown in \cite{Sironi2015,Guo:2015cua}. Recent studies like  \cite{Asenjo:2017gsv,Comisso:2018ark,ElMellah:2021tjo,Long:2024tws,Jaguri:2026yxx,Sultan:2026nrj} in curved spacetime have further shown that gravitation and rotation of compact objects both can influence the structure as well as the rate of the MR layer. Notably, Comisso and Asenjo in \cite{ComissoAsenjo2021Reconnection}, developed a novel mechanism for extracting the rotational energy of the Kerr BH via MR. It is important to note that the results obtained for Kerr BHs cannot be transferred directly to other spacetimes because the orbital structure, frame-dragging, ergoregion, and existence or absence of an event horizon can all change the conditions under which MR-driven energy extraction is possible. Motivated by this, MR is studied for various BH setups \cite{Jaguri:2026yxx}. These results further motivate the investigation of the MR in alternative compact-object geometries \cite{Sironi:2025kgn,Uzdensky:2015kwa}. Therefore, a systematic analysis is needed for the specific spacetime geometry as well as the physical properties of the surrounding plasma. 

Also, in recent times very-long-baseline interferometry (VLBI) provides a new test bed for testing gravity in its extreme form in the close vicinity of compact objects \cite{Ayzenberg:2023hfw,2025GReGr..57...98T}. For example, the direct images of BHs M87$^*$ \cite{EventHorizonTelescope:2019dse} and Sgr A$^*$ \cite{EventHorizonTelescope:2022wkp} provide us with valuable information regarding the emission and structure of these BHs on the scales equivalent to those associated with these central objects. In addition to these observations, related polarimetric measurements of these objects provide important information regarding the magnetic field structure of the emitting plasma in the close proximity of these massive compact objects \cite{1988ApJ...332..678J,2014JKAS...47...15T}. But it is important to note here that observation of a ring or brightness dip, by itself, is not sufficient/unique signature of an event horizon \cite{Cardoso:2019rvt,Vincent:2020dij,Solodukhin:2025opw}. This is because these observations are strongly affected by factors like spacetime geometry, plasma dynamics, magnetic and electric fields, and radiative transfer effects \cite{Qiu:2022fzl}. As a result, these horizon-scale observations motivate the study of other compact object models like WHs \cite{Damour:2007ap,Lemos:2008cv,Nandi:2016uzg,Mazza:2021rgq,Bambi:2025wjx}. But this motivation is not sufficient alone; it also stresses the need to find the measurable differences between the various competing descriptions. Instead of considering any single image, it establishes the nature of these massive compact central objects.  

Hence, WHs are considered as one of the theoretical alternatives to be considered for the study of compact-object spacetimes. A WH is defined as the geometry in which the two regions of the spacetime are connected via a throat. A rotating WH model was first provided by Teo \cite{Teo1998} and used extensively for studying how the rotation and frame dragging in the vicinity of this traversable geometry affect the motion of massive and massless objects \cite{Tsukamoto:2014swa,Tsukamoto:2015hta,Abdulxamidov:2022ofi,Jusufi:2018kry,Jusufi:2017mav,Ono:2018ybw,Kumar:2023wfp}. Teo WH (TWH) is described by the following: a shape function, a function controlling the circumferential geometry and a function related to the rotation of the WH describing the frame-dragging effect. For a rotating TWH the ergoregion also occurs depending on the adopted functions and the corresponding parameter values. These properties collectively make the TWH important for the role of its geometry in the study of the plasma energetics. It is also important to note for the reader that a WH is considered here as a theoretical model of a compact object alternative to the BHs and not as an established astrophysical compact object. Its physical possibility and compatibility with the observations solely depend on the specific geometry and on the matter or the fields necessary to support it.

Further note that the absence of an event horizon is the property distinguishing a WH from a BH, but it does not directly imply that every process in the vicinity of a WH will be more efficient than its BH counterpart. Frame dragging in the rotating TWH also possibly affects the orbital motion of the plasma and local energy measured by different observers \cite{Kumar:2023wfp,Angelov:2025fkh,Angelov:2026nfx}. It is well established that if an ergoregion exists, one can find the negative-energy states under appropriate conditions \cite{PhysRevD.29.2712}. All these features together motivate the study of MR in the purlieus of rotating WHs. However, the existence of a throat in WHs does not by itself confirm bidirectional plasma flow, MR on opposite sides of the throat, or the extraction of WH rotational energy. All these types of outcomes depend on various aspects like global magnetic field configuration, plasma supply, the location of MR and conditions imposed on the plasma flow (as discussed in detail in this work). Considering these various aspects, a relevant question is therefore whether the geometry of a rotating WH allows energy extraction conditions to be satisfied. If yes, then how does the resulting efficiency compare with that obtained in Kerr BH under similar assumptions?

For this comparison, the structure of orbiting plasma in the close proximity of a rotating WH is important to investigate. In an accretion flow, there are regions where matter moves in approximately stable circular orbits and regions where the plasma flow becomes plunging and moves inward at faster rates \cite{Wang:2025pqh,Zeng:2025vjt}. It is presented in various studies that stable circular motion provides useful information regarding the orbital energy and angular momentum of the plasma \cite{Bisnovatyi-Kogan:2017kii,Pugliese:2021ivl,Atamurotov:2021imh,Briozzo:2022mgg,Uktamov:2024zmj}, whereas the plunging region can show different velocities, densities and magnetic field configurations \cite{Beckwith:2007sr,Ozel:2021ayr,Chen2024}. Switching from one configuration to another (i.e. from stable circular motion to the plunging region) depends on the metric of the compact object taken into consideration and on the parameters specifying the spacetime. It is shown in \cite{Shen:2024sdr,Kopacek:2024pfd} for the Kerr BH that the innermost stable circular orbit (ISCO) helps differentiate stable circular motion from the inward plunge. While for a rotating WH case, the corresponding orbital structure should be determined from its metric. Here, the throat, ergoregion and the radii of the particular circular orbit may introduce additional geometric effects. Therefore, comparing the MR in a stable orbit and in the plunging-flow region of plasma for rotating WH case can help us determine whether the efficiency of the plasma energization is completely controlled by the local magnetic conditions or is strongly affected by the spacetime.

Another important definition of MR that supported energy extraction should also consider the plasma magnetization \cite{Yamada:2016pop,ComissoAsenjo2021Reconnection}. Because it measures the magnetic energy relative to the plasma enthalpy. It also helps to describe the regime in which the magnetic stress can accelerate the plasma efficiently. In relativistic models like \cite{ComissoAsenjo2021Reconnection}, it is shown that the energy of the escaping plasma and the energy of the inflowing or decelerating components depend upon quantities like magnetization, the reconnection outflow speed, orientation of the magnetic field and the local properties of the spacetime. The extraction of rotational energy in this case considers two important components besides the large local outflow speed: the energy conservation must allow one of the components to carry negative energy with it to an asymptotic observer, while the second component escapes to infinity with greater energy than the incoming plasma. Also, for the reason that a high energy gain per unit enthalpy does not necessarily lead to high total power, the efficiency and power of MR process should be evaluated separately. The total power also depends on the following: (a) how much plasma is processed by the reconnection layer and (b) the rate with which energy is supplied. These components also become important when a WH MR is compared with other compact object models such as BHs.

The main motivation for this work, among others, comes from recent observations of various compact objects. For example, the works on (a) BH M87$^*$ (which is the source of a high-energy relativistic jet) horizon-scale emission \cite{Blandford:2018iot} and polarization measurements give valuable insight into the magnetized plasma in its close proximity \cite{Moscibrodzka:2017gdx,EventHorizonTelescope:2021srq,EventHorizonTelescope:2023gtd}. (b) The work on Sgr A$^*$ \cite{2024ApJ...964L..25E}, which is the nearest supermassive BH and whose emission profile varies over a wide range of time scales \cite{Chan:2014nsa}, makes it an important candidate to study the dynamics of hot accelerating plasma. (c) Also, as shown in \cite{Remillard:2006fc}, Cygnus X-1, which is a stellar-mass BH binary system, is an interesting system because its X-ray emission and relativistic outflows are associated with the accretion onto a compact object and hence offers a complementary view of accretion and energy transport at a different mass scale. (d) Another interesting source to consider is blazars, which show rapid and sometimes intense variability across the electromagnetic spectrum. This motivates theoretical models involving magnetic energy dissipation and particle acceleration in relativistic jets \cite{1978bllo.conf..328B,2013MNRAS.431..355G}. Further, all these sources are compelling to investigate in the context of MR also because they differ in mass, accretion state, and magnetic environment in their surroundings and emission processes. But one should also need to be cautious while studying these systems because they cannot be studied solely for the direct evidence of WHs or as proof that MR is responsible for every flare or outflow \cite{Sironi:2015eoa,Ripperda:2021zpn}. Instead, these systems explain the various phenomena that theoretical models of magnetised compact object environments aim to explain. The comparison between the WH and BH models also becomes important and relevant in context, when one wants to understand how their calculated dynamics or energy output could lead to different observational outcomes \cite{Peng:2021osd,Ye:2023xyv,Chen:2024tss}.

MR has been studied extensively in the context of BHs in GR and alternative theories of gravity (see, e.g., \cite{Jaguri:2026yxx} and references therein), but when it comes to compact objects other than BHs, there remains a significant theoretical gap in the sense as there is very limited literature. 

Together with the previously discussed astrophysical motivations, by the importance of studying compact objects beyond BHs, and by the prospect of testing the viability of rotating TWHs as a source of astrophysical flares, in this work we consider the rotating TWH and analyze the energetics of MR for stable and plunging plasma motion within a theoretically consistent framework. In doing so, we assess whether such wormholes can reproduce the conditions needed for astrophysical flares under various multi-source observations.

Additionally, we differentiate the geometric effects from the changes caused by the different plasma parameters. Without this differentiation, an apparent increase in the efficiency of MR could arise from various choices of magnetization, reconnection location or from the flow assumptions instead of the TWH geometry. We compare the rotating TWH MR with Kerr BH wherever neccessary because it highlights the important outcomes when the similar physical definition and comparable plasma assumptions are used in both cases. 
Hence, this study helps us to establish whether a rotating WH (in particular TWH) permits energy extraction via MR in the parameter range that differs from those of the Kerr BH, without presupposing any outcome from the latter.

Very recently, we noticed that Wang et al. \cite{Wang:2026ltm} studied energy extraction via magnetic reconnection in the Teo wormhole spacetime, focusing on circular orbits and the plunging region. Our analysis differs in scope and emphasis: we explore a different region of the parameter space and connect the reconnection process to multi-source astrophysical observations, with a detailed treatment of the observational signatures which is absent in the study of Wang et al.. Thus, the two studies are complementary rather than overlapping.

The organization of the work is as follows:
In Sec.~\ref{sec:level1} we investigate the properties of the metric relevant to plasma motion and find the conditions for which MR can produce the component with higher energy. We then study the energy extraction through the MR process in Sec.~\ref{Sec:MR} and analyze how it depends on the following: the rotation parameter of TWH, plasma magnetization, reconnection location and other parameters that enter the respective model. In particular, we analyze the distinction between the stable circular orbits and plunging plasma regions, as well as the role of the throat radius, the ergoregion and the orbital structure in the context of MR. Further, in Sec.~\ref{sec:PE} we study the extracted power and show how the available plasma supply impacts the overall output. We also numerically analyze the ratio of extracted power of rotating TWH with respect to the Kerr BH. To make this work more robust and impactful, in Sec.~\ref{sec:obs} we analyze our theoretical study through the lens of observations by considering various observational sources like BHs (M87$^*$ and Sgr A$^*$), BH binary (Cygnus X-1), and blazars (PKS 2155-304 and 3C 279) and try to constrain the rotating TWH parameters. Finally, in Sec.~\ref{sec:con} we conclude by highlighting our important results and discussing the future prospects of the study done in this work.
}

Throughout, we work in natural units where \( \hbar = c = G = 1 \), unless explicitly stated otherwise. We adopt a metric signature of \( (-,+,+,+) \), consistent with most modern relativistic and quantum field theoretic conventions. 

\section{Generalised Teo Wormhole}\label{sec:level1}
\subsection{Brief summary of TWH, the metric and its properties}
A rotating generalization of the static Morris-Thorne WH \cite{MorrisThorne1988} was first introduced by Teo \cite{Teo_1998} as follows: Start with the general stationary and axisymmetric spacetime, which by the work of Papapetrou and Carter \cite{Papapetrou:1966,Carter:1969zz,Carter:1970ea}, can be written as
\begin{equation}
ds^2 = g_{tt}dt^2 + 2g_{t\varphi}dtd\varphi + g_{\varphi\varphi}d\varphi^2 + g_{ij}dx^i dx^j ,
\label{eqn:papapetrou}
\end{equation}
where the indices $i,j=1,2$ run over the two remaining coordinates, and the metric is determined up to coordinate transformations of $(x^1,x^2)$. Using this freedom to write the metric in spherical polar coordinates by setting $g_{22}=g_{\varphi\varphi}/\sin^2 x^2$, Teo transformed it to the canonical form
\begin{equation}
ds^2 = -\mathcal{N}^2dt^2 + e^{\mu}dr^2 + r^2K^2\left[d\theta^2 + \sin^2\theta(d\varphi - \omega dt)^2\right],
\label{eqn:canonical}
\end{equation}
where the four gravitational potentials $\mathcal{N},\mu,K$ and $\omega$ depend on $(r,\theta)$ only. Here $\omega(r,\theta)$ is the angular velocity $d\varphi/dt$ acquired by a particle falling freely from infinity, giving rise to the dragging of inertial frames, $K(r,\theta)$ is a positive, non-decreasing function of $r$ determining the proper radial distance $R\equiv rK$.

Now, consider the $2\times2$ submatrix of the metric spanned by the Killing directions $\partial_t$ and $\partial_\varphi$,
\begin{equation}
G_{ab}\equiv
\begin{pmatrix}
g_{tt} & g_{t\varphi}\\
g_{t\varphi} & g_{\varphi\varphi}
\end{pmatrix},
\qquad a,b\in\{t,\varphi\},
\label{eqn:tphi-submatrix}
\end{equation}
whose determinant is
\begin{equation}
\det G = g_{tt}g_{\varphi\varphi}-g_{t\varphi}^2= -D^2,\quad \text{so}\quad D^2 = (\mathcal{N}Kr\sin\theta)^2
\label{eqn:D2}
\end{equation}
Here, the sign of $\det G$ determines the causal character of the $(t,\varphi)$ plane. When $\det G<0$ (i.e., $D^2>0$), the two eigenvalues of $G_{ab}$ have opposite signs. The plane is therefore nondegenerate and Lorentzian, containing one timelike and one spacelike direction. However, its nondegeneracy ensures that no null direction is associated with a degeneracy of the Killing-sector metric.
When $\det G=0$ (i.e.\ $D^2=0$) one eigenvalue vanishes and $G_{ab}$ is degenerate: there is then a nonzero null vector $v^a$ in the $(t,\varphi)$ plane, which is precisely a combination $\xi=\partial_t+\Omega\,\partial_\varphi$ of the two Killing fields, so $\xi$ becomes null. That degeneration is the defining property of a Killing horizon. Since $r,K,\sin\theta>0$ for $0<\theta<\pi$, it occurs exactly where $\mathcal{N}=0$. A traversable wormhole must therefore have $\mathcal{N}\neq0$ everywhere; the distinguished surface in that case is not a horizon but the throat, defined geometrically below.

Further, to cast this into a form suitable for describing a traversable wormhole, the shape function $b(r,\theta)$ was introduced as follows
\begin{equation}
\mu(r,\theta) = -\ln\left(1 - \frac{b(r,\theta)}{r}\right),
\label{eqn:shape}
\end{equation}
so that the metric reduces to the Morris-Thorne canonical metric in the $\lim.({\omega\to 0})$ (i.e. zero rotation) and spherical symmetry. The throat is defined geometrically as the surface of minimum areal radius $R$ along the proper radial direction, $\partial_l R=0$, and is located by the spatial potentials $\mu$ (equivalently $b$) and $K$; it is not the $\mathcal{N}=0$ locus, which is instead where a horizon would form. Requiring the throat, identified with the apparent singularity at $r=b$, to be free of curvature singularities forces $b_\theta=0$ there, so that the throat lies at a constant value of $r$, while embedding the constant-$(t,\theta)$ two-surface in a 3D Euclidean space gives the flare-out condition as
\begin{equation}
\left.\frac{d^2 r}{dz^2}\right|_{r=b} = \frac{b - b_r r}{2b^2} > 0 ,
\label{eqn:flareout}
\end{equation}
at the throat, ensuring the characteristic WH shape. Finally, imposing asymptotic flatness, i.e.\ $\mathcal{N}\to 1$, $b/r\to 0$, $K\to 1$ and $\omega\to 0$ as $r\to\infty$, with the $O(r^{-3})$ fall-off of $\omega$ identifying the total angular momentum of the WH, the canonical form of of a stationary, axisymmetric traversable WH reads as follows:
\begin{align}
\resizebox{\linewidth}{!}{$
    g_{\mu\nu} = \begin{pmatrix} 
-\mathcal{N}^2 + r^2 K^2 \omega^{2}\sin^2\theta & 0 & 0 & -r^2 K^2 \omega \sin^2\theta \\
0 & \frac{1}{1 - b(r)/r} & 0 & 0 \\
0 & 0 & r^2 K^2 & 0 \\
-r^2 K^2 \omega \sin^2\theta & 0 & 0 & r^2 K^2 \sin^2\theta 
\end{pmatrix}.$}
\label{eq:metric}
\end{align}

The above metric tensor in Eq.~(\ref{eq:metric}), describes a stationary, axisymmetric traversable WH with two asymptotically flat regions connected through a throat. The above WH is traversable if the lapse function $\mathcal{N}$ is finite and positive, implying the absence of a Killing horizon. On the other hand, the geometry of the throat is regulated by the shape function $b(r)$ and the radial and angular deformation encoded in $K$. Further, the rotational effects are described by the angular velocity function $\omega$, which can give rise to an ergoregion around the throat and is hence used for the energy extraction. However, as shown in \cite{Teo_1998}, these WHs generically violate the null energy condition (NEC) at the throat, although certain classes of geodesics can traverse the WH without encountering the matter violating the energy condition.

 We begin this work by considering this rotating TWH in Eq.~(\ref{eq:metric}).
The metric coordinates ranges from $t\in (-\infty,\infty)$, and $r\in(r_0,\infty) $,  $ \theta\in(0,\pi)$,  and  $\phi\in(0,2\pi)$. { The finite function $\mathcal{N}(r)$ ensures zero curvature singularities}.  The throat function $b(r)$ satisfies the flare-out condition at the throat to avoid any singularities, given as 

\begin{equation}
\left.\frac{\partial b(r)}{\partial \theta}\right|_{r=r_0}=0, \qquad
\left.\frac{\partial b(r)}{\partial r}\right|_{r=r_0}<1, \qquad
b(r)\leq r.
\end{equation}
If we meet the above regularity conditions, we are free to choose the metric parameters. This allows us to obtain a specific instance of the rotating Teo wormhole (WH). A common choice for these metric functions often found in the literature is \citep{Shaikh_2018}, for spin angular momentum, $J$ is as follows:

\begin{equation}
\begin{aligned}
     \mathcal{N}=&\exp\left[-\frac{r_{0}}{r}-\alpha_{p}\left(\frac{r_{0}}{r}\right)^{\delta_p}\right],\quad K=1\\
   &  \quad b(r)=r_{0}\left(\frac{r_{0}}{r}\right)^{\gamma_p},\qquad\omega^{\phi}=\frac{2J}{r^{3}},
\end{aligned} 
\label{parameters} 
\end{equation}
It is evident from Eq.~\ref{parameters} that as $r \rightarrow b(r)$, the throat location becomes $r_{th}=r_0$ i.e., regardless of the choice of gamma, the shape function remains $r_0$ , and the rotation parameter $J$ induces frame dragging, resulting in the formation of an ergoregion bounded by the Static Limit Surface (SLS) defined by ($g_{tt}=0$). For metric \eqref{eq:metric}, the SLS is determined by $   \mathcal{N}^2-\omega^2r^2K^2\sin^2\theta=0.$  Introducing the dimensionless parameter $a\equiv J/m_{\rm ADM}^{2}$ with $m_{\rm ADM}=r_{0}/2$, gives $J=a\,r_{0}^{2}/4$, and hence $\omega^{\phi}=2J/r^{3}=a\,r_{0}^{2}/2r^{3}$. Substituting the metric functions into the static limit condition in the equatorial plane $(\theta=\pi/2)$,  yields


\begin{figure*}[htbp]
\centering
{{\includegraphics[width=0.245\textwidth]{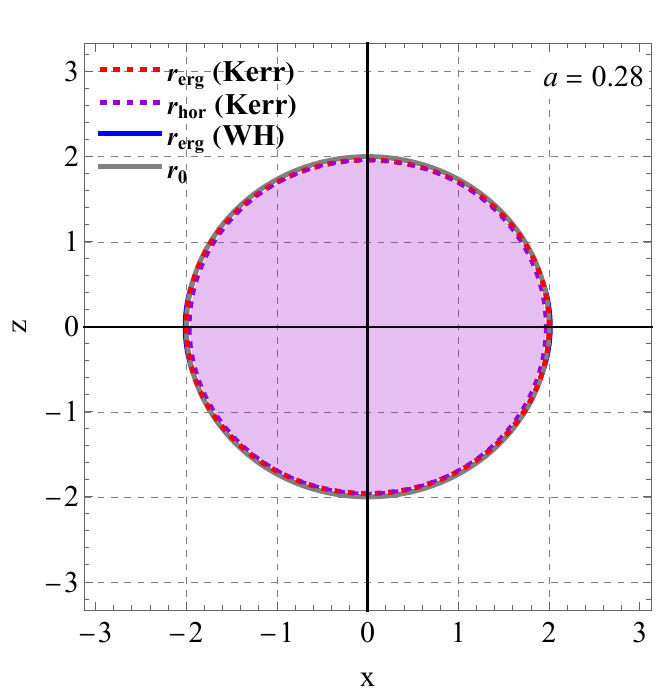}}}
{{\includegraphics[width=0.23\textwidth]{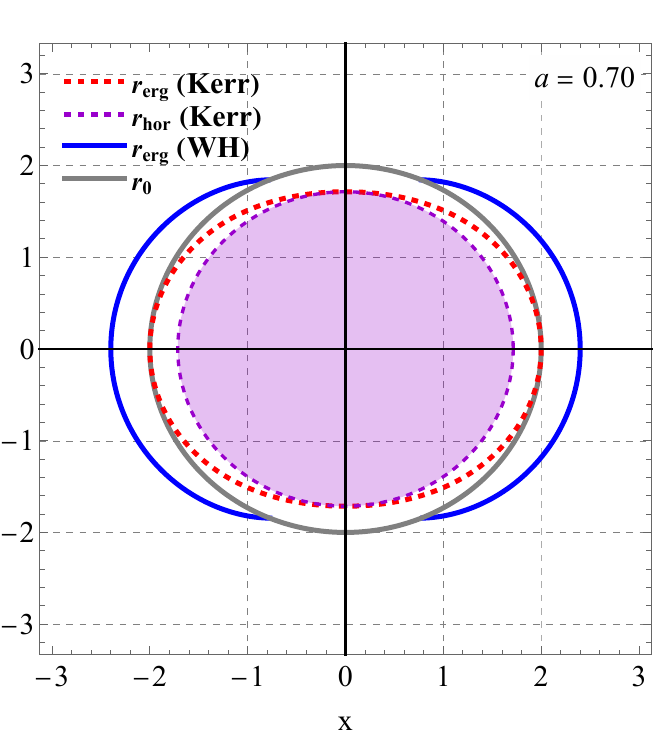}}}
{{\includegraphics[width=0.23\textwidth]{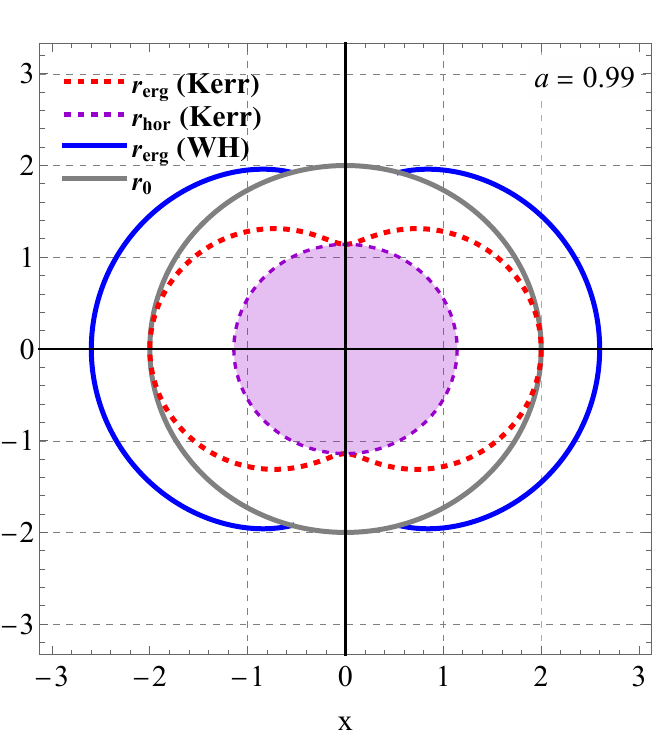}}}
{{\includegraphics[width=0.23\textwidth]{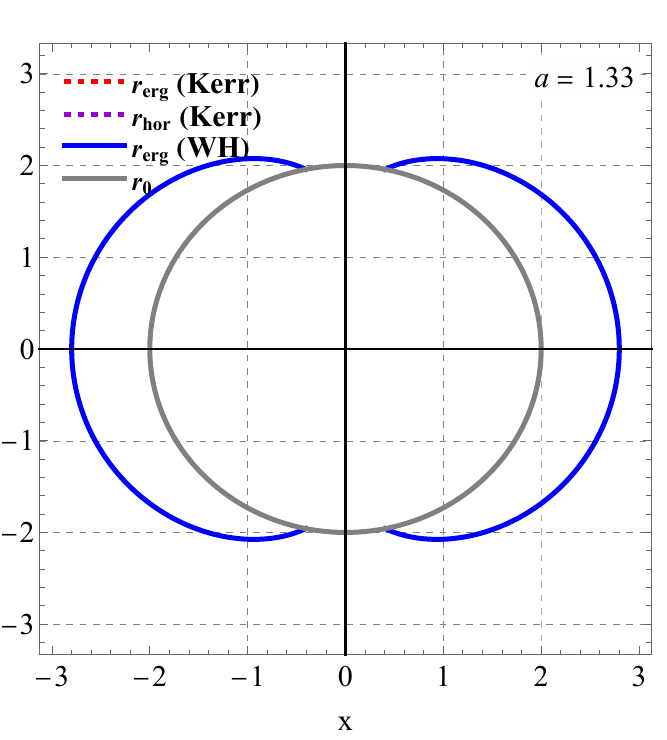}}}
\caption{
For parameters $\alpha _p= 1, \delta_p=3, \gamma_p=0$, the ergoregion plotted for WH as compared with the KBH for different spin parameter ($a=J/M^2$). The shaded red region is the KBH Horizon, which shrinks as the spin parameter increases and vanishes as $a\rightarrow1$. Throat by geometry doesn't shrink, and ergoregion extends far greater than its throat radius.}
\label{erg}
\end{figure*}


\begin{equation}
\exp\left[
-2\left(\frac{r_0}{r_{\rm SLS}}\right)
-
2\alpha_p
\left(\frac{r_0}{r_{\rm SLS}}\right)^{\delta_p}
\right]
-
\frac{a^2r_0^4}
     {4r_{\rm SLS}^4}
=0,
\label{eq:sls_equatorial}
\end{equation}

whose positive root determines the radius of the static limit surface. For parameters $(\alpha_{p}, \delta_{p},\gamma)=(1,3,0)$ SLS and throat, together with the Kerr counterparts, are shown in Fig.~\ref{erg}. Unlike KBH, the WH ergoregion does not extend to the poles as it exists between the critical angle $0<\theta_{c}\leq\pi/2$. Similarly, $\theta_{c}$ is calculated using the static limit condition at the throat. Table~\ref{tab:thresholds} characterizes spin thresholds associated with the structure of the ergoregion. The two entries in the third column are $\delta_{p}=1$ and $\delta_{p}=3$. $a_{\ast}$ arises twice over, from the double root of $\mathcal{N}$ at the throat and from the throat orbit becoming luminal; at $\alpha_{p}=1$, $\delta_{p}=3$ it coincides with $a_{c}$, since $a_{\ast}/a_{c}=\alpha_{p}\delta_{p}/3$.

\subsection{Mass of WH as seen by the Observer at \texorpdfstring{$\infty$}{infinity}}

In general relativity, the total mass-energy content of a spacetime as observed from spatial infinity is quantified by the $ADM$ mass \cite{Sheoran2018KerrModifiedGravity}. For asymptotically flat spacetimes\cite{wald1984general}, it is defined by:
\begin{equation}
    m_{\rm{ADM}} = \frac{1}{16\pi} \lim_{r \to \infty} \sum_{\mu,\nu=1}^{3} \int_{S} (\partial_\mu h_{\nu\mu} - \partial_\nu h_{\mu\mu}) \it{N}^\nu \, dS,
\end{equation}
where \( h_{\mu\nu} \) represents the induced spatial metric on a constant-time hypersurface $\it{\Sigma}$.  $S$ is a large coordinate sphere at fixed time, and $\it{N}^\nu$ is the unit normal to the surface.

The line element of the hypersurface is $\it \Sigma$ defined as:
\begin{equation}
    ds^2_\Sigma = \phi(r) dr^2 + r^2 \chi(r) (d\theta^2 + \sin^2\theta \, d\phi^2),
\end{equation}
{For $ b(r)   = r_0$ on the hypersurface, the coefficients of metric elements are:}
\begin{equation}
\begin{aligned}
 &  \quad \chi(r) = 1, \qquad \chi'(r) = 0,   \qquad  \phi(r) \equiv  (1 - \frac{r_0^{1+\gamma}}{r^{1+\gamma}} )^{-1}
\end{aligned} 
\end{equation}

{For the spherical symmetric spatial sector, the mass reduces to \cite{Shaikh_2018}:}
\begin{equation}
    \begin{aligned}
    m_{\rm{ADM}} &=\lim_{r \to \infty} \frac{1}{2} \left[ -r^2 \chi'(r) + r (\phi(r) - \chi(r)) \right] \\
    &= \lim_{r \to \infty} \frac{1}{2} \frac{r_0^{1+\gamma}}{r^\gamma} =
    \begin{cases}
    0, & \gamma>0,\\
    r_0/2, & \gamma=0,
  \end{cases}.   
\end{aligned}
\end{equation}

\begin{figure}[ht]
  \includegraphics[width=\columnwidth]{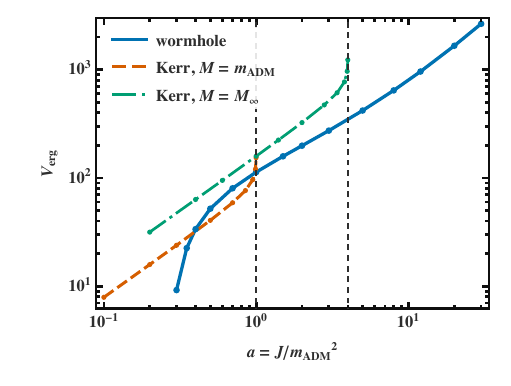}
  \caption{Proper volume of the ergoregion against spin, at $r_{0}=2$ (so $m_{\rm ADM}=1$), $\alpha_{p}=1$ and $\delta_{p}=3$ (so $M_{\infty}=2$); both axes are $\log_{10}$. Solid: the wormhole, growing as $a^{3/2}$ with no upper limit on $a$. Dashed and dot-dashed: KBHs of the same ADM mass and of the same far-field mass, whose walls sit at $a=1$ and $a=M_{\infty}^{2}=4$; both diverge logarithmically into them. The wormhole curve is not uniformly the highest; it leads the matched-ADM-mass curve only for $0.388\lesssim a\lesssim0.981$, and never leads the matched-far-field-mass curve at any spin sampled. What is unbounded is the range of $a$ itself.}
  \label{fig:ergovol}
\end{figure}

 If $m_{\rm{ADM}}=M$, the resulting throat radius is $r_0 = 2M$, which restricts our choice of $\gamma$ to $0$.Two inequivalent masses can be assigned to this spacetime. The $ADM$ mass, built from the spatial metric alone, is $m_{ \rm{ADM}}=r_{0}/2$. The far-field mass read from $g_{tt}$, equivalently the Komar mass, and the mass appearing in Kepler's third law at large $r$, is
\begin{equation}\label{eq:lambda}
\begin{aligned}
    M_{\infty}\equiv \rm{M_{Komar}}= &
  \begin{cases}
    r_{0}, & \delta_{p}>1,\\
    (1+\alpha_{p})\,r_{0}, & \delta_{p}=1,
  \end{cases}
  \\
  \\
  \lambda\equiv\frac{M_{\infty}}{m_{\rm ADM}}=&
  \begin{cases}
    2, & \delta_{p}>1,\\
    2(1+\alpha_{p}), & \delta_{p}=1.
  \end{cases}
\end{aligned}
\end{equation}
 {They differ because the stress tensor does not vanish: in the static sector the energy density is zero, $\rho=b'/8\pi r^2=0$ for $\gamma_p=0$, while the anisotropic pressures carry a $1/r^3$ tail. Rotation adds a negative energy density $\rho=-9J^2\sin^2\theta\,(r-r_0)/(8\pi r^7N^2)$, which vanishes at the throat and on the axis; its integral over the proper volume is the negative energy budgeted in Sec.~\ref{sec:obs}.} We normalize the dimensionless spin to the ADM mass, $a\equiv J/m_{\rm ADM}^{2}$, throughout. { However, if one instead normalizes the spin using the far-field mass, we define \(a_\infty \equiv J/M_\infty^2\). Because \(M_\infty = \lambda m_{\text{ADM}}\), these two parameters are related by \(a_\infty = a / \lambda^2\). Therefore, where a comparison with Kerr involves orbital dynamics, we must state explicitly which mass is matched to the Kerr spin parameter, since the dimensionless spin measured against \(M_\infty\) is smaller by a factor of \(\lambda^2\).}

\begin{table}[ht]
  \caption{Three spin thresholds, all organized by
    $\mathcal{N}_{0}=e^{-(1+\alpha_{p})}$.}
  \label{tab:thresholds}
  \centering

  \begin{tabular}{l c c l}
  \hline\hline
  & Value & at $\alpha_{p}=1$ & Meaning \\
  \hline
  $a_{c}$ & $2\mathcal{N}_{0}$ & $0.2707$ &
  \makecell[l]{Ergoregion exists; $\epsilon^{\infty}_{-}<0$ \\
  at the throat} \\[3pt]

  $a_{\ast}$ & $\tfrac23\alpha_{p}\delta_{p}\mathcal{N}_{0}$ 
  & $0.0902$ / $0.2707$ &
  \makecell[l]{Circular orbits reach the \\
  throat; $v_{K}(r_{0})=1$} \\[3pt]

  $a_{\ast\ast}$ & (numerical) & $0.134$ / $0.376$ &
  \makecell[l]{Outer photon orbit \\
  annihilates with the inner} \\
  \hline\hline
  \end{tabular}
\end{table}

\begin{table}[ht]
\caption{Circular-orbit structure and asymptotic mass at $r_{0}=2$ and $\alpha_{p}=1$ for different values of $\delta_{p}$ and spin parameter $a$. The symbol $\circ$ indicates the absence of the corresponding orbit.}
\label{tab:orbits}
\centering
\setlength{\tabcolsep}{8pt}
\renewcommand{\arraystretch}{1.33}

\begin{tabular}{cccccc}
\hline\hline
 & & \multicolumn{4}{c}{Spin parameter ($a$)} \\
\cline{3-6}
$\delta_{p}$ & Quantity & $0.0$ & $0.2$ & $0.5$ & $1.0$ \\
\hline

$1$
& $\begin{array}{c}
r_{\rm ph}\\
r_{\rm I}\\
M_{\infty}
\end{array}$
& $\begin{array}{c}
4.000\\8.000\\4
\end{array}$
& $\begin{array}{c}
\circ\\6.594\\4
\end{array}$
& $\begin{array}{c}
\circ\\\circ\\4
\end{array}$
& $\begin{array}{c}
\circ\\\circ\\4
\end{array}$ \\
\hline

$3$
& $\begin{array}{c}
r_{\rm ph}\\
r_{\rm I}\\
M_{\infty}
\end{array}$
& $\begin{array}{c}
3.727\\7.494\\2
\end{array}$
& $\begin{array}{c}
3.341\\6.864\\2
\end{array}$
& $\begin{array}{c}
\circ\\5.659\\2
\end{array}$
& $\begin{array}{c}
\circ\\\circ\\2
\end{array}$ \\
\hline\hline
\end{tabular}
\end{table}

\subsection{Innermost Stable Circular Orbit}\label{sec:Cons_Kin_Therm_Pro}
 To investigate dynamics of test mass near the TWH spacetime, we employed the Hamilton-Jacobi formalism, detailed derivation in Appendix .~\ref{app:HJ}. For the conserved quantities $\tilde{E}$ and $\tilde{L}$, the effective potential governing the test particle’s motion in the equatorial plane, as given in Eq.~(\ref{eqn: General effective potential equation}): General effective potential equation, simplifies to
\begin{equation}
   V_{eff}= \big(1-\frac{b(r)}{r}\big)\,\frac{\mathcal{Z}(r)}{\mathcal{N}^2}
\end{equation}
where $\mathcal{Z}(r)$ is defined as 
\begin{equation}
    \mathcal{\mathcal{Z}}(r)=  (\tilde{E}-\omega\tilde{L})^2
    -N^2\left(\mu^2+\frac{\mathcal{Q}}{r^2K^2}\right).
    \label{eqn:Z(r) effective potential}
\end{equation}

where the relation between the conserved specific energy $(\tilde{E})$ and specific angular momentum $(\tilde{L})$ in Eq.~\ref{eq:L_relation} is 

\begin{equation}
    \widetilde{L}=
    \frac{r^2(\Omega_K-\omega)}
    {\mathcal{N}^2+r^2\omega(\Omega_K-\omega)}
    \widetilde{E}.
    \label{eq:L_relation_Teo}
\end{equation}

For the test particle in the equatorial plane the three derivatives entering Eq.~(\ref{eqn:General Kepler velocity}) are $\partial_{r}g_{\phi\phi}=2r$, $\partial_{r}g_{t\phi}=2J/r^{2}$ and $\partial_{r}g_{tt}=-2\mathcal{N}\mathcal{N}'-16J^{2}/r^{5}$, so the discriminant collapses and
\begin{equation}
\begin{aligned}
      \Omega_{K}^{\pm}(r)=&-\frac{J}{r^{3}}
   \pm\frac{1}{r}\sqrt{\frac{9J^{2}}{r^{4}}+\mathcal{N}^{2}
   \Bigl[\frac{r_{0}}{r}+\alpha_{p}\delta_{p}
     \Bigl(\frac{r_{0}}{r}\Bigr)^{\delta_{p}}\Bigr]},
\end{aligned}
\end{equation}
with $+$ co-rotating. The same construction applied to Kerr returns $\Omega_{K}=\sqrt{M}/(r^{3/2}+a\sqrt{M})$. In Eq.~(\ref{eqn:Z(r) effective potential}), $\mu$ admits either $0$ or $1$, in the rest-mass normalization for massless and massive particles, respectively. The existence of an equatorial circular orbit for a test particle exterior to the  WH throat requires

\begin{table}[htbp]
\centering
\caption{Prograde $r_{\rm I}$ for $(r_0=2,\delta=6)$.
Symbols correspond to $(r_{\rm I}$, $\tilde{E}_{\rm{I}}$, $\tilde{L}_{\rm{I}})$ respectively. \newline
($\bullet$)  implies no stable prograde circular orbit exists.}
\label{tab:prograde_isco}
\setlength{\tabcolsep}{2pt} 
\resizebox{\columnwidth}{!}{
\begin{tabular}{|c|c|c|c|c|c|c|c|c|c|c|c|}
\hline
$\boldsymbol{\alpha_p \backslash a}$ & \textbf{0.0} & \textbf{0.1} & \textbf{0.2} & \textbf{0.3} & \textbf{0.4} & \textbf{0.5} & \textbf{0.6} & \textbf{0.7} & \textbf{0.8} & \textbf{0.9} & \textbf{1.0} \\
\hline\hline
\textbf{0.1} & \makecell{4.32 \\ 0.86 \\ 4.06} & \makecell{3.52 \\ 0.84 \\ 3.71} & \makecell{2.66 \\ 0.78 \\ 3.13} & $\bullet$ & $\bullet$ & $\bullet$ & $\bullet$ & $\bullet$ & $\bullet$ & $\bullet$ & $\bullet$ \\
\hline
\textbf{0.2} & \makecell{4.53 \\ 0.87 \\ 4.10} & \makecell{3.92 \\ 0.85 \\ 3.81} & \makecell{3.30 \\ 0.82 \\ 3.43} & \makecell{2.80 \\ 0.77 \\ 2.94} & \makecell{2.42 \\ 0.72 \\ 2.43} & $\bullet$ & $\bullet$ & $\bullet$ & $\bullet$ & $\bullet$ & $\bullet$ \\
\hline
\textbf{0.3} & \makecell{4.69 \\ 0.87 \\ 4.13} & \makecell{4.16 \\ 0.85 \\ 3.88} & \makecell{3.65 \\ 0.83 \\ 3.56} & \makecell{3.21 \\ 0.80 \\ 3.18} & \makecell{2.87 \\ 0.76 \\ 2.77} & \makecell{2.58 \\ 0.73 \\ 2.38} & $\bullet$ & $\bullet$ & $\bullet$ & $\bullet$ & $\bullet$ \\
\hline
\textbf{0.4} & \makecell{4.81 \\ 0.87 \\ 4.16} & \makecell{4.34 \\ 0.86 \\ 3.92} & \makecell{3.89 \\ 0.84 \\ 3.64} & \makecell{3.49 \\ 0.81 \\ 3.32} & \makecell{3.17 \\ 0.79 \\ 2.97} & \makecell{2.90 \\ 0.76 \\ 2.62} & \makecell{2.67 \\ 0.73 \\ 2.30} & \makecell{2.35 \\ 0.70 \\ 2.00} & $\bullet$ & $\bullet$ & $\bullet$ \\
\hline
\textbf{0.5} & \makecell{4.92 \\ 0.87 \\ 4.19} & \makecell{4.49 \\ 0.86 \\ 3.96} & \makecell{4.08 \\ 0.84 \\ 3.71} & \makecell{3.71 \\ 0.82 \\ 3.42} & \makecell{3.40 \\ 0.80 \\ 3.11} & \makecell{3.14 \\ 0.78 \\ 2.79} & \makecell{2.93 \\ 0.75 \\ 2.49} & \makecell{2.73 \\ 0.73 \\ 2.22} & \makecell{2.47 \\ 0.70 \\ 1.97} & $\bullet$ & $\bullet$ \\
\hline
\textbf{0.6} & \makecell{5.02 \\ 0.87 \\ 4.21} & \makecell{4.62 \\ 0.86 \\ 4.00} & \makecell{4.23 \\ 0.85 \\ 3.76} & \makecell{3.88 \\ 0.83 \\ 3.49} & \makecell{3.59 \\ 0.81 \\ 3.21} & \makecell{3.34 \\ 0.79 \\ 2.92} & \makecell{3.13 \\ 0.77 \\ 2.64} & \makecell{2.95 \\ 0.75 \\ 2.38} & \makecell{2.77 \\ 0.73 \\ 2.14} & $\bullet$ & $\bullet$ \\
\hline
\end{tabular}%
}
\end{table}

\begin{equation}
\left.
\begin{aligned}
V_{\rm eff}(r) &= 0,\\
\frac{\partial V_{\rm eff}(r)}{\partial r} &= 0,\\
\frac{\partial^2 V_{\rm eff}(r)}{\partial r^2} &= 0
\end{aligned}
\right\}
\quad \text{at } r=r_{\rm I}.
\label{eqn: Potentials condition for ISCO}
\end{equation}
Since throat function $b(r_0)=r_0$,  $V_{\rm{eff}}$ vanishes. However, it does not shows the inavilablity of circular orbit. Thus, to obtain circular orbit, the stablity condition changes to 
\begin{equation}
\left.
\begin{aligned}
\mathcal{Z}_{\rm eff}(r) &= 0,\\
\frac{\partial \mathcal{Z}_{\rm eff}(r)}{\partial r} &= 0,
\end{aligned}
\right\}
\quad \text{at } r=r_{\rm 0}.
\label{eqn: Potentials condition for ISCO at throat}
\end{equation}

Tables~\ref{tab:orbits} and ~\ref{tab:prograde_isco} illustrate the dependence of ISCO on the parameter $(\alpha_p, \delta_p)$; for $\delta_p=1,3$ for different spin $a$ and for $\delta_p=6$, increasing $\alpha_p$ at fixed spin parameter significantly modifies the location of the marginally stable orbit, respectively. Also, larger $\alpha_p$ allows circular orbits to persist up to larger $a$ values via shifting the boundary towards higher $a$ values.  At $\delta_{p}=1$ and $J=0$ the two radii are exactly $M_{\infty}$ and $2M_{\infty}$, against Schwarzschild's $3M$ and $6M$; both scale with the far-field mass, not with $m_{\rm ADM}$. 
The 4-velocity normalization imposes a constraint on the circular geodesics, requiring that the circular orbits exist only where $D=-g_{tt}-2\Omega_K g_{t\phi}-\Omega^{2}_Kg_{\phi\phi}$ is positive. Thus, when $D=-g_{tt}-2\Omega g_{t\phi}-\Omega^{2}g_{\phi\phi} =\mathcal{N}^{2}(1-v_{K}^{2})$ is positive and above a threshold spin $\partial_{r}\tilde E$ ceases to change sign, so that every circular orbit down to the throat is stable and no innermost one exists.   The threshold is $a_{\dagger}=0.267$ at $\delta_{p}=1$ and $0.661$ at $\delta_{p}=3$.

\noindent\small

\begin{figure*}
\centering
\begin{minipage}{0.5\linewidth}
\centering
\includegraphics[width=\linewidth]{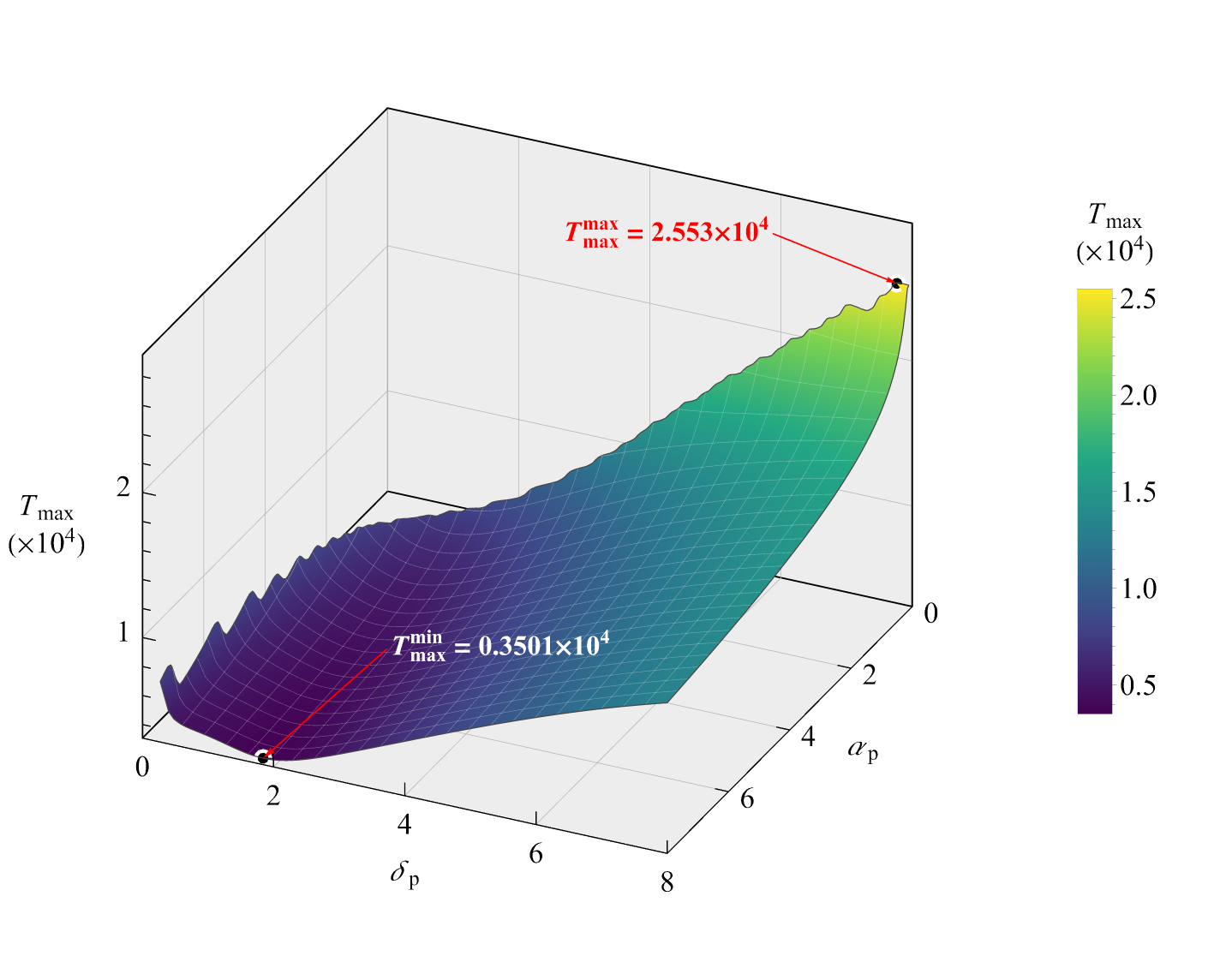}
\end{minipage}%
\begin{minipage}{0.5\linewidth}
\centering
\includegraphics[width=\linewidth]{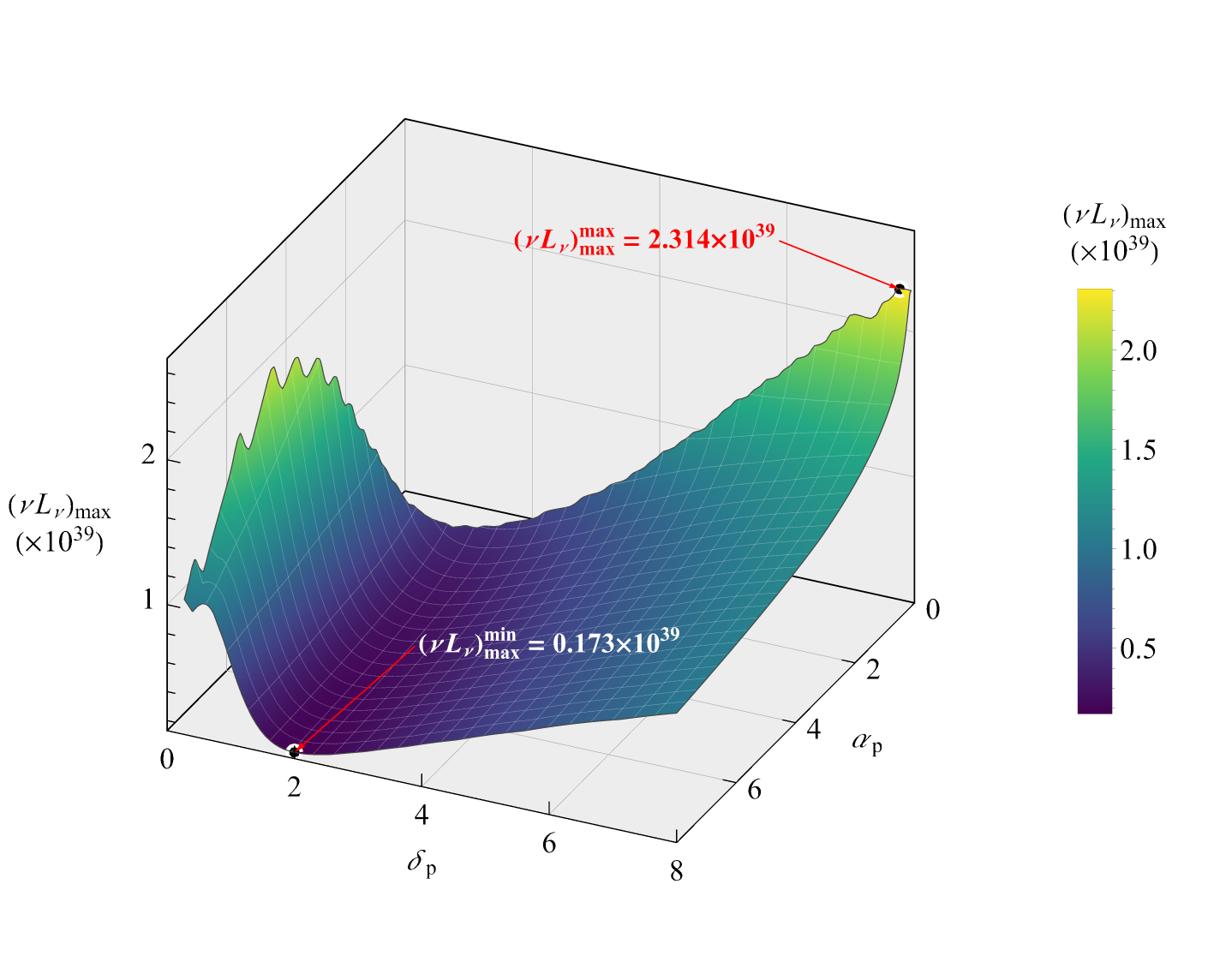}
\end{minipage}%
\newline
\begin{minipage}{0.49\linewidth}
\centering
\includegraphics[width=\linewidth]{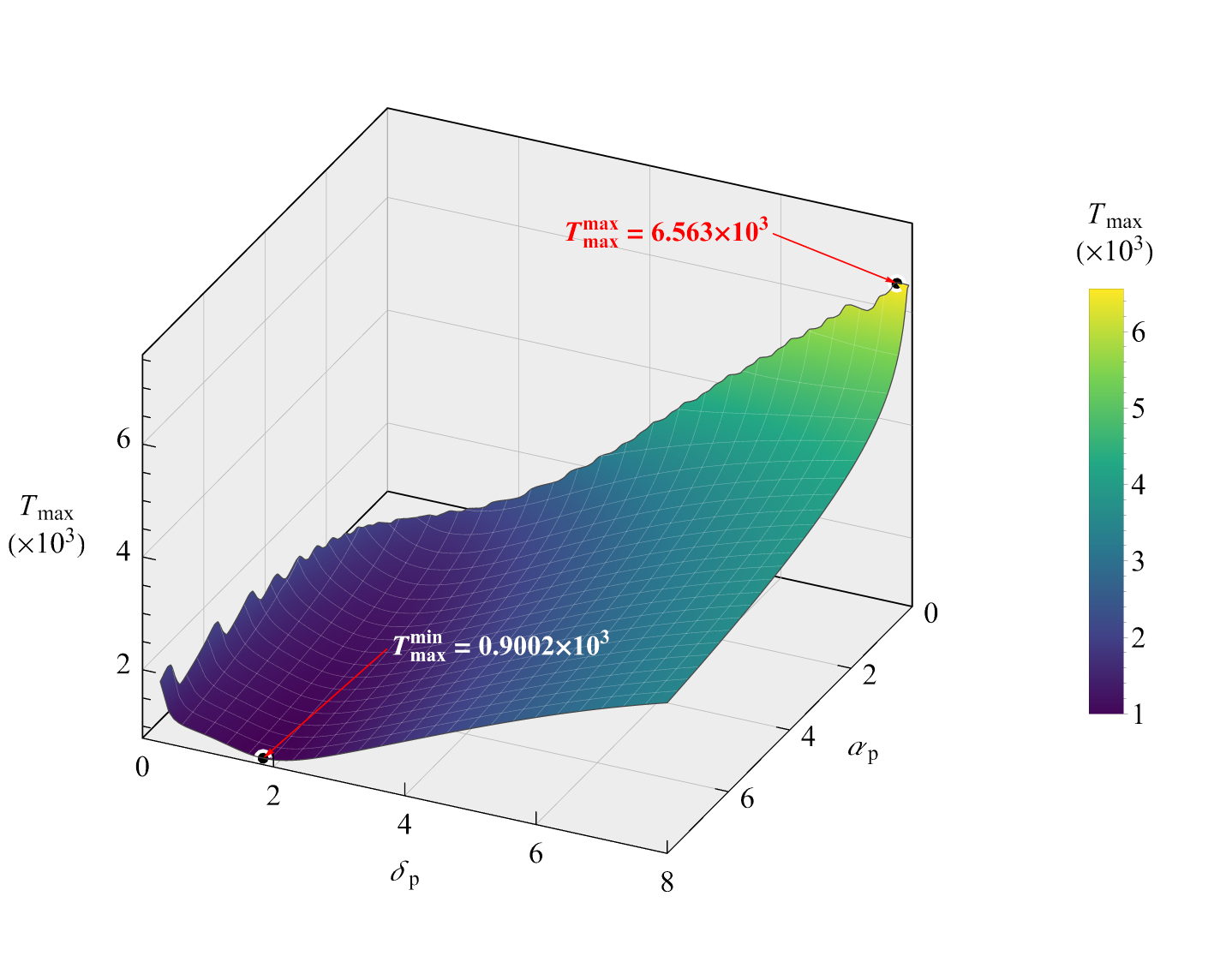}
\end{minipage}
\begin{minipage}{0.49\linewidth}
\centering
\includegraphics[width=\linewidth]{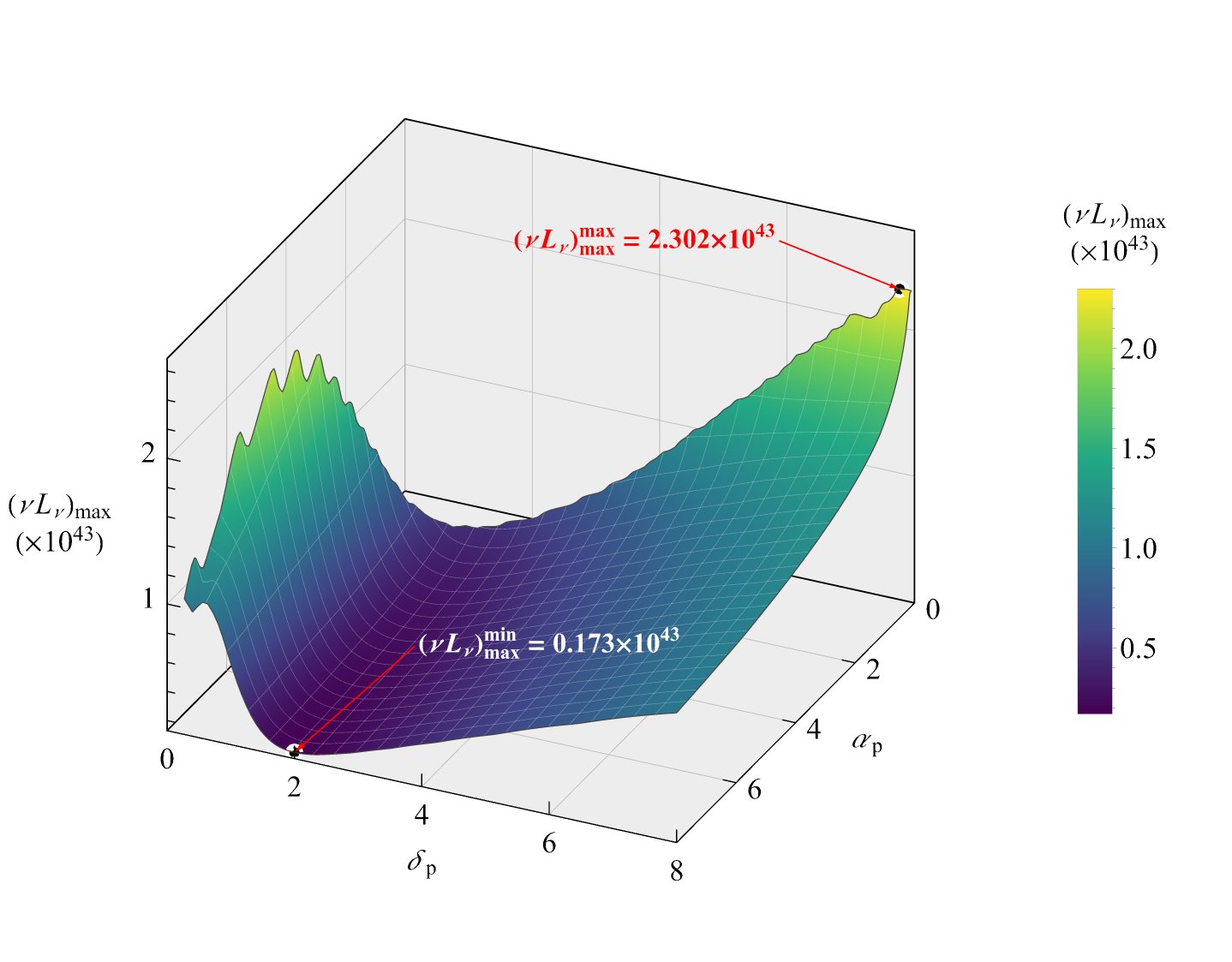}
\end{minipage}

\caption{\justifying Variation of the maximum disk temperature $T_{\max}$
and peak spectral luminosity $(\nu L_\nu)_{\max}$ with redshift parameters ($\alpha_p$,$\delta_p$).  First row corresponds to Sgr A* model ($M=4\times10^6 M_\odot$,
$\dot{M}=10^{-7} M_\odot\,{\rm yr}^{-1}$, $\theta_0=0^\circ$) and the second row corresponds to the $M_{87}$ model
($M=6.5\times10^9 M_\odot$,
$\dot{M}=10^{-3} M_\odot\,{\rm yr}^{-1}$, $\theta_0=0^\circ$) while the WH parameters$(a,r_0)=(0.99,2.0)$, and regions without an admissible ISCO are excluded.
}

\label{fig:Flux}
\end{figure*}

\subsection{Thermal Emission and Disk Luminosity}
The marginally stable circular orbits set the inner boundary for the stable thin accretion disk. In the relativistic thin-disk Harko model, the accreting matter is assumed to form a stationary, geometrically thin, radiatively efficient disk, and the accreting matter is an anisotropic fluid. The conservation of rest mass, $\nabla_{\mu}(\rho_0 U^{\mu})=0$, ensures that the time-averaged rate of rest mass accretion remains constant and independent of the radii coordinate. The mass accretion rate $\dot{M}$ is defined as

\begin{equation}
    \dot{M}\equiv -2 \pi \,\sqrt{-g}\, \Sigma \,U^r =\text{Constant}
    \label{eqn: Mdot Formula}
\end{equation}

where $\Sigma$ is the vertically integrated averaged surface density of the disk, and $U^r$ is the radial four velocity of the particles.For the circular geodesic relation, the determinant entering the Eq.~(\ref{eqn: Mdot Formula}) becomes

\begin{equation}
    \sqrt{-g(t,r,\phi)}= r\, \mathcal{N}(r) \left(\frac{r-b(r)}{r}\right)^{-1/2}
\end{equation}

using the conservation laws Eq.~(\ref{eq:conserved}) and the kinematics relation $d\tilde{E}= \Omega_K d\tilde{L}$, we obtain the radiant Energy flux $F(r)$ emitted from the disk surface\cite{Rahaman2021}. For the standard "no torque" boundary condition at the critical orbit, the flux is given by 

\begin{equation}
\begin{aligned}
    F(r) =& -\frac{\dot{M}}{4\pi\sqrt{-g}} \frac{\Omega_{K,r}}{(\tilde{E} - \Omega_K \tilde{L})^2} \int_{r_{\rm{I}}}^{r} (\tilde{E} - \Omega_K \tilde{L}) \tilde{L}_{,r} dr
\end{aligned}
\end{equation}

Using the form in Eq.~(\ref{eqn:aux func}), $(\tilde{E}-\Omega_K\tilde{L})\tilde{L}_{,r} =\mathcal{Y}_{,r} +{\mathcal{Y}^{2}\Omega_{K,r}}/{\mathcal{K}}$. Substituting this and Eq.~(\ref{eqn:aux func}), the generalised radiative flux for the TWH reduces to

\begin{equation}
    \begin{aligned}
    \label{eqn: Flux thin disk}
F(r)={}&-\frac{\dot{M}}{4\pi}    \frac{\sqrt{1-r_0/r}}{r\mathcal{N}}
    \frac{\Omega_{K,r}}{\mathcal{K}}\\
    &\times\left[    \mathcal{Y}(r)-\mathcal{Y}(r_I)
    +\int_{r_I}^{r}     \frac{\mathcal{Y}^{2}(\bar{r})    \Omega_{K,\bar{r}}(\bar{r})}
    {\mathcal{K}(\bar{r})}\,d\bar{r}    \right].
\end{aligned}
\end{equation}

In the asymptotic limit $(r\gg r_0)$, the integral in Eq.~(\ref{eqn: Flux thin disk}) is proportional to $r^{-1/2}$ , which results in the effective flux as  $F(r)\simeq \dot{M} m_{\rm{ADM}}/4\pi r^3$; the radiative flux recovers the $1/r^3$ form. This suggests that the effect and the imprint of the WH geometry and the redshift deformation are confined to the inner accretion disk. To obtain the relevant values of the disk observables, we restore the physical units and consider different supermassive compact objects. For the TWH, the dimensionless radial coordinate is converted to physical distance, $r_{phys}= rGM/c^2.$ The accretion rate constraint discussed in \cite{Harko2009} applies specifically to a compact object possessing a hard surface and therefore should not be interpreted as an upper bound on the accretion rate. The same applies to the Teo wormhole, which possesses a throat, and the constraint is relevant when assessing the consistency of the steady thermal thin disk model with the observed luminosity of different BHs. The mass accretion rate is not directly measured at the horizon scale, but is instead inferred from observations through an assumed model of the accretion flow. For Sgr A$^*$, the inner accretion rate  $\sim 5\times10^{-9}-2\times10^{-7}\,M_{\odot}\,{\rm yr}^{-1}$ \cite{Marrone_2007}, while for M87$^*$, an upper limit of $\dot{M}<9.2\times10^{-4}\,M_{\odot}\,{\rm yr}^{-1}$ under the adopted accretion-flow assumptions \cite{Kuo_2014}.  These constraints are limits inferred and demonstrated through GRMHD radiative-transfer calculations in which different magnetic-field geometries and electron thermodynamics permit substantially different accretion rates while remaining consistent with the observed polarization properties \cite{Moscibrodzka_2017}.

We investige the Sgr A*, we vary spin parameter together with redshift parameters $\alpha_p$ and $\delta_p$.  Using the thin disk flux Eq.~(\ref{eqn: Flux thin disk}),  the effective temperature relates to the flux via the Stefan-Boltzmann law is obtain by, $F(r)= \sigma_s  T(r)^4$ , which also at the asyptotic limit give the standarad Newtonian behaviour provides the $T(r)\propto r^{-3/4}$ relation. The maximum values $T(r)$  are summarized in Table \ref{Table:Sgr_M87_result}.

The observed luminosity $L(\nu)$ from the inner radius $r_{\rm{I}}$ to infinity over the disk is 
 \begin{equation} \label{eqn:luminosity}
L_{\nu}\equiv L(\nu) = \frac{8\pi h \cos \theta_0}{c^2} \int_{r_{\rm{I}}}^{r} \int_{0}^{2\pi} \frac{\nu_e^3 r dr d\phi}{\exp[\frac{h\nu_e}{k_B T}] - 1}
\end{equation}
where the emitted and detected frequencies $\nu_e$ and $\nu$ are related to each other through the redshift factor $z$ as $(1+z) \nu$.  The redshift factor $(1+z)$ comprises the effects of both gravitational and Doppler shift, and take the form 

\begin{equation}
1+z=
\frac{1+\Omega_K\, r\sin \theta_0\sin\phi}
{\sqrt{\mathcal{K}(r)}}
\end{equation}

 The asymptotic limit redshift scales as $z\propto r^{-1/2}$ for any inclination except the face-on disk where $z\propto r^{-1}$. Also the in observed luminosity scales as $L_{\nu} \propto \nu^{1/3}$ in in-between frequency regime, while not strictly to near zero frequency limit. In Fig.~\ref{fig:Flux}, Fig(a) shows the inner edge of the disk, which changes significantly with parameter space, with $r_{\rm{ISCO}}$ approaching the throat, as the parameter changes strongly, affecting the extent of the stable circular orbit region. The same trend is followed with flux when ISCO shifts outward; the flux also drops. We can see the variation is of three orders $(10^{10} - 10^{13})$ in magnitude. The maximum disk temperature behaves similarly, varying by about an order of 1. This follows directly from the Stefan-Boltzmann relation, so the variation in $T_{max}$ reflects the corresponding variation in the radiative flux. The peak spectral luminosity $(\nu L_{\nu})_{\rm{max}} \equiv \nu_{\rm peak}L_\nu(\nu_{\rm peak})$, where $ (\nu_{\rm peak})$ is the observed frequency where $(\nu L_\nu)$ is observed to be maximum, varies between $10^{38}-10^{39}$ $erg s^{-1}$. 
 To quantify radiative power, we calculate the bolometric luminosity, which is spectral luminosity integrated over the frequency range.
 \begin{equation}
     L_{\rm{bol}}= \int_{0}^{\infty} L_{\nu}( \nu) d\nu
 \end{equation}
 The relevant disk emission spectrum peaks around $10^{14}-10^{15}$, so essentially all the critical evaluation is truncated to the frequency interval in the spectrum of $10^{10} \leq \nu \leq 10^{19}$ Hz.

\section{Magnetic reconnection}\label{Sec:MR}

Magnetic reconnection has recently become central to studies of black-hole plasmas because it naturally produces rapid energy release and variability now seen in numerical simulations and Event Horizon Telescope (EHT) observations \cite{BH,ComissoAsenjo2021Reconnection}.  In regions where oppositely oriented magnetic field lines are compressed, a thin current layer may develop and, if sufficiently stretched, fragment into a chain of plasmoids.  This fragmentation provides an efficient route to convert magnetic energy into particle kinetic energy.

\begin{figure*}
    \centering
     \includegraphics[width=0.48\textwidth]{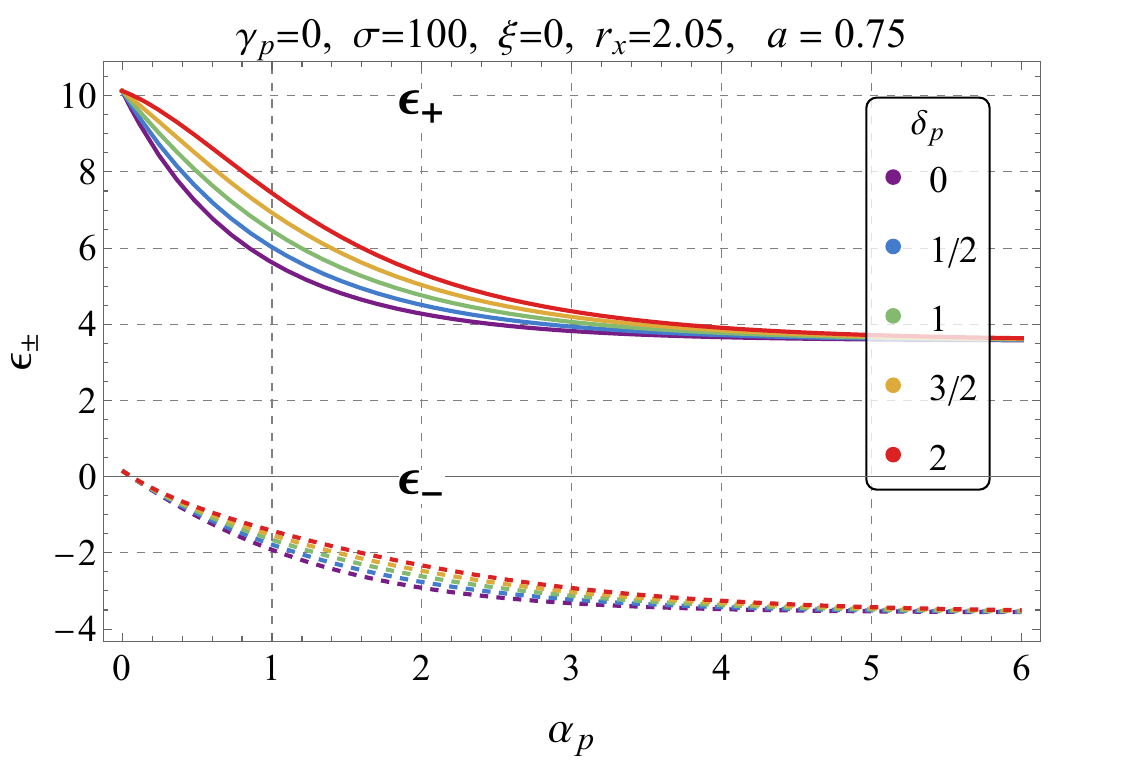}
     \includegraphics[width=0.48\textwidth]{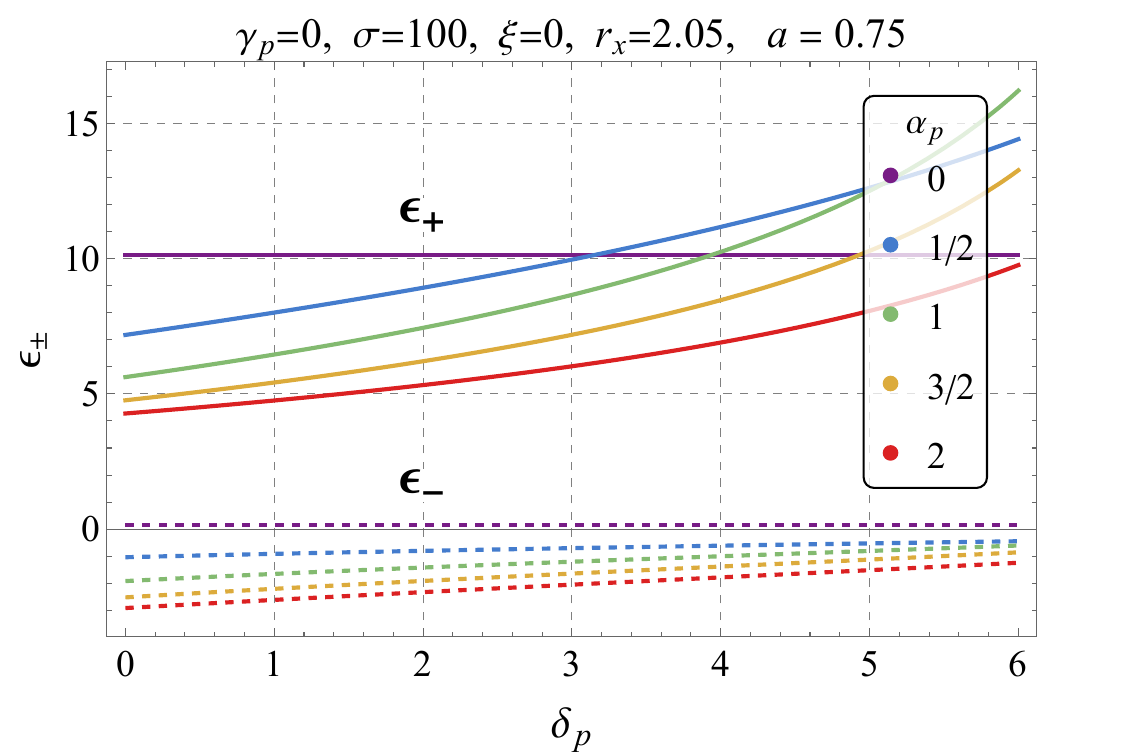}
     \includegraphics[width=0.48\textwidth]{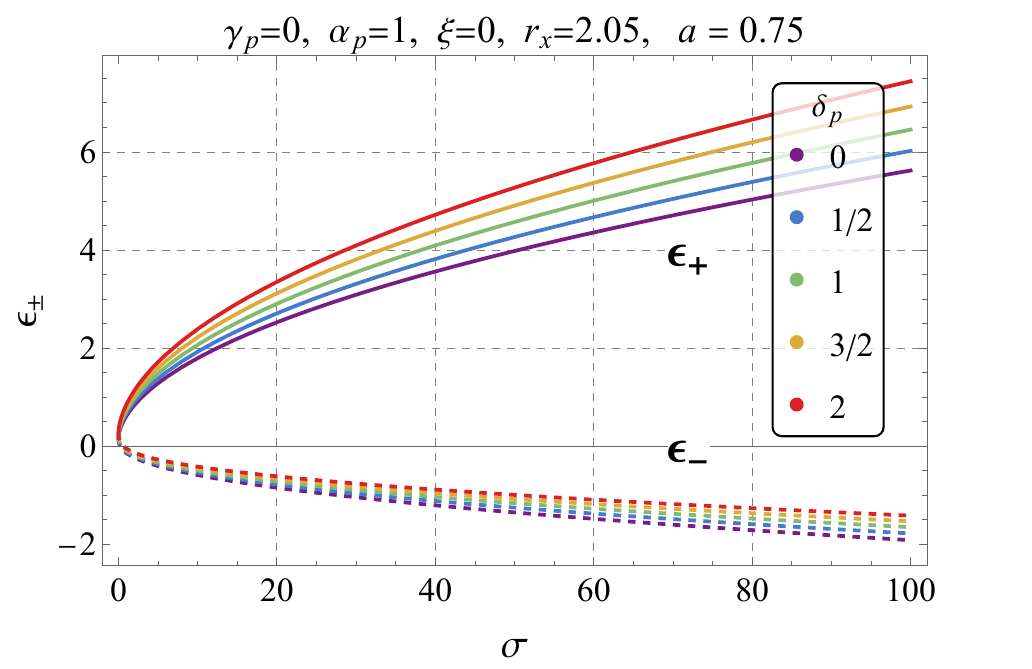}  
\includegraphics[width=0.48\textwidth]{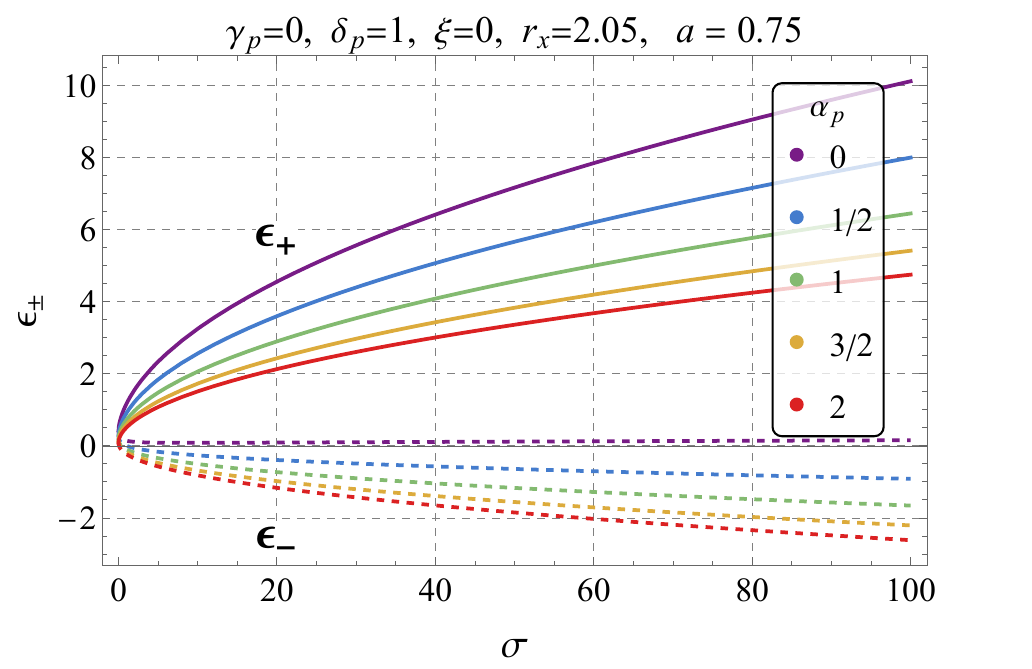}

    \caption{Energy at infinity per enthalpy of incoming and outgoing particles versus sigma for a fixed spin parameter $a=0.99$, and orientation angle $\xi\rightarrow0$, and the dashed lines are for the extremal KBH for the same $a$ and $\xi$ value. The coloured solid lines are $\epsilon^{\infty}_{+}$ while the colored dashed lines are $\epsilon^{\infty}_{-}$ . And the black dot denotes the $\epsilon^{\infty}_{\pm}$ for KBH. }
\label{Energy vs sigma}
\end{figure*}

In rotating spacetimes, reconnection outflows can tap rotational energy: the plasma emerging from the reconnection site typically separates into two streams, one directed outward and the other directed inward.  Under appropriate conditions the inward-directed stream can carry negative energy as measured at infinity, while the outward stream carries positive energy to large radii; when that occurs a net extraction of rotational energy from the central object is possible \cite{BH}.  We will quantify this mechanism in the WH geometry under consideration by computing the energy-at-infinity for both accelerated and decelerated plasma branches.

\begin{figure*}[t]
\centering
\includegraphics[scale=0.48]{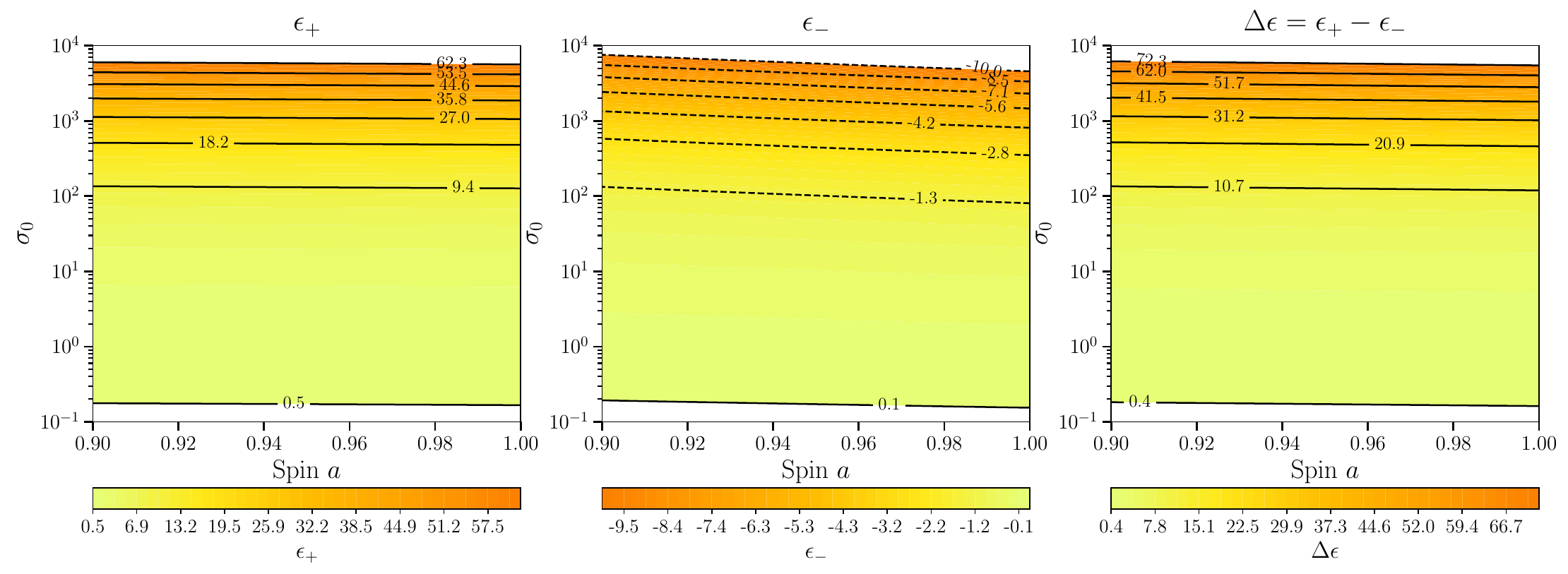}
\caption{ \justifying
The left panel shows the energy-at-infinity of the accelerated plasma
branch, $\epsilon_{+}$, the middle panel shows the energy-at-infinity
of the decelerated plasma branch, $\epsilon_{-}$, and the right panel
displays the energy separation
$\Delta\epsilon$.
The contour lines represent constant values of the corresponding
quantities. The calculations are performed at the reconnection radius
$r_X=2.20$ with throat radius $r_0=2.0$, shape parameters
$\alpha_p=1.0$ and $\delta_p=2.0$, polar angle
$\theta=\pi/2$, and plasma ejection angle $\xi_B=\pi/12$.
}
\label{fig:energy_contours}
\end{figure*}

To investigate Magnetic reconnection in a rotating TWH, we adopt the general one-fluid MHD description of the magnetized plasma, as the stress energy tensor contains both EM and hydrodynamic contributions

\begin{equation}
    T^{\mu \nu}=p g^{\mu \nu}+\omega U^\mu U^\nu+F_{\sigma}^\mu F^{\nu \sigma}-\frac{1}{4} g^{\mu \nu} F^{\alpha \beta} F_{\mathrm{a} \beta}
\end{equation}
Where $p, F^{\mu \nu},\omega, U^\mu$ are the pressure, electromagnetic field tensor, enthalpy density, and four-velocity of the plasma. `To the conservation law of fluid using the ZAMO coordinates $(\hat t,\hat x^1,\hat x^2,\hat x^3)$. The transformation between ZAMO and the Boyer–Lindquist coordinates  differentials takes the form,
\begin{equation}
\begin{aligned}
        ds^2 = g_{\mu\nu}dx^{\mu}dx^{\nu} = &-(\alpha\, dt)^2 +(\sqrt{g_{ii}}\, dx^i - \alpha\,\beta^{i}\, dt)^2
    \\
    = & \quad\eta_{\mu\nu}d\hat{x}^{\mu}d\hat{x}^{\nu}
\end{aligned}
\end{equation}

where $i\in(1,2,3)$, the lapse function and shift function are defined as
\begin{equation}
\begin{aligned}
    \alpha &= \sqrt{-g_{tt} + \frac{g_{t\phi}^{2}}{g_{\phi\phi}}} \equiv \mathcal{N},\\
\quad
\beta^i &= \delta^i_{\phi}\,
\frac{\sqrt{g_{\phi\phi}}\,\omega^{\phi}}{\alpha},\qquad \omega^{\phi}=-\frac{g_{t\phi}}{g_{\phi\phi}}  .
\end{aligned}
\end{equation}
The spacetime in the ZAMO frame is locally Minkowskian for observers. The relation of the vector $\ell$ in the ZAMO frame $(\hat\ell^0, \hat\ell^1,\hat\ell^2,\hat\ell^3)$ and the BL coordinate $(\ell^0,\ell^1,\ell^2,\ell^3)$.
\begin{equation}
\hat{\ell}^{\,0}=\alpha \ell^{0},
\quad
\hat{\ell}^{\,i}=\sqrt{g_{ii}}\,\ell^{i}
-\alpha\beta^{i}\ell^{0} \quad
(contravariant form)
\end{equation}
\begin{equation}
\hat{\ell}_{0}=\frac{\ell_{0}}{\alpha}
+\sum_{i=1}^{3}\frac{\beta^{i}}{\sqrt{g_{ii}}}\,
\ell_{i},\quad
\hat{\ell}_{i}=\frac{\ell_{i}}{\sqrt{g_{ii}}}.\qquad(covariant form)
\label{eqn: covariant form}
\end{equation}
which is expanded using the tetrad basis $e^{\hat{a}}_{\ \mu}$ as $\hat{\ell}^{\hat{a}} = e^{\hat{a}}_{\ \mu} \ell^\mu$, where the non-zero components of the co-tetrad matrix are defined by comparing these equations, explicitly capturing the frame-dragging contribution through the shift vector $\beta^i$.

The Conservation law for the fluid is defined as $\nabla_{\mu}T^{\mu}_t=0$, which gives

\begin{equation}
\partial_t \underbrace{(-\alpha T^t_t)}_{\mathclap{\text{energy density at infinity}}} \qquad + \quad\frac{\alpha}{\sqrt{-g}}\partial_i \underbrace{(\alpha^{-1}\sqrt{-g}  T^i_t )}_{\mathclap{\text{flux density}}} \, = 0
\end{equation}

The above conservation equation identifies the energy-at-infinity density associated with the bulk plasma. To describe the local magnetic reconnection, it is necessary to characterize the plasma motion related to a locally non-rotating ZAMO frame for plunging and reconnected plasma. Assuming the plasma motion is in the equatorial plane, the infinitesimal flow along the path $dx^{\mu}$ as $U_{\mu}dx^{\mu}= -\tilde{E} dt + U_r(r) dr + \tilde{L} d\phi$, and when the magnetic reconnection occurs, it is convenient to assess the process in the fluid's rest frame, so we move to the normal tetrad of the ZAMO frame, where the reconnecting fluid 4-velocity relation is given as
\begin{equation}
\begin{aligned}
    \hat{U}^{(a)} 
&=
U^\mu \hat{e}^{(a)}_{\mu}
=
\hat{\gamma_{K}}\left(1,\,\hat{v}_K^{(r)},\,0,\,\hat{v}_K^{(\phi)}\right)\\ \qquad
&=
\left\{\frac{\tilde{E}-\omega^{\phi}\tilde{L}}{\alpha},\,\sqrt{g_{rr}}\,U^{r},\,0,\,\frac{\tilde{L}}{\sqrt{g_{\phi\phi}}}\right\}.
\end{aligned}
\label{eqn: fluid four velocity U}
\end{equation}
where, 
$\hat{\gamma_K}= 1/\sqrt{1-\hat{v}_K^2}$, $\quad \hat{v}_K= \sqrt{(\hat{v}_K^{(r)})^2 + (\hat{v}_K^{(\phi)})^2}$

Similarly, for the 4-velocity of the reconnected plasma ejected from the reconnection layer,  we obtain 
\begin{equation}
u_{\pm} = \gamma_{\rm out} \left[ e_{[0]}\pm v_{\rm out} \left( \cos\xi_{B}\,e_{[3]}+\sin\xi_{B}\,e_{[1]}
\right)\right].
\label{eqn:u_pm}
\end{equation}

where $v_{out}$ is the outflow speed, and $\gamma_{out}$ is the corresponding Lorentz factor in the fluid rest frame. The relation between the fluid rest-frame and ZAMO tetrad is 
\begin{equation}
\begin{aligned}
    e_{[0]} & = \hat{\gamma}_{K} \left(
\hat{e}_{(t)} + \hat{v}_{K}^{(r)}\hat{e}_{(r)}
+ \hat{v}_{K}^{(\phi)}\hat{e}_{(\phi)}\right),
\\
e_{[1]} & =
\frac{1}{\hat{v}_{K}}
\left(\hat{v}_{K}^{(\phi)}\hat{e}_{(r)}
-\hat{v}_{K}^{(r)}\hat{e}_{(\phi)}
\right),
\\
e_{[3]} &= \hat{\gamma}_{K}
\left(\hat{v}_{K}\hat{e}_{(t)}
+\frac{\hat{v}_{K}^{(r)}}{\hat{v}_{K}}\hat{e}_{(r)}
+\frac{\hat{v}_{K}^{(\phi)}}{\hat{v}_{K}}\hat{e}_{(\phi)}
\right),
\end{aligned}
\end{equation}
whereas the relation of outflow speed with the upstream magnetization parameter $\sigma_0$ is given as

\begin{equation}
    v_{out}= \sqrt{\frac{\sigma_0}{1+\sigma_0}}, \qquad\gamma_{out}=\sqrt{\frac{1}{1-v_{out}^2}}
\end{equation}

Assuming efficient magnetic reconnection, such that most of EM energy is converted to plasma kinetic energy and treating the ejected plasmoids as adiabatic incompressible fluid, the energy at infinity per unit enthalpy for the ejected plasma becomes

\begin{widetext}
\begin{equation}
\epsilon_{\pm}
=
\alpha \hat{\gamma}_{K}\gamma_{\rm out}\left[ \left(1+\beta^{\phi}\hat{v}_{K}^{(\phi)}\right)\pm v_{\rm out}
\left(\hat{v}_{K}+\beta^{\phi}\frac{\hat{v}_{K}^{(\phi)}}{\hat{v}_{K}}
\right)\cos\xi_B\mp v_{\rm out}\beta^{\phi}\frac{\hat{v}_{K}^{(r)}}{\hat{\gamma}_{K}\hat{v}_{K}} \sin\xi_B\right]-\alpha \tilde{p} \left(\hat{\gamma}_{K}\gamma_{\rm out}\left(1\pm\hat{v}_{K}v_{\rm out}\cos\xi_B\right)\right)^{-1}.
\label{eqn: main_energy_per_enth}
\end{equation}
\end{widetext}
where  $\tilde{p}=p/\omega$ is the pressure per unit enthalpy.  We now consider the two configurations for the energy extraction through the CA mechanism:  The circular-orbit plasma corresponding to the original CA treatment and the Plunging plasma with non-vanishing radial velocity.

\subsection{Reconnection in the circular orbit region \ }
 In this region, plasma motion is strictly in the $\theta=\pi/2$ plane, and there is no radial motion, which implies that the 4-velocity of the bulk plasma simplifies to $U^\mu = (U^t, 0, 0, U^\phi)$. Also, the ZAMO purely observes the azimuthal motion in that stable disk, leading to the components' local velocity being $(\hat{v}^r,\hat{v}^{\theta},\hat{v}^{\phi})=(0,0,\hat{v}_K)$, where $\hat{v}_K$ is the local Keplerian velocity.  The local Keplerian velocity $v_K$ as measured by ZAMO is defined as
\begin{equation}
   \hat{v}^i= \frac{\hat{U}^i}{\hat{U}^t}, \qquad where, i\in(1,2,3)
\end{equation}

Using the 4-velocity transformation form Eq.~(\ref{eqn: covariant form}), $\hat{U}^{(t)}=\alpha U^{t}$ and $\hat{U}^{(\phi)} = \sqrt{g_{\phi\phi}} U^{\phi}- \omega^{\phi}\sqrt{g_{\phi\phi}} U^t$, the form of the local Keplerian velocity $v^i$ becomes,

\begin{equation}
\hat{v}^i=\hat{v}_K = \frac{\sqrt{g_{\phi\phi}}  \,(U^\phi - \omega^\phi\, U^t)}{\alpha U^t} 
\end{equation} 
Thus, the expression simplifies to the exact local Keplerian velocity $v_K \equiv v^{\hat{\phi}}$: 
\begin{equation}
v_K = \frac{\sqrt{g_{\phi\phi}} (\Omega_K - \omega^\phi)}{\alpha}. 
\label{eqn: local kepler velocity}
\end{equation}
The local Keplerian velocity of Eq.~(\ref{eqn: local kepler velocity}) follows, since the ZAMO lapse is $\alpha=\mathcal{N}$ exactly:
\begin{equation}
\begin{aligned}
      & v_{K}^{\pm}=\frac{1}{\mathcal{N}}
   \Bigl[-\frac{3J}{r^{2}}
     \pm\sqrt{\frac{9J^{2}}{r^{4}}+r\,\mathcal{N}\mathcal{N}'}\,\Bigr],
  \\
 & v_{K}\longrightarrow\sqrt{\frac{M_{\infty}}{r}}\ \ (r\to\infty).
\end{aligned}
\end{equation}


\begin{figure*}
\centering

\begin{minipage}{0.333\linewidth}
\centering
\includegraphics[width=\linewidth]{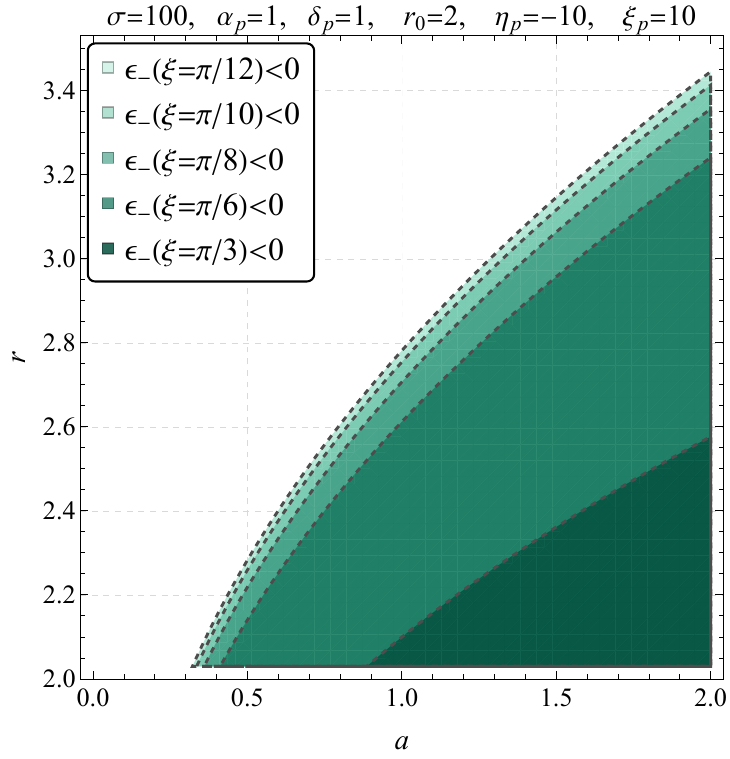}
\end{minipage}%
\begin{minipage}{0.333\linewidth}
\centering
\includegraphics[width=\linewidth]{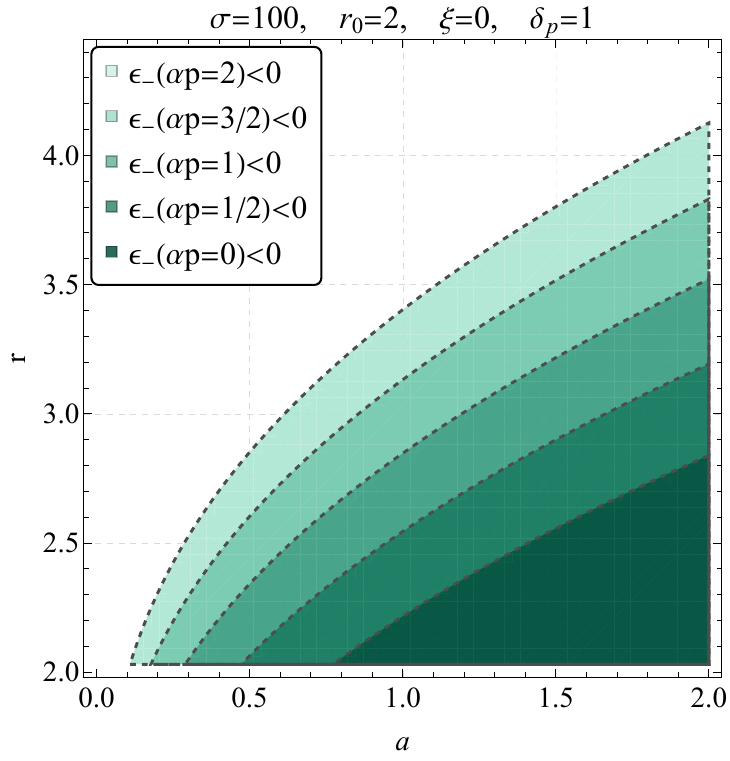}
\end{minipage}%
\begin{minipage}{0.333\linewidth}
\centering
\includegraphics[width=\linewidth]{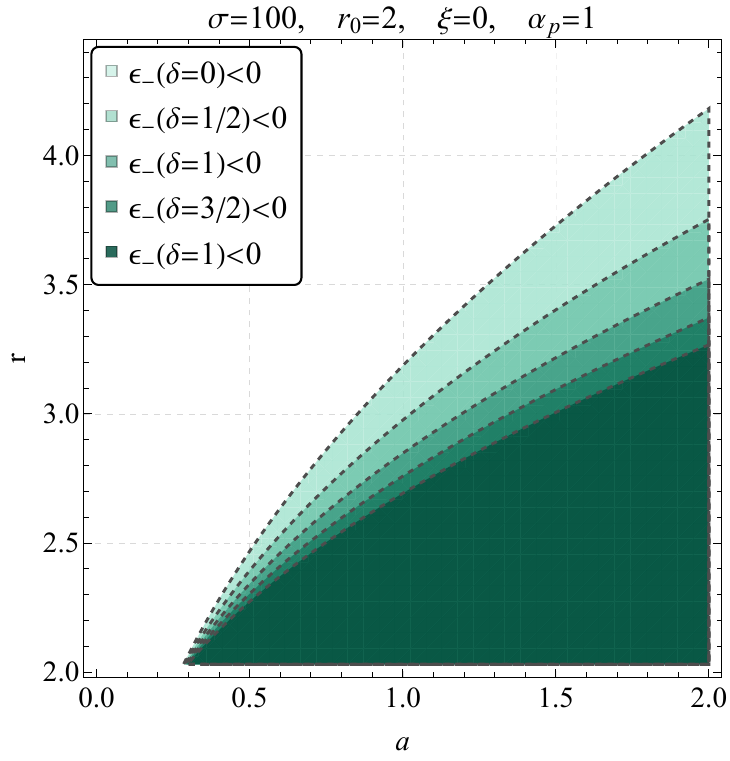}
\end{minipage}

  \caption{The Permissible Regions in ($a$, $r_x$) space where the $\epsilon_{-}^{\infty}$ in \eqref{eqn:Teo energy at infinity} is such that $\epsilon_-^{\infty}<0$ (shaded in the sunset format) for a reconnecting magnetic field with magnetization parameter here $\sigma_0= 50$ and varying orientation angle  $\xi_B$.}
  \label{a vs r}
\end{figure*}

For the circular-orbit plasma, adopting the CA reconnection prescription for the relativistically hot plasma with  $\Gamma=4/3$, for which $\tilde{p}=p/w=1/4$, the energy at infinity per unit enthalpy of the accelerated and decelerated plasma becomes
\begin{equation}
\begin{aligned}
\epsilon_{\pm}^{\infty}
&=\alpha\hat{\gamma}_{K}\Bigg[
\left(1+\beta^{\phi}\hat{v}_{K}\right)\sqrt{1+\sigma_{0}}
\pm\cos\xi_B\left(\beta^{\phi}+\hat{v}_{K}\right)\sqrt{\sigma_{0}} \\
&\qquad
-\frac{\sqrt{1+\sigma_{0}}\mp\cos\xi_B\,\hat{v}_{K}\sqrt{\sigma_{0}}}
{4\hat{\gamma}_{K}^{2}\left(1+\sigma_{0}-\cos^{2}\xi_B\,\hat{v}_{K}^{2}\sigma_{0}\right)}
\Bigg].
\end{aligned}
\end{equation}
The symbol $\pm$ represents the accelerated and decelerated plasma, respectively and  \textbf{$\sigma_{0}$} and \textbf{$\xi_B$} are plasma magnetization parameter and the orientation angle between the magnetic field lines and the azimuthal direction in the equatorial plane respectively. The WH parameters (\textbf{$ a, \delta,\gamma $}) and reconnection configuration \textbf{($\sigma_{0}, \xi_B, r_X$}) will influence the value of $\epsilon_{\pm}^{ \infty}$ , where \textbf{$ r_X $} denotes the reconnection point.

\begin{widetext}
\begin{equation}
\begin{aligned}
\epsilon_{\pm} &= \left[ 1 - \frac{\mathcal{N}(r)^{-2} (-2 a + r^3 \Omega_K)^2 \sin^2(\theta)}{r^4} \right]^{-1/2} \\
&\times   \Bigg\{ \pm \sqrt{\sigma_0} \Omega_K \cos(\xi_B) r \sin(\theta) + \frac{\mathcal{N}(r) \sqrt{1 + \sigma_0} \left[ r^4 - 2 a \mathcal{N}(r)^{-2} (2 a - r^3 \Omega_K) \sin^2(\theta) \right]}{r^4} \\
&  + \frac{\left[ -r^4 + \mathcal{N}(r)^{-2} (-2 a + r^3 \Omega_K)^2 \sin^2(\theta) \right] \left[ -\mathcal{N}(r) r^3 \sqrt{1 + \sigma_0} \pm \sqrt{\sigma_0} (-2 a + r^3 \Omega_K) \cos(\xi_B) r \sin(\theta) \right]}{4 r^3 \left[ -r^4 (1 + \sigma_0) + \mathcal{N}(r)^{-2} \sigma_0 (-2 a + r^3 \Omega_K)^2 \cos^2(\xi_B) \sin^2(\theta) \right]} \Bigg\}
\end{aligned}
\label{eqn:Teo energy at infinity}
\end{equation}
\hrule
\end{widetext}

The prominent features of Fig~\ref{fig:energy_contours} are the strong energy dependence on plasma magnetization. The difference $\Delta \epsilon$ shows a rapid increase with $\sigma_0$, whereas it is comparatively weak with high spin parameter $(0.9<a<1.0)$ in the $(\sigma_0,a)$ plane. Eq.~(\ref{eqn: asymptotic_energy_compact}) shows that for large $\sigma_0$, the energy separation gets controlled primarily by plasma magnetization $\sigma_0$, having little enhancement via spin. To attain energy dependence in a highly magnetized regime, we consider the limit $\sigma_0 \gg1$, where we clearly distinguish the leading and sub-leading terms contributing to energy at infinity, providing the analytical behavior to the numerical description of the Eq.~(\ref{eqn:Teo energy at infinity}), as we can see in Fig.~\ref{Energy vs sigma}. Taking the large $\sigma_0$ limit in Eq.~(\ref{eqn:Teo energy at infinity}), we obtain 
\begin{equation}
\epsilon_{\pm}^{\infty} = P\Big[A_{\pm}\sqrt{\sigma_0} + \frac{B_{\pm}}{\sqrt{\sigma_0}} \Big]+\mathcal{O}\left(\sigma_0^{-3/2}\right),
\label{eqn: asymptotic_energy_compact}
\end{equation}
where
\begin{equation}
\begin{aligned}
P &= \left[ 1-\frac{(-2a+r^3\Omega_K)^2\sin^2\theta} {\mathcal{N}(r)^2r^4} \right]^{-1/2},
\\[2pt]
A_{\pm} &= \mathcal{N}(r)+\frac{2a(-2a+r^3\Omega_K)\sin^2\theta}
{\mathcal{N}(r)r^4} \pm\Omega_K r\cos\xi_B\sin\theta,
\\[2pt]
B_{\pm} &= \frac{\mathcal{N}(r)}{2} \left[
1+\frac{2a(-2a+r^3\Omega_K)\sin^2\theta}
{\mathcal{N}(r)^2r^4} \right] \\
&+
\frac{ \Big[ -\mathcal{N}(r)r^3
\pm(-2a+r^3\Omega_K)\cos\xi_B\,r\sin\theta \Big] }{ 4r^3P^2
\Big[ 1-r^{-4}\mathcal{N}(r)^{-2} (-2a+r^3\Omega_K)^2
\cos^2\xi_B\,\sin^2\theta \Big] }.
\end{aligned}
\label{eq:asymptotic_energy}
\end{equation}


\begin{figure*}
    \centering
     \includegraphics[width=0.5\textwidth]{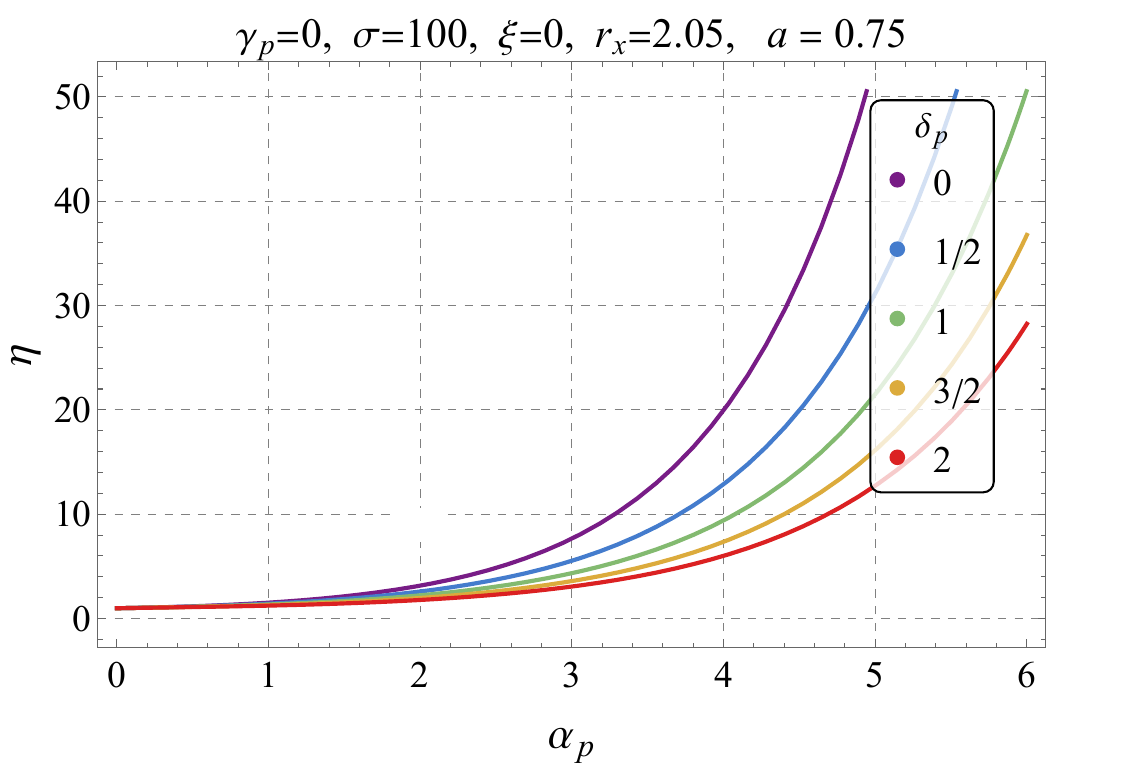}
    \hspace{-1.0 cm}
     \includegraphics[width=0.52\textwidth]{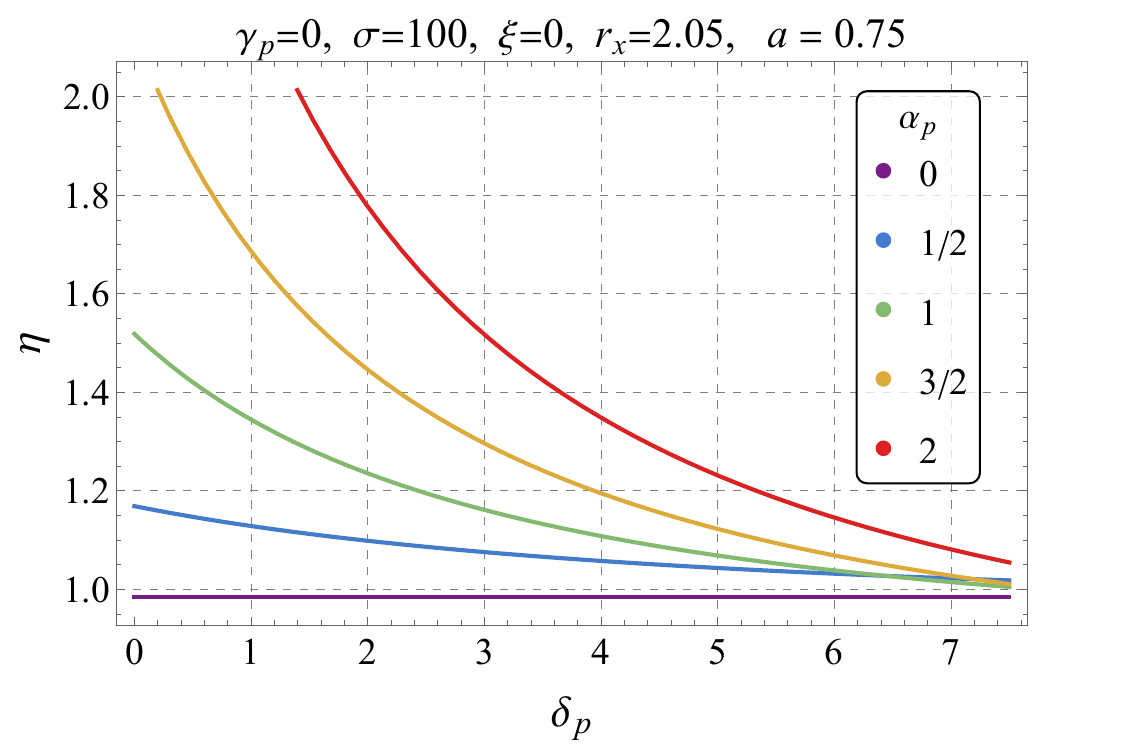}  
       \includegraphics[width=0.52\textwidth]{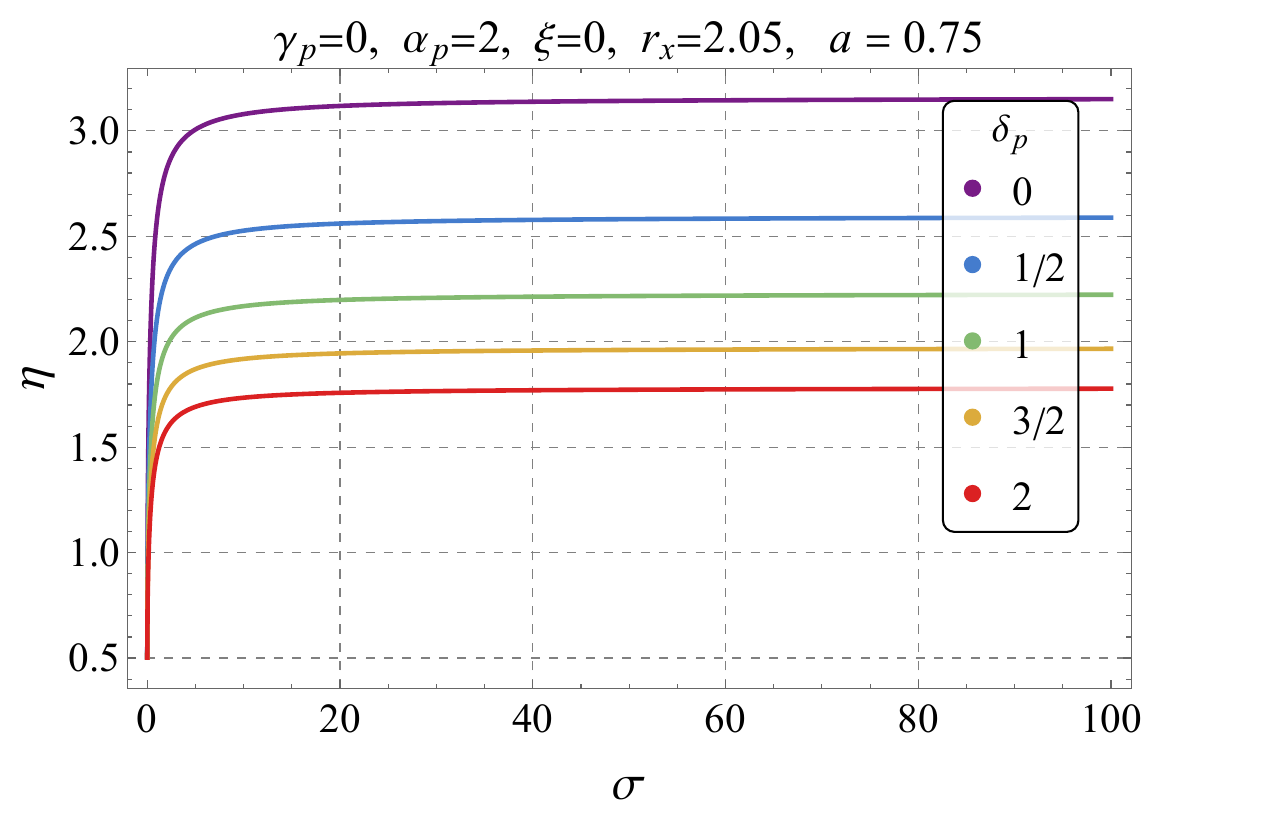}
     \hspace{-1.0 cm}
\includegraphics[width=0.52\textwidth]{Efficiency_sigma_different_delta.pdf}

    \caption{Efficiency profiles $\epsilon_{\pm}$ as a function of reconnection point $r_{x}$ for fixed spin parameter $a$ at different values of $\sigma_0 \in (5,10,20,40,80)$.
    }
    \label{efficiency vs different para}
\end{figure*}

The second term of Eq.~(\ref{eqn: asymptotic_energy_compact}) is $O(\sigma_{0}^{-1/2})$ and $\epsilon^{\infty}_{\pm}=A_{\pm}\sqrt{\sigma_{0}}+O(\sigma_{0}^{-1/2})$ with $A_{\pm}=\alpha\hat\gamma_{K}[(1+\beta^{\phi}\hat v_{K})\pm\cos\xi_B\, (\beta^{\phi}+\hat v_{K})]$. At $\xi_B\to0$ the bracket factorizes as $(1\pm\beta^{\phi})(1\pm\hat v_{K})$, and since $\alpha\beta^{\phi}=r\omega$ the lapse cancels:
\begin{equation}
  -A_{-}\big|_{\xi=0}
   =\hat\gamma_{K}\,\bigl(r\omega-\mathcal{N}\bigr)\,\bigl(1-\hat v_{K}\bigr).
   \label{eqn: A- expression}
\end{equation}

Since $\hat v_{K}<1$, the decelerated branch carries negative energy to infinity if and only if $r\omega>\mathcal{N}$, i.e.\ if and only if the reconnection point lies inside the static limit surface. At the throat $r_{0}\omega(r_{0})-\mathcal{N}(r_{0})=a/2-e^{-(1+\alpha_{p})}$, so the condition is exactly $a>a_{c}=2e^{-(1+\alpha_{p})}$: negative-energy plasma at the throat requires precisely the spin that creates the ergoregion. The leading order term in $\epsilon_{\pm} \sim \sqrt{\sigma_0}$, where the sign is dominantly dependent on the $A_{\pm}$. The $A_- $ expression in Eq.~(\ref{eqn: A- expression}) implies the condition for energy extraction as

\begin{equation}
    \epsilon_{-}^{\infty}<0, \quad \text { and } \quad \Delta \epsilon_{+}^{\infty}= \epsilon_{+}^{\infty}-\left(1-\frac{\Gamma}{\Gamma-1} \frac{p}{\omega}\right)=\epsilon_{+}^{\infty}>0
    \label{eqn: Energy extraction conditon}
\end{equation}
 For relativistically hot plasmas, the polytropic index is given by $\Gamma = 4/3 $ \citep{ye2023extractingspinningwormholeenergy}.

\begin{equation}
\Omega_K r\cos\xi_B\sin\theta >
\mathcal{N}(r) + \frac{ 2a(-2a+r^3\Omega_K)\sin^2\theta}{
\mathcal{N}(r)r^4 }.
\label{eq:extraction_condition}
\end{equation}

\begin{figure*}
    \centering
     \includegraphics[width=0.48\textwidth]{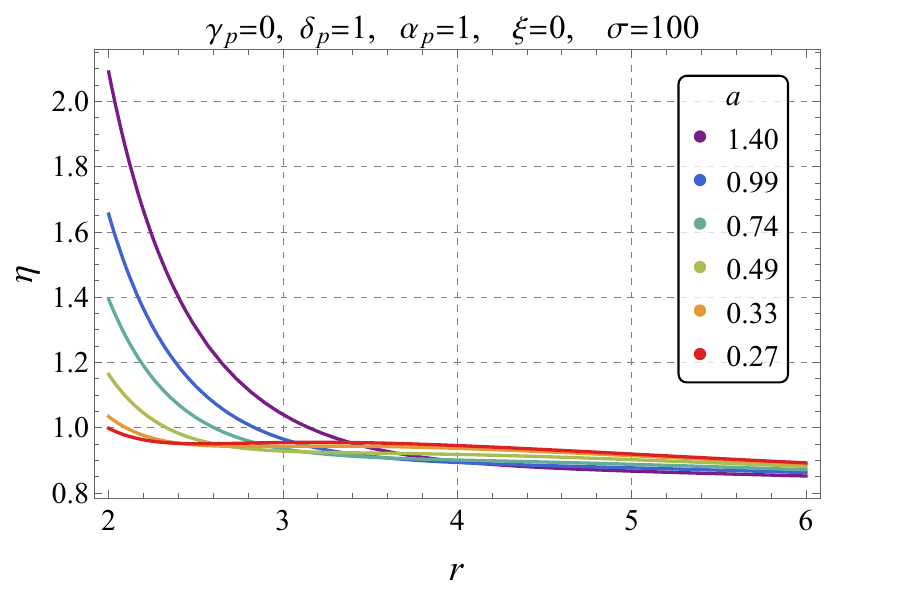}
     \includegraphics[width=0.48\textwidth]{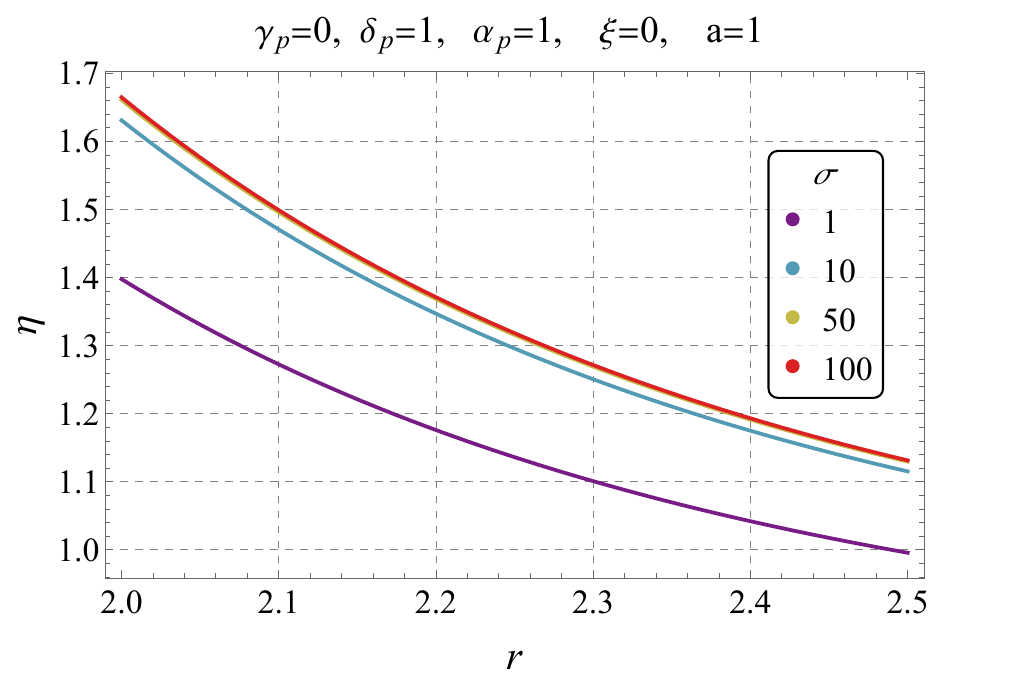}  
       \includegraphics[width=0.48\textwidth]{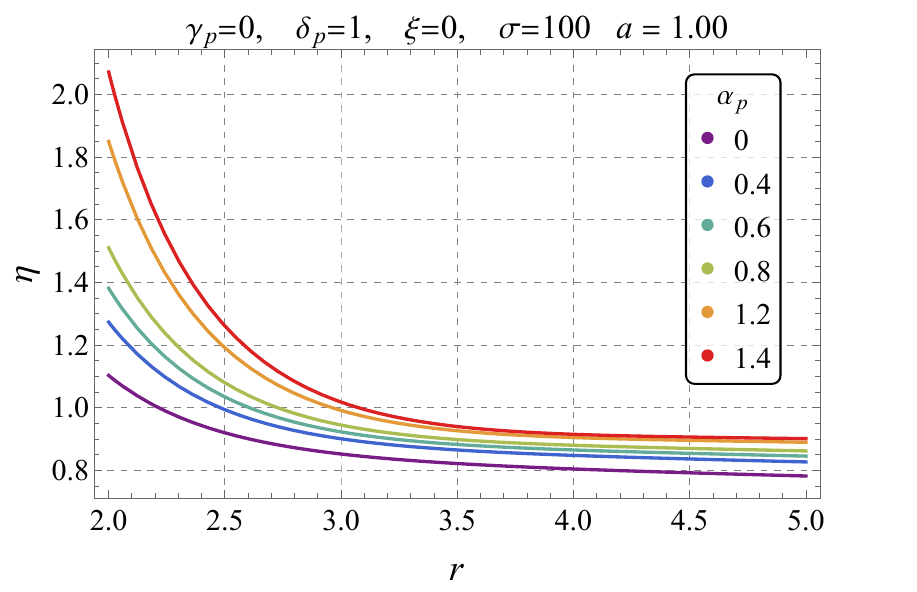}
\includegraphics[width=0.48\textwidth]{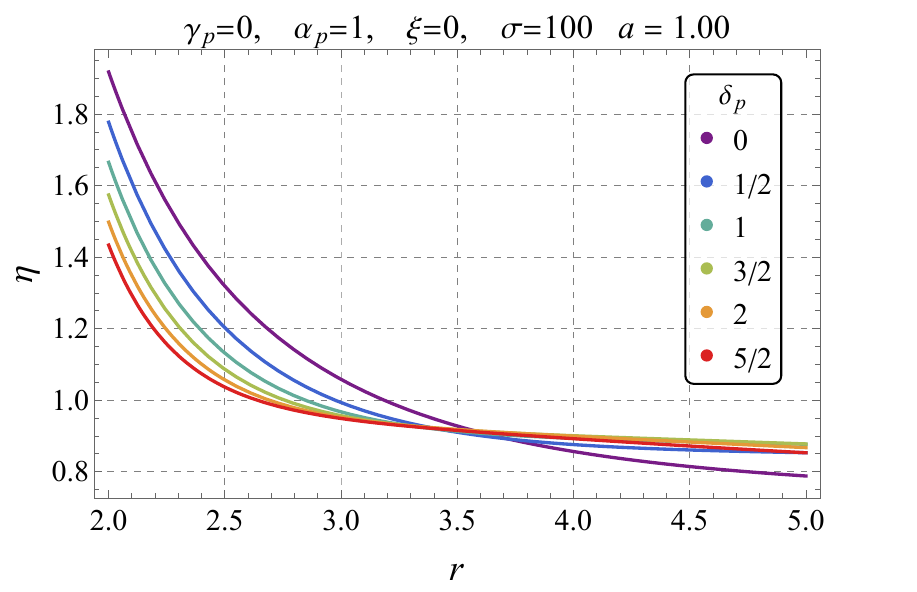}

    \caption{Efficiency profiles $\epsilon_{\pm}$ as a function of reconnection point $r_{x}$ for fixed spin parameter $a$ at different values of $\sigma_0 \in (5,10,20,40,80)$.
    }
    \label{efficiency vs r}
\end{figure*}

For the prograde orbit ($\Omega_K >0$), the negative energy $\epsilon_-$ is determined by $Sgn (-2a + r^3 \Omega_K).$  Fig.~ \ref{a vs r}  depicts the permissible regions for $(a,r)$ phase space in the range of the observer's angle $\xi_B\in(0,3\pi/7)$. The steepness of the boundary lines increases with the  $\xi_B$ , reflecting a more rapid change in the allowed $a$ values as r varies. Also no negative-energy region below the critical spin parameter $a_c$ in Fig.~\ref{a vs r}.  For fixed parameter $a=0.75$, the energy $\epsilon_-<0$ for all $\delta_p$ and becomes more negative as $\alpha_p$ increases. The reverse happens when for different $\alpha_p$, as we increase $\delta_p$ the $\epsilon_->0$ for large $\delta_p$ as visible in Fig.~\ref{Energy vs sigma}.  Also, we observe the standard deviation wrt $\sigma_0$ for both parameters $(\alpha_p, \delta_p)$ for a fixed spin parameter.

\subsection{Reconnection in plunging plasma region}

The previous treatment applies to plasma on circular orbits at the reconnection point. In the plunging-region treatment, the plasma circular geodesic below the innermost stable circular orbit ceases to exist, and the plasma below this region acquires a non-zero radial plunge. Consequently, local kinematics needs to be determined, unlike in the case of stable circular-orbiting plasma.
Plasma inherits a constant $(\tilde{E}_{\rm{I}}$,$\tilde{L}_{\rm{I}})$ as it plunges below $r_{\rm{I}}$, and acquires the radial velocity $U^r$. Normalizing Eq.~(\ref{eqn: fluid four velocity U}), and substituting conserved quantities for $\tilde{E_I}$ and $\tilde{L_I}$ at ISCO, we obtain radial velocity as 

\begin{equation}
\begin{aligned}
U^{r} &= -\sqrt{ \frac{1}{g_{rr}} \left[ \frac{
\tilde{E}_{\rm{I}}^{\,2} g_{\phi\phi} +2\tilde{E}_{\rm{I}}\tilde{L}_{\rm{I}} g_{t\phi}
+\tilde{L}_{\rm{I}}^{\,2} g_{tt} }{ g_{t\phi}^{2}-g_{tt}g_{\phi\phi}}-1\right]} \\[1ex]
   &= -\sqrt{ \left(1-\frac{b(r)}{r}\right) \left[
\frac{\left(\tilde{E}_{\rm{I}}-\omega \tilde{L}_{\rm{I}}\right)^{2}
}{ \mathcal{N}^{2} } - \left( 1+\frac{\tilde{L}_{\rm{I}}^{\,2}}{r^{2}} \right) \right]}.
\end{aligned}
\label{eqn: radial plunging velocity}
\end{equation}

 Negative sign corresponding to inward motion. At throat $g_{rr}\rightarrow0$, thus radial velocity $U^r\rightarrow0$, it doesn't imply that plasma can't cross the throat, rather it reflects the coordinate behavior of the radial coordinate $r$. The physical radial motion still remains regular when described using this coordinate. The local velocity of the plunging is conveniently described in the locally non-rotating frame, and the corresponding Lorentz factor and velocity components from Eq.~\ref{eqn: fluid four velocity U} are 

\begin{equation}
    \begin{aligned}
        \hat{\gamma}_K=&  \frac{\tilde{E}_{\rm{I}}-\tilde{L}_{\rm{I}} \, \omega}{\alpha} ,\qquad
        \hat{v}_K^r = \frac{\sqrt{g_{rr}} U^r_K}{\gamma_K}\\
        \hat{v}_K^\phi = &\frac{\tilde{L}_{\rm{I}}}{\sqrt{g_{\phi\phi}}\gamma_K} , \quad\qquad       \hat{v}_K= \sqrt{(   \hat{v}_K^r )^2+( \hat{v}_K^\phi)^2}
    \end{aligned}
    \label{eqn: local plunging quantities}
\end{equation}

 As the reconnection is restricted to the plunging region $r<r_{\mathrm{I}}$. $\tilde E_I$ and $\tilde L_I$ acquired by the plasma will be conserved along the path. Since plasma possesses a radial velocity, the motion is no longer azimuthal; therefore, the magnetic field must be determined in the plunging plasma flow. Following \cite{Chen2024}, and constraining the field by ideal MHD condition $F_{\mu \nu}U^{\mu}=0$, the magnetic field orientation acquires an inclination relative to the local plasma frame, and its projection onto the local rest frame of plasma is written as

\begin{equation}
\begin{aligned}
    \xi_B & = \tan^{-1}\Big[ \frac{\sqrt{g_{rr}g_{\phi\phi}}\, \omega^\phi U_K^r} {\hat{\gamma}_K \tilde{E}_{\rm{I}}-\alpha} \Big].\\
& = \arctan\!\Bigg[ -\frac{ r\omega^{\phi} \sqrt{
(\tilde{E}_{\rm{I}}-\omega\tilde{L}_{\rm{I}})^2 - \mathcal{N}^2 ( 1+\tilde{L}_{\rm{I}}^{\,2}/ {r^2} )}}{
\tilde{E}_{\rm{I}}(\tilde{E}_{\rm{I}}-\omega\tilde{L}_{\rm{I}})
-\mathcal{N}^2}\Bigg].
\end{aligned}\label{eqn:xi_B}
\end{equation} 
As $[r\rightarrow r_{\rm{I}},U^r \rightarrow 0, \xi_B\rightarrow0]$, which is true as it reaches the circular configuration, the magnetic-field inclination with plunging motion vanishes. But at the throat, the situation changes: unlike $U^r$, $\xi_B$ remains finite and has a constant value there. The magnetic reconnection is assumed to occur in the fast-reconnection regime, and the reconnection layer is characterized by the geometry parameter

\begin{equation}
       {\sf g}=\frac{\delta_{disk}}{L_{disk}},
\end{equation}

where $\delta_{disk}$ and $L_{disk}$ denote the half-width and half-length of the current sheet, respectively, and characterizes the aspect ratio of the reconnection layer. For the high-magnetization limit, the reconnection rate reaches its maximum near $g\simeq 0.49$; therefore we adopt $g=0.49$ throughout the plunging region analysis. In the equilibrium condition, the outflow velocity of the plasmoid is given by

\begin{equation}
    v_{\rm out} \simeq \sqrt{ \frac{(1-{\sf g}^{2})^{3}\sigma_0}{(1+{\sf g}^{2})^{2}  +(1-{\sf g}^{2})^{3}\sigma_0}},   
\end{equation}

Taking into account local plasma motion with reconnection outflow, the energy per unit enthalpy of the accelerated and the decelerated plasma measured by an observer at infinity is obtained as 
\begin{widetext}
\begin{equation}
\begin{aligned}
\epsilon_{\pm} ={}& \tilde{E}_{\rm{I}}\gamma_{\rm out}
\pm (\tilde{E}_{\rm{I}}-\tilde{L}_{\rm{I}}\omega)\gamma_{\rm out}v_{\rm out}\Big[\hat{v}_K+ \frac{\omega \tilde{L}_{\rm{I}}} {(\tilde{E}_{\rm{I}}-\tilde{L}_{\rm{I}}\omega)\hat{v}_K} \Big]\cos\xi_B \mp \gamma_{\rm out}v_{\rm out}
\frac{r\omega\hat{v}_K^{(r)}}{\hat{v}_K} \sin\xi_B
- \frac{\mathcal{N}^{2}\tilde{p}} {(\tilde{E}_{\rm{I}}-\tilde{L}_{\rm{I}}\omega)\gamma_{\rm out}
\Big( 1\pm\hat{v}_K v_{\rm out}\cos\xi_B \Big)}.
\label{eqn: Plunging_epsilon_TEO}
\end{aligned}
\end{equation}
\end{widetext}


\begin{table*}[t]
\caption{\label{Table:Sgr_M87_result}
Variation of the $r_{\rm I}$, maximum flux radii $r_{\max}$, $T_{\max}$, and peak spectral luminosity $(\nu L_\nu)_{\max}$ with redshift parameter $\delta_p$ with $(a,\alpha_p)=(0.99,0.3)$. All radii are expressed in units of $M$.
}
\begin{ruledtabular}
\begin{tabular}{ccccccccc}

&&&
\multicolumn{3}{c}{\textbf{Sgr A$^*$}} &
\multicolumn{3}{c}{\textbf{M87}}
\\
\cline{4-6}\cline{7-9}

$\delta_p$ & $r_{\rm I}$ &  $r_{\max}$ & $T_{\max}$ & $(\nu L_\nu)_{\max}$ & $L_{\rm bol}$ & $T_{\max}$ & $(\nu L_\nu)_{\max}$ & $L_{\rm bol}$
\\
& & &
$(10^4\,{\rm K})$ & $(10^{39}\,{\rm erg\,s^{-1}})$ &
$(10^{39}\,{\rm erg\,s^{-1}})$ & $(10^3\,{\rm K})$ & $(10^{43}\,{\rm erg\,s^{-1}})$ & $(10^{43}\,{\rm erg\,s^{-1}})$
\\
\hline

7.50 & 2.33402 & 3.30599 & 2.39283 & 2.05324 & ${3.62233}$ & 5.93589 & 2.04775 & ${3.62233}$ \\
7.75 & 2.37912 & 3.35094 & 2.37762 & 2.04667 & ${3.61243}$ & 5.89814 & 2.04131 & ${3.61243}$\\
8.00 & 2.41106 & 3.38278 & 2.36740 & 2.04371 & ${3.60844}$ & 5.87281 & 2.03838 & ${3.60844}$ \\
8.25 & 2.43504 & 3.40668 & 2.36069 & 2.04322 & ${3.60848}$ & 5.85615 & 2.03783 & ${3.60848}$\\
8.50 & 2.45355 & 3.42513 & 2.35656 & 2.04449 & ${3.61139}$ & 5.84589 & 2.03899 & ${3.61139}$\\
8.75 & 2.46800 & 3.43956 & 2.35439 & 2.04706 & ${3.61642}$ & 5.84589 & 2.03899 & ${3.61164}$\\

\end{tabular}
\end{ruledtabular}
\end{table*}


\begin{figure*}
    \centering
     \includegraphics[width=0.33\textwidth]{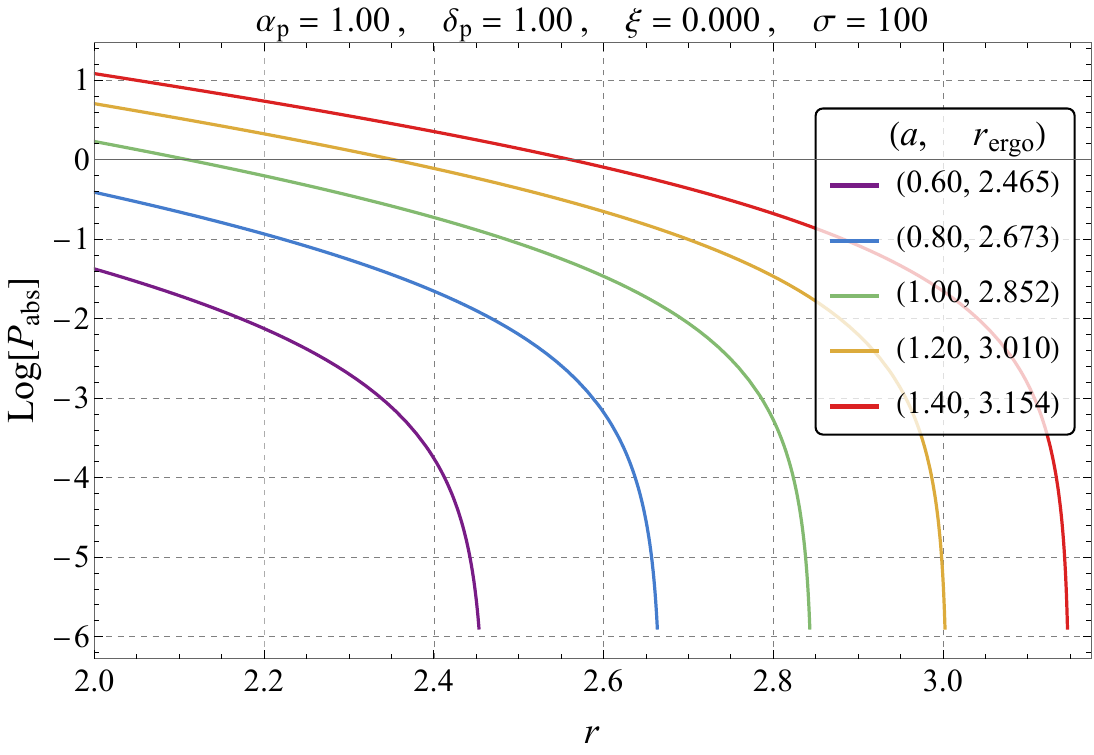}
     \includegraphics[width=0.32\textwidth]{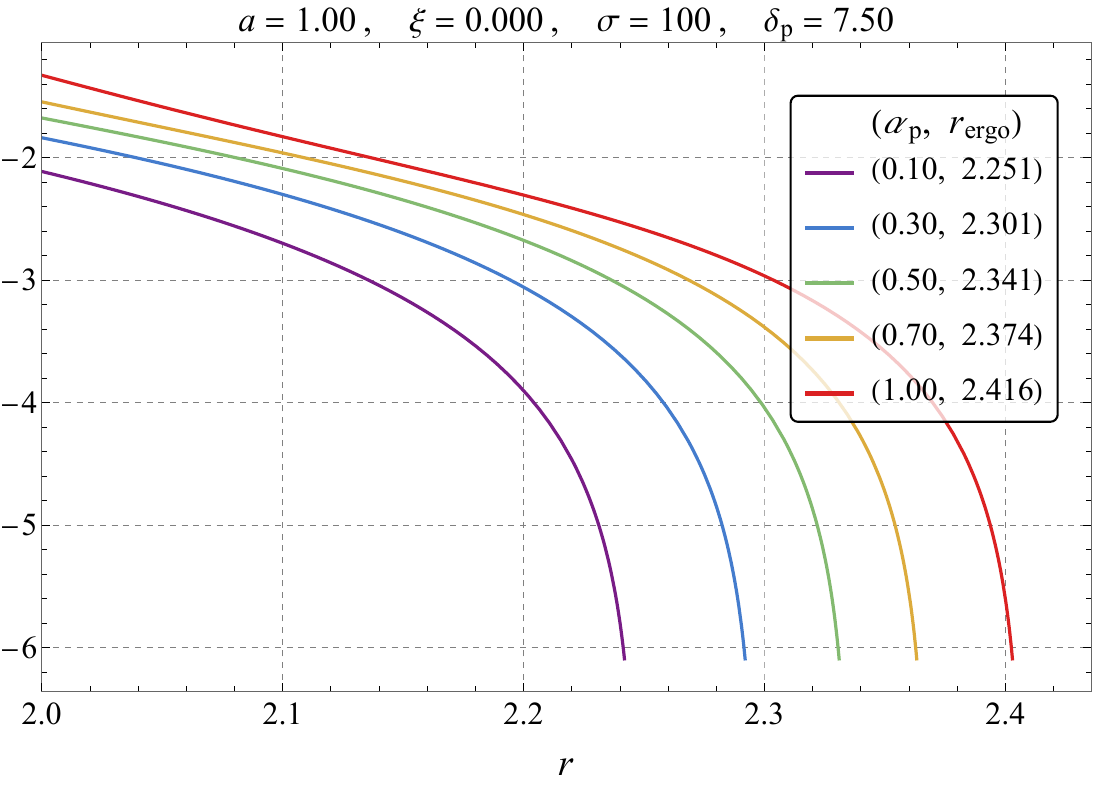}  
     \includegraphics[width=0.32\textwidth]{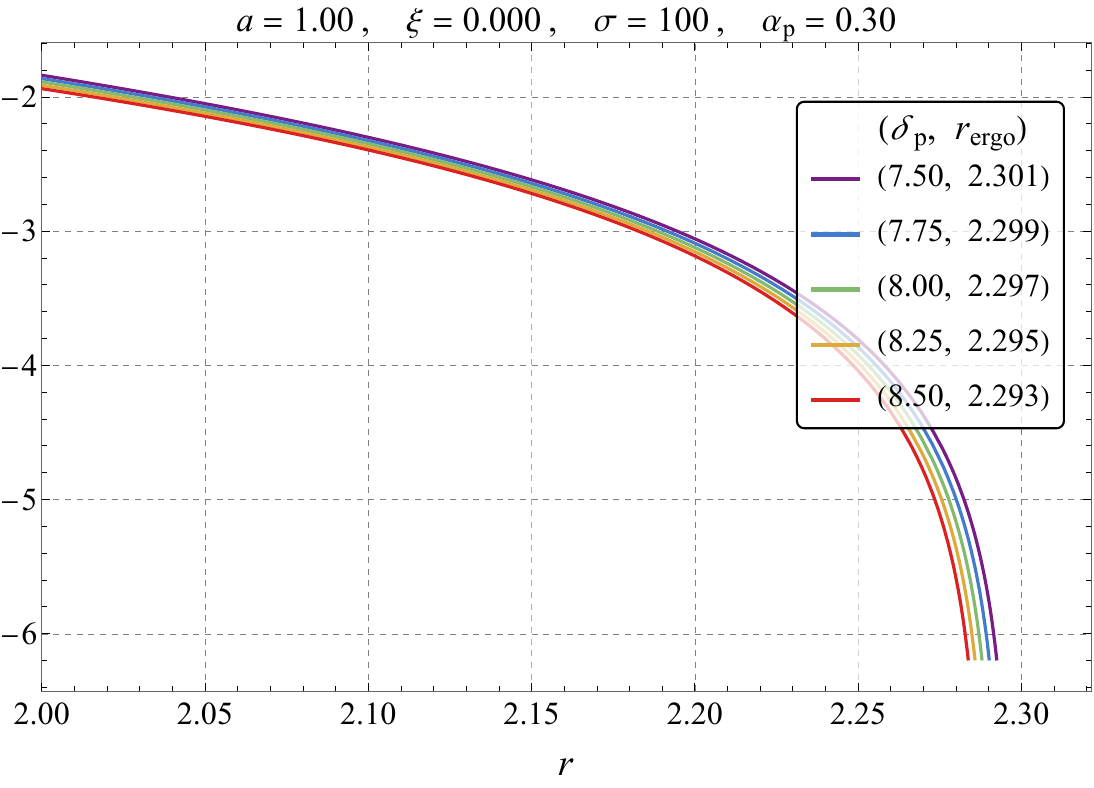}
    \caption{ \justifying Extracted Power, $\log(P_{\rm abs})$, as a function of the reconnection radius $r$ for different values of the spin parameter $a$ (left panel) and the redshift parameters $\delta_p$ (middle panel) and $\alpha_p$ (right panel). The plasma magnetization $\sigma_0=100$ and magnetic-field orientation $\xi_B=0$ are kept fixed in all panels. The corresponding ergoregion radii $r_{\rm ergo}$ are indicated in the legends, while the remaining fixed parameters are specified at the top of each panel.
    }
    \label{fig: Stable case power extracted}
\end{figure*}


For highly magnetized limit, the outflow plasma velocity $v_{out}\simeq 1$, thus the outflow lorentz factor $\gamma_{out} \sim \sqrt{\sigma_0} ({(1-{\sf g}^{2})^{3/2}}) /({1+{\sf g}^{2}}) $, suppressing the last contribution term in the above Eq.~\ref{eqn: Plunging_epsilon_TEO} by $1/\sqrt{\sigma_0}$. We thus neglected this term, then the term becomes

\begin{equation}
\begin{aligned}
\epsilon_{\pm}
\simeq{}&
\frac{(1-{\sf g}^{2})^{3/2}} {1+{\sf g}^{2}} \sqrt{\sigma_0}
\Bigg[ \tilde{E}_{\rm{I}} 
\pm \left((\tilde{E}_{\rm{I}}-\tilde{L}_{\rm{I}}\omega)\hat{v}_K
+ \frac{\omega\tilde{L}_{\rm{I}}}{\hat{v}_K} \right)\cos\xi_B
\\
&
 \mp \frac{r\omega\hat{v}_K^{(r)}} {\hat{v}_K} \sin\xi_B \Bigg].
\label{eqn: Plunging_epsilon_large_sigma}
\end{aligned}
\end{equation}

The above plasmoid energy in Eq.~(\ref{eqn: Plunging_epsilon_large_sigma}) of the form of 
\begin{equation}
    \epsilon_{\pm}= C_1[\tilde{E}_{\rm{I}} + A_1 Cos \xi_B + A_2 Sin \xi_B]
\end{equation}
where
\begin{equation*}
    \begin{aligned}
        A_1= & \pm \left((\tilde{E}_{\rm{I}}-\tilde{L}_{\rm{I}}\omega)\hat{v}_K
+ \frac{\omega\tilde{L}_{\rm{I}}}{\hat{v}_K} \right) \\
C_1= & \frac{(1-{\sf g}^{2})^{3/2}} {1+{\sf g}^{2}} \sqrt{\sigma_0}, \quad
A_2=   \mp \frac{r\omega\hat{v}_K^{(r)}} {\hat{v}_K}
    \end{aligned}
\end{equation*}
We can clearly see that $d\epsilon_+/d{\xi_B} = -d\epsilon_-/d{\xi_B}$, showing that the two plasmoids has opposite $\xi_B$ dependence. In the high magnetized limit, the energy per enthalphy is governed by the orbital energy and angular momentum of plunging plasma. The two branches of $\epsilon_{\pm}$ observed differences from the terms proportional to $\rm{cos}\,\xi_B$ and $\rm{sin}\,\xi_B$. Thus, the compact equation has the form $\epsilon_{\pm} \propto \sqrt{\sigma_0}$, increasing the magnetization enhances the energy contrast between the two reconnection outflows. For spin parameter $a=0.65$ we investigated the radial properties of plasma for several WH parameters $(\alpha_p, \delta_p)$, the radial velocity $U_K^r$ exhibits a strong dependence on parameters. The magnetic field orientation also varies substantially throughout the plunging region and approaches zero as the plasma moves towards ISCO.

\begin{figure*}
\centering

\begin{minipage}{0.48\linewidth}
\centering
\includegraphics[width=\linewidth]{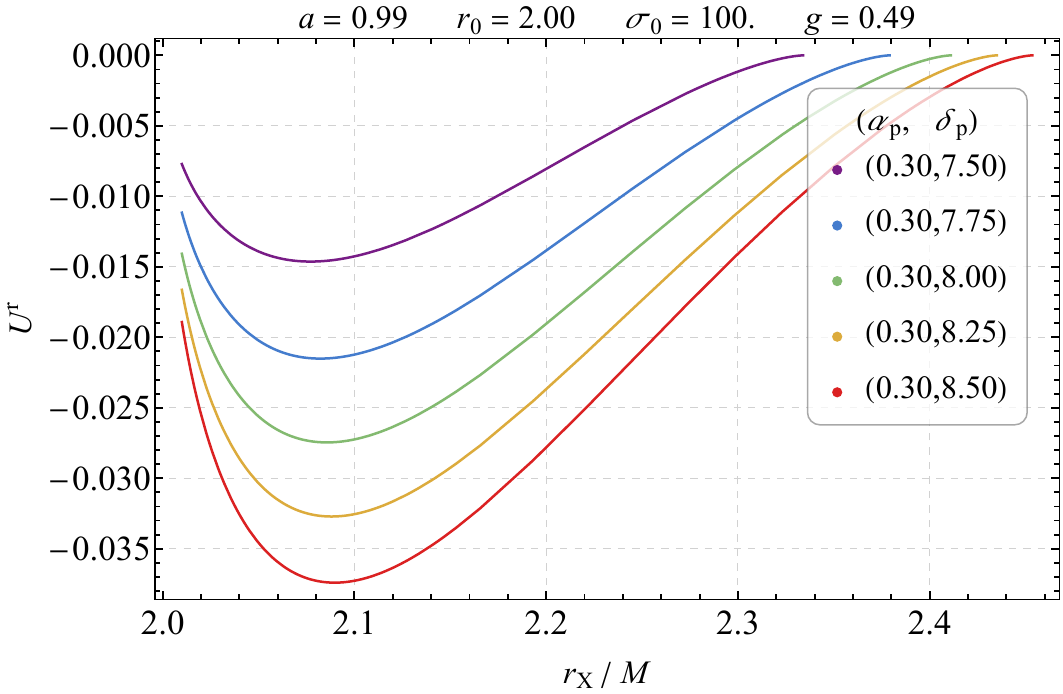}
\end{minipage}%
\hspace{0.1 cm}
\begin{minipage}{0.48\linewidth}
\centering
\includegraphics[width=\linewidth]{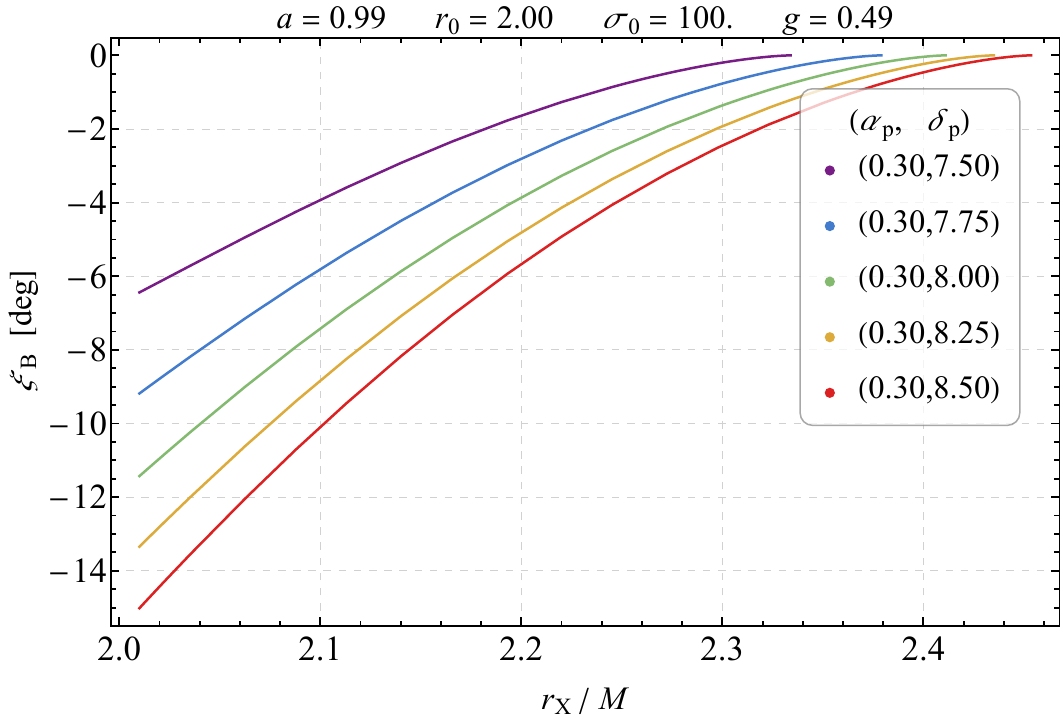}
\end{minipage}
\begin{minipage}{0.48\linewidth}
\centering
\includegraphics[width=\linewidth]{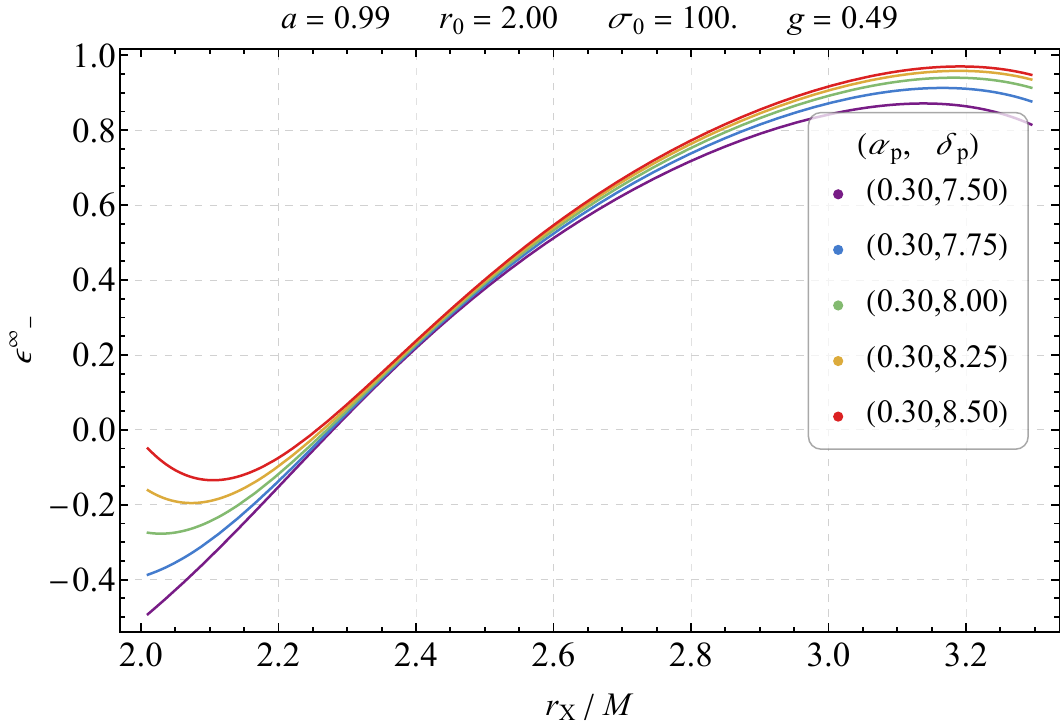}
\end{minipage}%
\hspace{0.1 cm}
\begin{minipage}{0.48\linewidth}
\centering
\includegraphics[width=\linewidth]{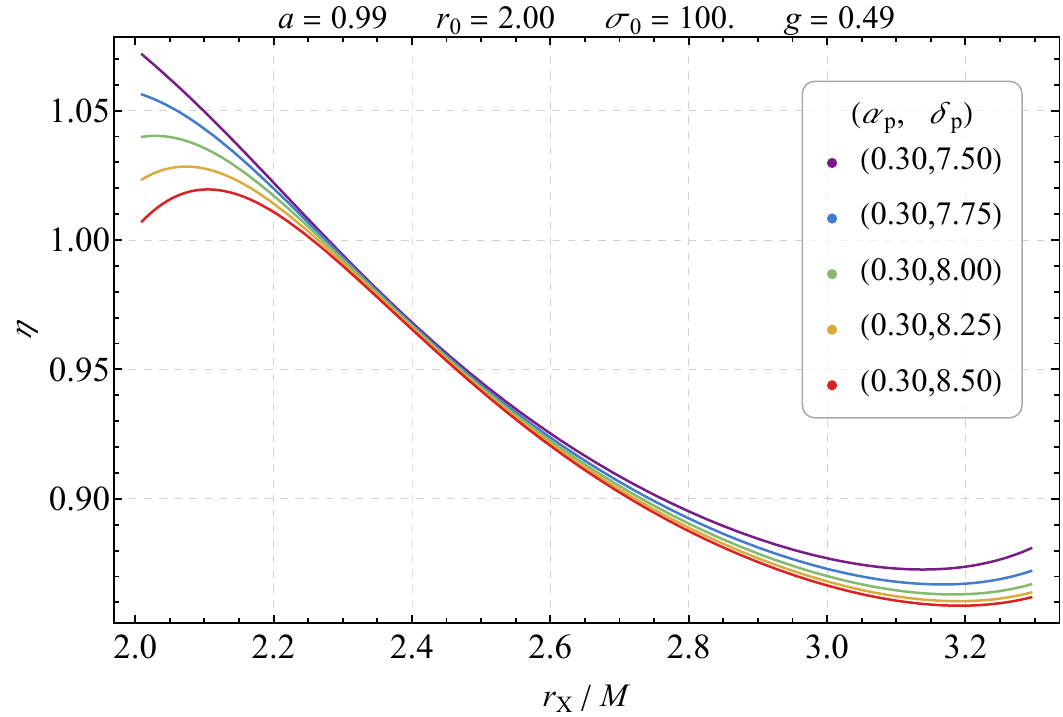}
\end{minipage}

  \caption{Radial dependence of plunging plasma Velocity $U^r$ (upper left) and magnetic field orientation angle $\xi_{B}$ (upper right), energy per unit enthalpy for decelarted plasma $\epsilon_-$ (lower left) and Efficiency $\eta$ (lower right) as a function of $r_{X}/M$.}
  \label{Plunging orbit images}
\end{figure*}

\section{Efficiency of energy extraction}\label{sec:Effi_EE}

The feasibility of energy extraction via the CA process from the TWH can be further characterized by the reconnection efficiency, measuring the carried out energy in reference to the total energy of the two, and is defined as,

\begin{equation}
    \eta_{CA} = \frac{\epsilon_{+}^{\infty}}{ \epsilon_{+}^{\infty}+ \epsilon_{-}^{\infty}}
    \label{eqn:eta_ca}
\end{equation}

Eq.~(\ref{eqn: Energy extraction conditon}) provides the necessary condition to extract energy, where efficiency $\eta_{CA}>1$. In case of a circular plasma orbits Fig.~\ref{efficiency vs r}  observed that the reconnection occurs near the throat has higher efficiency. Efficiency variation with r as a function of $(a,\sigma_0,\alpha_p,\delta_p)$ shows that for $(\sigma_0, \alpha_p)$ the fall is of $1/r$ but for the parameter $a$,the efficiency for higher spin parameter falls off rapidly as compared to lower spin. The inverse happens, with $\delta_p$, as the efficiency falls off rapidly for lower $\delta_p$.
Reconnection in the large-magnetization regime shows that the asymptotic form becomes saturated and independent of the $\sigma_0$ factor. Further increasing $\sigma_0$ has little to no change in efficiency, and the resultant equatorial reconnection efficiency becomes

\begin{equation}
    \eta_{CA}= \frac{1}{2} \Bigg[ 1+ \frac{
\Omega_K r\cos\xi_B }{\displaystyle \mathcal{N}(r) +
\frac{ 2a\left(-2a+r^3\Omega_K\right) }{
\mathcal{N}(r)r^4}}\Bigg]
\end{equation}
The saturated efficiency still exhibits a nontrivial dependence on the redshift factor and the spin parameter.  For different '$a$' values, the efficiency remains relatively high (close to or above 0.98) across the range of 'r' plotted. Crucially, for larger $a$, efficiencies exceed 1 for far reconnection points, as visible in Fig.~\ref{efficiency vs different para}. The $\eta_{\rm{CA}}$ has monotonic dependence on $(\alpha_p, \delta_p)$,
\begin{equation}
\left.\frac{\partial \eta_{\rm CA}}{\partial \alpha_p}\right|_{a,\delta_p,\sigma_0}>0,
\qquad
\left.\frac{\partial \eta_{\rm CA}}{\partial \delta_p}\right|_{a,\alpha_p,\sigma_0}<0,
\qquad
\eta_{\rm CA}>0.
\end{equation}

This trend indicates that the fine-tuning of the redshift parameters can provide the same results as KBH for the same spin $a$. To compare the efficiency of magnetic reconnection from KBH and WH, we observe these two at different parameters in Table \ref{Tab: Circular Plasma Talbe}, $(i)$ Extremal condition for different $(\alpha_p, \delta_p)$ parameters, it shows that for an increase in $\delta_p$, efficiency is decreasing for  and $(ii)$ condition for different spin parameters, where we compare the efficiency of the two in the table.

\begin{table*}[t]
\caption{
Circular-orbit plasma; Comparison with KBH.\\
Fixed Parameters: \qquad
$a_{\rm WH}=a_{\rm Kerr}=0.9999$, $r_0=2$, $\sigma_0=100$, $p/w=1/4$, $U_{\rm in}=0.1$, and $\xi=\pi/12$.\\
Kerr observed value: \quad
$\eta_{\rm Kerr}^{\rm max}=1.3731$ and
$P_{\rm extr}^{\rm Kerr}/w_0=1.3953$.
}
\label{tab:CA_circular}


\begin{ruledtabular}
\begin{tabular}{ccccccc}
$(\alpha_p,\delta_p)$ &
$r_{\rm SLS}$ &
$r_X$ range $[r_{\rm inner},r_{\rm erg}]$ &
$\eta_{\max}$ &
$\eta_{\max}/\eta_{\rm Kerr}^{\max}$ &
$P_{\rm extr}^{\rm WH}$ &
$P_{\rm extr}^{\rm WH}/P_{\rm extr}^{\rm Kerr}$
\\
\hline
(0.30,7.50) & 2.3012 & $[2.020,\,2.235]$ & 1.0677 & 0.7776 & 0.1131 & 0.0811 \\
(0.30,7.75) & 2.2990 & $[2.020,\,2.233]$ & 1.0648 & 0.7755 & 0.1094 & 0.0784 \\
(0.30,8.00) & 2.2968 & $[2.020,\,2.230]$ & 1.0621 & 0.7735 & 0.1058 & 0.0758 \\
(0.30,8.25) & 2.2947 & $[2.020,\,2.228]$ & 1.0594 & 0.7715 & 0.1022 & 0.0732 \\
(0.30,8.50) & 2.2926 & $[2.020,\,2.225]$ & 1.0567 & 0.7696 & 0.0987 & 0.0707 \\
(0.30,8.75) & 2.2907 & $[2.020,\,2.224]$ & 1.0542 & 0.7677 & 0.0953 & 0.0683 \\
\end{tabular}
\end{ruledtabular}

\vspace{1.2em}

\parbox{\textwidth}{
\raggedright
Fixed Parameters: \qquad
$(\alpha_p,\delta_p)=(1,1)$, $r_0=2$, $\sigma_0=100$, $p/w=1/4$, $U_{\rm in}=0.1$, and $\xi=0$.\\
Kerr observed value: \quad
$a_{\rm Kerr}=1$ (evaluated numerically at $a_{\rm Kerr}=0.9999$),
$\eta_{\rm Kerr}^{\rm max}=1.403917$, and
$P_{\rm extr}^{\rm Kerr}/w_0=1.511242$.
}

\vspace{0.7em}


\begin{ruledtabular}
\begin{tabular}{ccccccc}
$a_{\rm WH}$ &
$r_{\rm SLS}$ &
$r_X$ range $[r_{\rm inner},r_{\rm erg}]$ &
$\eta_{\max}$ &
$\eta_{\max}/\eta_{\rm Kerr}^{\max}$ &
$P_{\rm extr}^{\rm WH}$&
$P_{\rm extr}^{\rm WH}/P_{\rm extr}^{\rm Kerr}$
\\
\hline
0.27 & --     & --                    & --      & --      & --      & --      \\
0.33 & 2.1029 & $[2.010,\,2.103]$ & 1.03008 & 0.73372 & 0.00632 & 0.00418 \\
0.49 & 2.3330 & $[2.010,\,2.333]$ & 1.15302 & 0.82129 & 0.10493 & 0.06943 \\
0.74 & 2.6144 & $[2.010,\,2.614]$ & 1.38524 & 0.98669 & 0.50744 & 0.33578 \\
0.99 & 2.8433 & $[2.010,\,2.843]$ & 1.63620 & 1.16546 & 1.19780 & 0.79259 \\
1.20 & 3.0104 & $[2.010,\,3.010]$ & 1.85334 & 1.32012 & 1.98510 & 1.31356 \\
1.40 & 3.1545 & $[2.010,\,3.155]$ & 2.06305 & 1.46950 & 2.90139 & 1.91987 \\
\end{tabular}
\end{ruledtabular}
\label{Tab: Circular Plasma Talbe}
\end{table*}
 For large $\sigma_0$ efficiency in plunging case takes the simple form as the denominator becomes $\epsilon_- + \epsilon_+ = 2 C_1 \tilde{E}_{\rm{I}}$. Therefore, the resulting efficiency takes the form 

\begin{equation}
    \eta = \frac{1}{2}\Big[    1 +      \frac{A _1\rm{ Cos\, {\xi_B} - B_1 Sin \,{\xi_B}}}{\tilde{E}_{\rm{I}}}     \Big]
\end{equation}
Fig.~\ref{Plunging orbit images}, shows the efficiency $\eta\simeq(1.02\text{-}1.07)$ in the throat's vicinity and decreases with increase in reconnection radius, eventually falling below $1$, $\delta_p$ suppresses the near thraot efficiency, with the increase in the plunging velocity. In contrast to stable accretion disk efficiency, $\xi_B$ which depends on both azimuthal and radial components of upstream plasma velocity,  providing an additional contribution to energy asymmetry between the two reconnecting plasma flows. Consequently, local efficiency depends on the orientation angle and radial position inside the ISCO.
To assess the effect of plunging motion, we compare the local reconnection efficiency obtained for the present TWH geometry with the Kerr geometry for both stable and plunging plasma in Table.~\ref{Tab: Circular Plasma Talbe} and \ref{tab:CA_plunging}. Since the comparison concerns local reconnection efficiency, we compared the dimensionless efficiency. The comparison is for different spin and redshift parameters for large magnetization.

\section{Power Extraction}\label{sec:PE}

The absorbing power of the system is quite important, since it tells how strongly the WH can take in the negative-energy part of the plasma. This depends on the rate at which the decelerated plasma falls into the WH. From simple energy-conservation arguments, a larger absorbing power usually means that the outgoing plasma can carry away more energy. For case of stable circular plasma, the power extraction rate per enthalpy is \cite{ComissoAsenjo2021Reconnection}

\begin{equation}
    \mathcal{P}_{\rm{extr}}= \frac{P_{\rm{extr}}}{w_0}=- \epsilon^{\infty}_{-}A_{\rm{inf}}U_{\rm{inf}}
    \label{eqn: extracted power main}
\end{equation}

with $w_{0}$ the upstream enthalpy density, $U_{\rm inf}$ the dimensionless inflow speed into the reconnection layer, where $ U_{\rm{inf}}=O(10^{-1})$ and $O(10^{-2})$  for collisionless and Collisional regime respectively and $A_{\rm inf}$ the cross-sectional area feeding it which is given as

\begin{equation}
A_{\rm{inf}} \sim 
\begin{cases}
\left( r_{\text{SLS}}^{+} \right)^2 - r_{\text{ph}}^2, & \text{with photon orbit}, \\
\left( r_{\text{SLS}}^{+} \right)^2, & \text{without photon orbit}.
\end{cases}\label{eq:Ainf}
\end{equation}

$r^{+}_{erg}$ and $r_{ph}$ are the SLS and photon orbit of the WH, respectively. The static limit surface satisfies $\mathcal{N}(r^{+}_{\rm SLS})
=2J/(r^{+}_{\rm SLS})^{2}$, so that, with no expansion of $r^{+}_{\rm SLS}$
required,
\begin{equation}
  \mathcal{A}_{\rm inf}=\bigl(r^{+}_{\rm SLS}\bigr)^{2}
   =\frac{2J}{\mathcal{N}(r^{+}_{\rm SLS})}
   =\frac{a\,r_{0}^{2}}{2\,\mathcal{N}(r^{+}_{\rm SLS})}
   \;\xrightarrow[a\to\infty]{}\;\frac{a\,r_{0}^{2}}{2},
\end{equation}
the limit following because $r^{+}_{\rm SLS}\to\infty$ and hence $\mathcal{N}\to1$. Equivalently, the ZAMO shift is exactly luminal on the static limit surface: $\beta^{\phi}=r\omega/\mathcal{N}=1$ there, so the ergoregion is precisely the region in which $\beta^{\phi}>1$. For $\xi\to0$ and $\sigma_{0}\gg1$, Eq.~(\ref{eqn: extracted power main}) becomes
\begin{equation}
 \mathcal{P}_{\rm extr}=U_{\rm inf}\sqrt{\sigma_{0}}\;
    \hat\gamma_{K}\bigl[r_{}\omega(r_{})-\mathcal{N}(r_{})\bigr]
    \bigl[1-\hat v_{K}(r_{})\bigr]\,
    \frac{a\,r_{0}^{2}}{2\,\mathcal{N}(r^{+}_{\rm SLS})},
\end{equation}
whose only transcendental content is one evaluation of the lapse at the static limit surface. With reconnection region $r_{}\to r_{0}$ and $a\gg1$, where $\hat v_{K}(r_{0})=2\mathcal{N}_{0}(1+\alpha_{p}\delta_{p})/3a\to0$,
\begin{equation}
 \mathcal{P}_{\rm extr}\;\longrightarrow\;
   U_{\rm inf}\,m_{\rm ADM}^{2}\,a^{2}\sqrt{\sigma_{0}} .
\end{equation}
Fig.~\ref{fig: Stable case power extracted}, considers the case for $a>1$, the extracted power reaches its maximum at $r=r_0$ and steadily decreases as reconnection occurs further away from the throat. For the extremal limit, Table \ref{tab:power} shows the variation for the redshift parameter in the highly magnetized regime; the first Table shows that for the high $\delta_p$ parameter, $\mathcal{P}_{\rm{extr}}$ decreases. The second table shows $(a,\mathcal{P}_{\rm{extr}})$ variation for fixed redshift parameters, and $\mathcal{P}_{\rm{extr}}$ increases substantially with  $a$. For the extremal Kerr limit, where $(\alpha_p,\delta_p)= (1,1)$,  efficiency $\eta_{\rm{max}}$ is higher than the Kerr, but $\mathcal{P}_{\rm{extr}}$ isn't. It's due to the fact that the reconnection area as compared to KBH is smaller. 

The stable accretion case described matter in circular motion, but it doesn't account for the plasma stability below the ergoregion and the mass plunging towards the compact object. To discuss the extracted power in the Plunging scenario, we first assume that the circular-orbit approximation used in the stable thin disk presented in CA model is replaced with the thin-disk model of Harko\cite{Harko2009} outside the marginally stable orbit, as it will retain the outer disk as the standard radiatively efficient Novikov–Thorne-type disk and use it to compare the plasma accretion rate and disk luminosity outside $r_{\rm{I}}$, and below this the plunging region is then treated a dynamical region in which the plasma flows inward while keeping the continuity with accretion flow supplied by the outer disk. In the standard Harko no-torque model, no additional thin-disk radiative flux is assigned to this region, but we assume that plunging plasma is present below the ISCO and connect the mass flow to the plunging-plasma case by making the following assumptions.

\begin{figure*}
    \centering
     \includegraphics[width=0.45\textwidth]{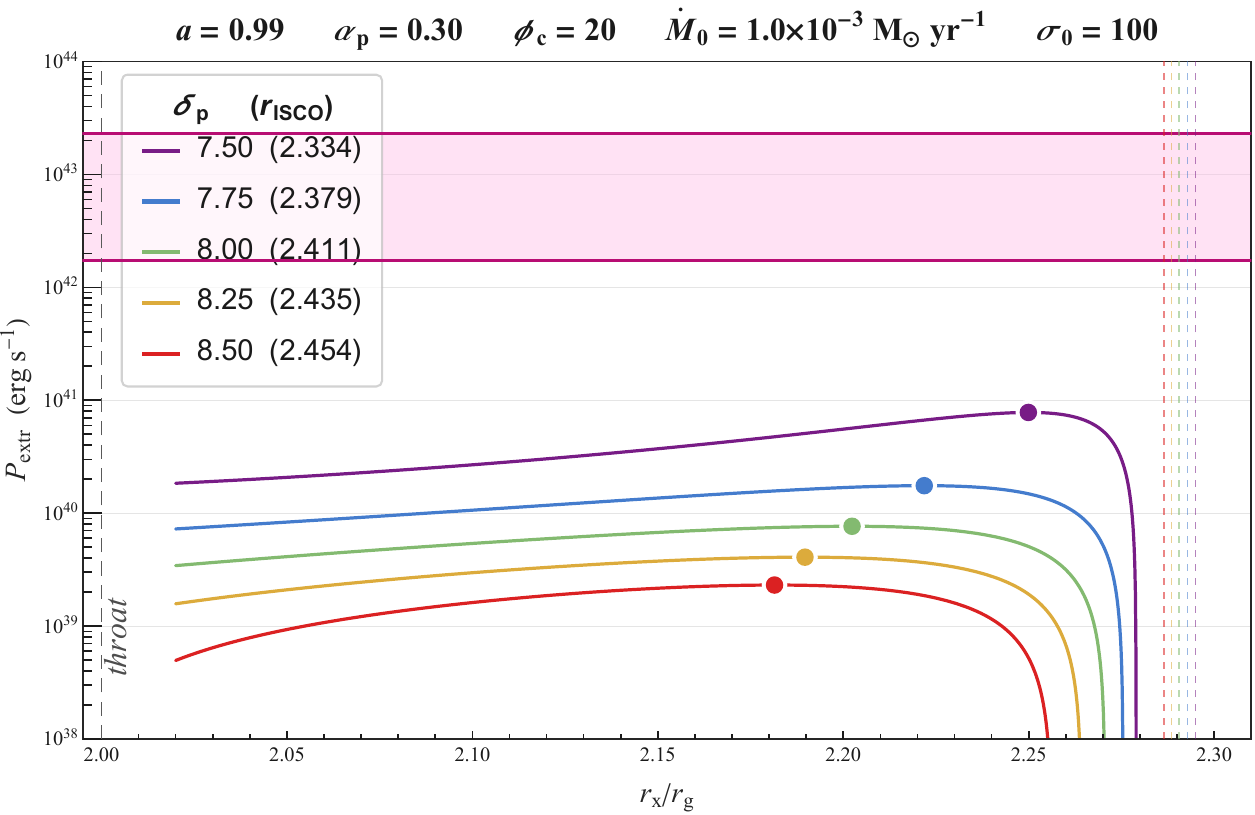}
     \includegraphics[width=0.45\textwidth]{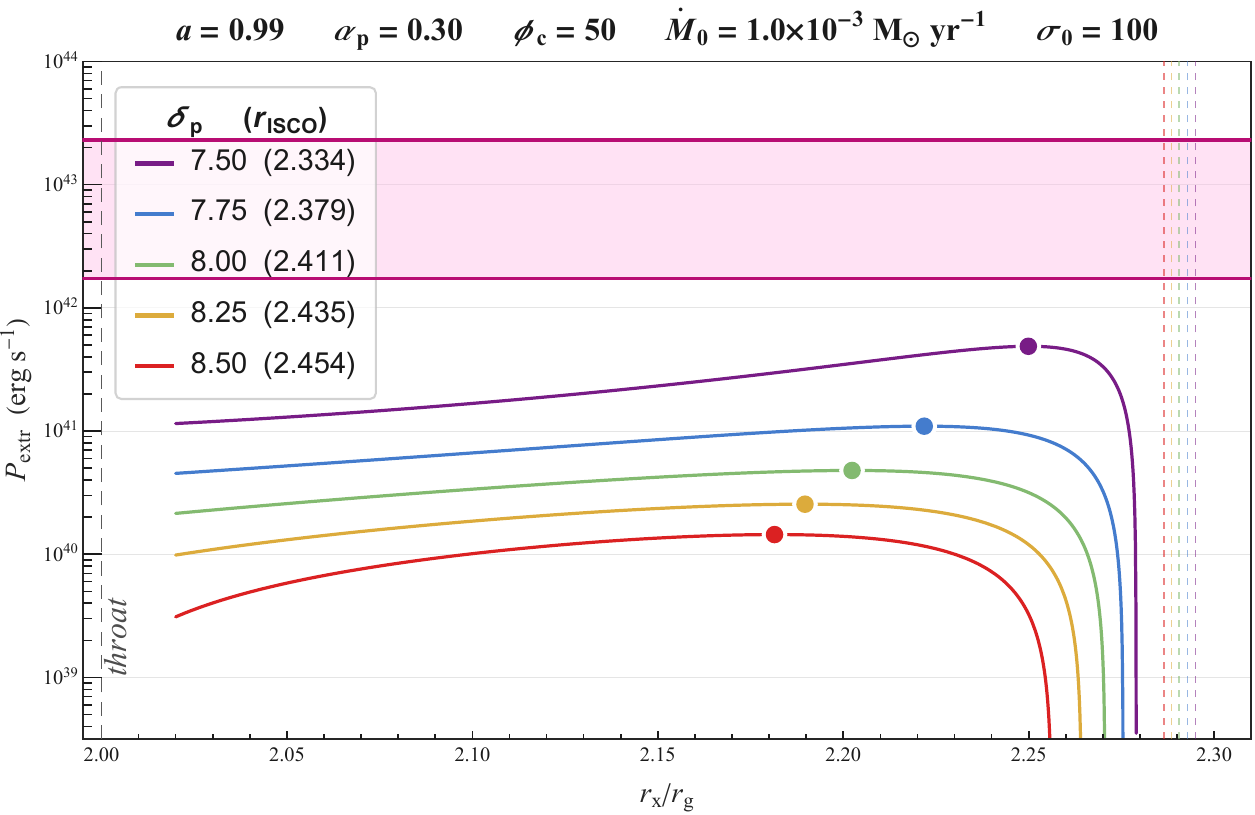}  
  \includegraphics[width=0.45\textwidth]{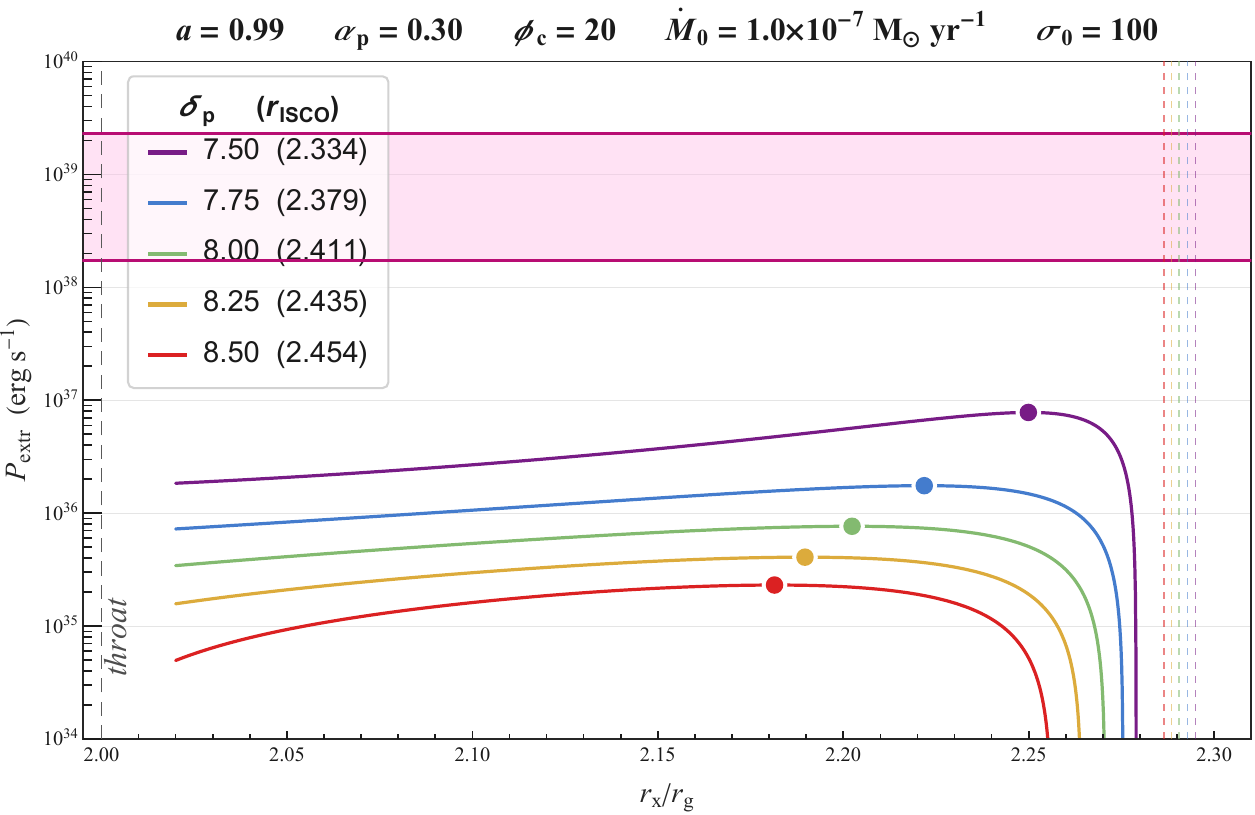}  
       \includegraphics[width=0.45\textwidth]{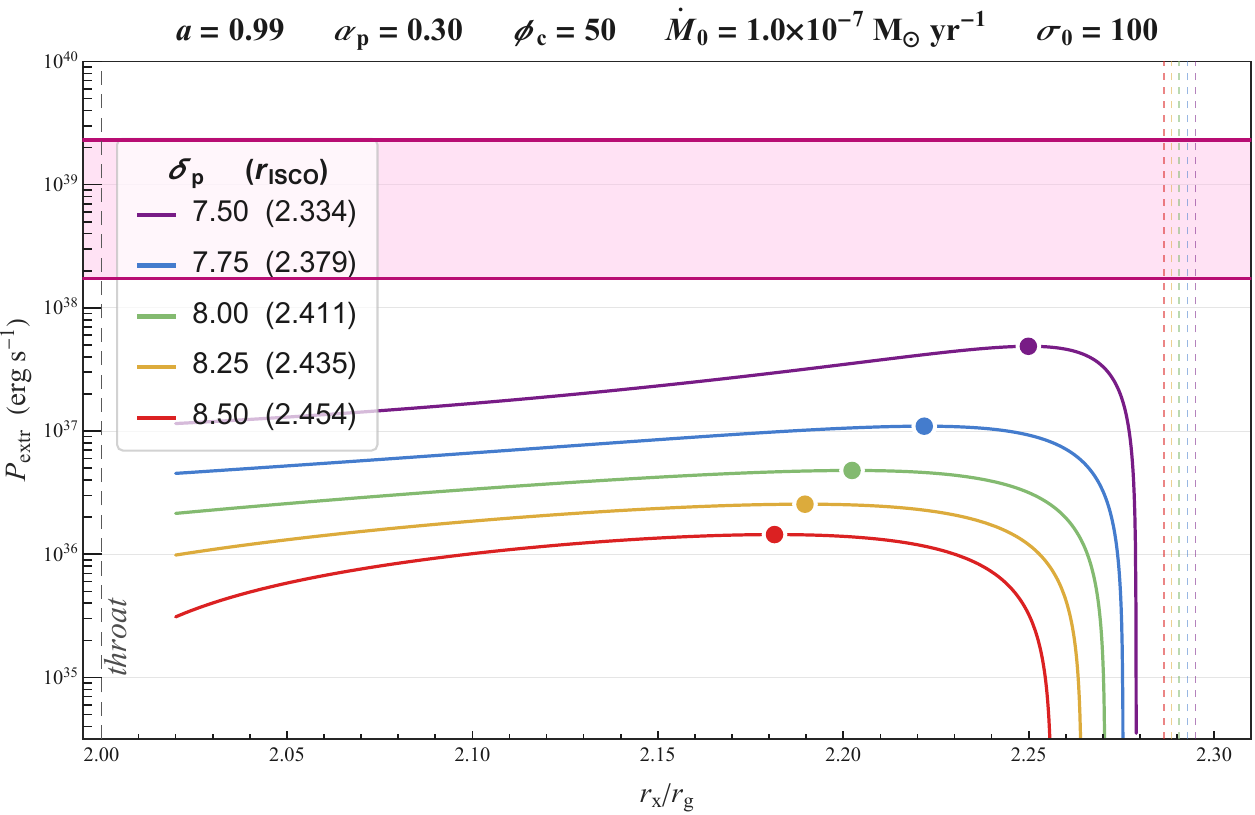}
       
    \caption{\justifying~
    Dependence of \(P_{\mathrm{extr}}\) on the reconnection radius \(r\) for the plunging plasma region case. Panels (a) and (b) correspond to M87*, whereas panels (c)--(d) correspond to Sgr A*. The red-shaded region indicates the luminosity range obtained in Fig.~\ref{fig:Flux}. For M87*, the values used are \(M_{\mathrm{M87}} = 6.5 \times 10^{9}\,M_{\odot}\) and \(\dot{M}_{\mathrm{M87}} = 10^{-3}\,M_{\odot}\,\mathrm{yr}^{-1}\), while for Sgr A*, the values are \(M_{\mathrm{SgrA}} = 4.0 \times 10^{6}\,M_{\odot}\) and \(\dot{M}_{\mathrm{SgrA}} =  10^{-7}\,M_{\odot}\,\mathrm{yr}^{-1}\). The value \(\phi_{c} = 50\) is motivated by the characteristic dimensionless magnetic flux in the magnetically arrested disk regime \cite{Tchekhovskoy2011}, while \(\phi_{c} = 20\) is adopted as a representative sub-MAD value. The vertical dashed lines (colored) represent the static limit surface.
    }
    \label{fig:different-xi}
\end{figure*}

For a relativistic accretion flow, mass conservation is $\nabla_{\mu}(\rho_o U^{\mu})=0$ , The mass conservation applied to the thin disk and the constant mass flow equation is obtained as Eq.~(\ref{eqn: Mdot Formula}), so we extended  mass flux into the plunging region, which gives $  \dot{M}_{\rm{plunging}} = \dot{M}_0$ provided there is no appreciable mass loss between ISCO and the reconnection region. To connect the magnetic flux to the accretion flow, we needed a dimensionless magnetic flux parameter used in GRMHD as given by \cite{Tchekhovskoy2011} as

\begin{equation}
    \phi_c
    =
    \frac{\Phi_c}
    {\sqrt{\dot{M}_0 r_g^2}} ,
    \label{eq:phi_c}
\end{equation}
Where $\Phi_c$ is the magnetic flux associated with the characteristic throat surface and $r_{\rm g}=GM/c^{2}$,the Gravitational radius in natural units becomes $M$. $ \phi_c$ is the dimensionless parameter providing the characteristic value for the MAD and SANE models (For KBH $a\simeq0.99$, the MAD model has the characteristic value $\phi_{\rm BH}\simeq47$).  Since the present spacetime is horizonless and no GRMHD calibration for the corresponding magnetic flux exists for rotating WH, we treat this parameter as a free range of values. 

Connecting the flux with the reconnecting field, we take the area for a surface of constant $t$ and $r$; the area of a two sphere is, $dA=\sqrt{g_{\theta\theta}g_{\phi\phi}}\,
d\theta\,d\phi$, therefore, the magnetic flux through one hemisphere is then

\begin{equation}
\begin{aligned}
    \Phi_c(r)
& = \int_{0}^{2\pi}\int_{0}^{\pi/2} B^{\hat r}.  dA  \\
& = \int_{0}^{2\pi}\int_{0}^{\pi/2} B^{\hat r}\, r^2\sin\theta\, d\theta\,d\phi .
\end{aligned}
\label{eq:magnetic_flux}
\end{equation}
The radial ZAMO component is given in \cite{Chen2024} as
\begin{equation}
B^{\hat r} = \frac{B_0}{\hat v_K}
\left( \hat v_K^{(\phi)}\sin\xi_B
+ \hat\gamma_s\hat v_K^{(r)}\cos\xi_B \right)
\end{equation}
Substituting the radial ZAMO component in the flux form gives
\begin{equation}
\Phi_c(r) = 2\pi r^2 \frac{B_0}{\hat v_K} \left(\hat v_K^{(\phi)}\sin\xi_B + \hat\gamma_s\hat v_K^{(r)}\cos\xi_B \right)
\label{eqn:flux and B0}
\end{equation}

For a circular orbit, there is no radial motion, thus for $U^r=0$, the radial field becomes $\left|B^{\hat r}\right|=B_0\left|\sin\xi_B\right|$ , and similarly the flux $\Phi_c $ becomes $2\pi r^2B_0\left|\sin\xi_B\right|$. Eq.~(\ref{eq:phi_c}) and (\ref{eqn:flux and B0}) provide the relation between magnetic flux and the dimensionless parameter, $\phi_c$ and using the relation between the enthalpy density and the magnetic field
\begin{equation}
  \sigma_{0}=\frac{B_{0}^{2}}{4\pi w_{0}}
  \qquad \text{then}\qquad
  w_{0}=\frac{B_{0}^{2}}{4\pi\sigma_{0}},
  \label{eq:sigma0}
\end{equation}
 the enthalpy in Eq.~(\ref{eq:sigma0}) becomes, 

\begin{equation}
w_0 = \frac{\hat v_K^{\,2}\phi_c^2\dot M_0 r_g^2
}{16\pi^3\sigma_0 r^4\left(
\hat v_K^{(\phi)}\sin\xi_B + \hat\gamma_s\hat v_K^{(r)}\cos\xi_B \right)^2
}
    \label{eq:w0_Mdot}
\end{equation}

Substituting Eq.~\eqref{eq:w0_Mdot} into the CA power expression in Eq.~\eqref{eqn: extracted power main}, we obtain
\begin{equation}
\begin{aligned}
P_{\rm extr} = -\epsilon_-^\infty
\left[\frac{\hat v_K^{\,2}\phi_c^2\dot M_0 r_g^2
}{16\pi^3\sigma_0 r^4\left( \hat v_K^{(\phi)}\sin\xi_B
+\hat\gamma_s\hat v_K^{(r)}\cos\xi_B\right)^2} \right] A_{\rm in}U_{\rm in}
\label{eq:Pextr_Mdot}
\end{aligned}
\end{equation}

{\color{magenta}
\begin{table*}[t]
\centering
\caption{Power extracted using MR through two different spacetimes in
the collisionless region, with the photon orbit inside the ergoregion
for both spacetimes. We use $\xi\to0$ and $\sigma_{0}\to100$; we also
keep the photon orbit for WH as $r_{\rm ph}\to r_{0}$.
The ratio $R_{p}=P_{\rm extr}/P_{\rm Kerr}$ depends on which mass the
comparison Kerr black hole (KBH) is matched to. Columns 5--7 give the
ratio at matched ADM mass and at matched far-field mass
$M_{\infty}=\lambda m_{\rm ADM}$ for the two values of $\lambda$ used
here: $\lambda=2$ for $\delta_{p}>1$ and $\lambda=4$ at
$\delta_{p}=1$, $\alpha_{p}=1$. Since $P_{\rm extr}$ is linear in the
area $\mathcal{A}_{\rm inf}$ and the area scales as $M^{2}$, matching
the far-field mass multiplies $P_{\rm Kerr}$ by $\lambda^{2}$ and
therefore divides $R_{p}$ by $\lambda^{2}$.}
\label{tab:power}

\begin{ruledtabular}
\begin{tabular}{ccccccc}
 & & & &
 \multicolumn{3}{c}{$R_p=P_{\rm WH}/P_{\rm KBH}$}
 \\
  \cmidrule(lr){5-7}
$a$
& $r_{\rm ph}^{\rm KBH}$
& $\log_{10}P_{\rm KBH}$
& $\log_{10}P_{\rm WH}$
& $m_{\rm ADM}=1$
& $M_\infty=2$
& $M_\infty=4$
\\
\hline
0.960 & 1.3435 & $-0.96$ & $-0.49$
& 2.95  & 0.738 & 0.184 \\

0.980 & 1.2395 & $-0.52$ & $-0.43$
& 1.23  & 0.308 & 0.077 \\

0.990 & 1.1676 & $-0.24$ & $-0.41$
& 0.676 & 0.169 & 0.042 \\

0.995 & 1.1177 & $-0.03$ & $-0.37$
& 0.457 & 0.114 & 0.029 \\
\end{tabular}
\end{ruledtabular}
\end{table*}

}
For the plunging case, $A_{\rm in}$ represents the radial region in which the CA extraction process is effective. But the effective reconnection region is not the complete region, so certainly the region of the area is not the same as the stable accretion region,
\begin{equation}
A_{\rm in}= r_{\rm upper}^{\,2} - r_{\rm lower}^{\,2},
\end{equation}

where $r_{\rm upper}$ is the outermost radius satisfying the negative-energy condition, limited by $r_{\rm I}$, and $r_{\rm lower}$ is the critical radius above which the positive-energy plasmoid can escape. Thus,

\begin{equation}
A_{\rm in} = \left[\min\left(r_{\rm I},r_{ergo}\right)\right]^2 - r_{\rm 0}^{\,2}.
\end{equation}

In cgs units, the extracted power becomes 

\begin{equation}
\begin{aligned}
P_{\rm extr}^{\rm cgs}
&=-\epsilon_-^\infty\left[\frac{\hat v_K^{\,2}\,\phi_c^2\dot{M}_0 r_g^2 c^2}{16\pi^3\sigma_0 r^4\left(\hat v_K^{(\phi)}\sin\xi_B
+\hat\gamma_s\hat v_K^{(r)}\cos\xi_B
\right)^2}\right]\\
&\qquad\times\Big(\left[\min\left(r_{\rm I},r_{\rm ergo}\right)\right]^2
-r_0^2\Big)U_{\rm in}.
\end{aligned}
\label{eq:Pextr_cgs}
\end{equation}
The resulting extracted power is evaluated in Table.~\ref{tab:CA_plunging}, and we obtain the extracted power $P_{\rm{extr}}^{\rm{max}}$ and is compared with the Luminosity range as obtained in Fig.~\ref{fig:Flux} as visible in Fig.~\ref{fig:different-xi}. In the table, the extracted power is not compared to $P_{\rm{extr}}^{\rm{Kerr}}$, which becomes singular as it reaches ISCO due to the fact that the orientation angle $\xi_B\rightarrow0$  inside the reconnection region while the radial field remains finite.

The reconnection power is compared with the Peak spectral luminosity in Table.~\ref{fig:different-xi}, where the reconnection in the whole energy channel represents a fraction of the peak spectral luminosity around $3.82\%$ which falls of sharply to $0.04\%$ as $\delta_p\rightarrow8.5$. While the spectral luminosity remains the same for the $\delta_p$, the extracted power becomes drastically low with it. 

The peak spectral luminosity as calculated exceeds the observational bolometric luminosity scale reported in \cite{EHT2022SgrA} around  $L_{\rm bol}^{\rm obs}\lesssim10^{36},\mathrm{erg,s^{-1}}$ for Sgr A$^*$, which is 2-3 orders of magnitude less than the calculated peak spectral luminosity. The discrepancy occurs because the thin-disk model exhibits radiatively inefficient accretion. Compared to the extracted reconnection power with the  $L_{\rm bol}^{\rm obs}$ we can see that the that the ratio $(P_{\rm{extr}}^{\rm{WH}})/L_{\rm bol}^{\rm obs} \sim 10^2$, provides a reference to measure the magnitude of the theoretical reconnection power to the observed radiative luminosity while not assuming that the entire energy is converted to luminosity.


\section{Observational Benchmarks and Constraints on the Wormhole Parameters}
\label{sec:obs}

The preceding sections deliver a prediction for the power extracted by magnetic
reconnection in the ergoregion of the rotating TWH, expressed in
geometrized units and as a function of the wormhole parameters
\begin{equation}
  \boldsymbol{\Theta}_{\rm WH}=\{a,\alpha_{p},\delta_{p},\gamma_{p},r_{0}\}
  \label{eq:thetawh}
\end{equation}
Throughout this section $M$ denotes the \emph{measured} mass of the compact
object, which is a far-field mass, while the throat radius in
Eq.~\eqref{eq:thetawh} is set by the ADM mass.  The parameter $\lambda$ in Eq.~(\ref{eq:lambda}),
is fixed by the shape parameters. The lapse of Eq.~(\ref{parameters}) gives the first for
every $\delta_{p}>1$ and the second only on the edge $\delta_{p}=1$, where its
two terms contribute to the far field at the same order. The step is a
property of the asymptotics rather than a modeling choice: the mass is read
from the coefficient of $1/r$ after $r\to\infty$, and that limit does not
commute with $\delta_{p}\to1$, so
$\lim_{\delta_{p}\to1^{+}}M_{\infty}=r_{0}$ while
$M_{\infty}|_{\delta_{p}=1}=r_{0}(1+\alpha_{p})$. We therefore
carry each configuration through
every table below at the geometry that produces its $\lambda$, rather than
varying $\lambda$ at fixed $(\alpha_{p},\delta_{p})$, which is not a
configuration of this spacetime. As Eq.~\eqref{eq:Xmod} below shows, $\lambda$
enters the delivered power as $\lambda^{-2}$ and so moves the inferred spin
linearly, $a\propto\lambda$: the mass convention is not a normalization that
divides out at the end.
To confront that prediction with data we must (i) restore physical units, (ii) identify sources whose emission could plausibly originate within a few
gravitational radii of a compact object, and (iii) establish which of them
carry enough information to constrain $\boldsymbol{\Theta}_{\rm WH}$ rather than
merely to be consistent with it. We take these in turn. The outcome is that a
single source, Sgr~A$^{*}$, provides a usable constraint; that M87$^{*}$
is reproduced only if both the near-horizon field and the spin sit at the top of
their allowed ranges, so that it functions as a bound rather than as a
measurement; and that stellar-mass and blazar comparisons, although
energetically suggestive, are excluded by a timescale argument that we make
quantitative below.


\begin{table*}[t]
\caption{\label{tab:CA_plunging}
Plunging plasma case, compared with Bolometric luminosity over the frequency range $1* 10^{10}<\nu<2*10^{19}$ calculated in Table~\ref{Table:Sgr_M87_result}.\\
Fixed parameters: \quad $r_0=2$, $\sigma_0=100$, $p/w_0=1/4$,
$U_{\rm inf}=0.1$, and $\phi_c=50$. \\
M87: \qquad $a_{\rm WH}=a_{\rm Kerr}=0.99$, $M=6.5\times10^9M_\odot$,
$\dot{M}=10^{-3}M_\odot\,{\rm yr}^{-1}$, $\eta_{\rm Kerr}^{\max}=1.1765$, and
$P_{\rm extr}^{\rm Kerr}/(w_0r_g^2c)=0.1146$. \\
Sgr A$^*$: \quad$a_{\rm WH}=a_{\rm Kerr}=0.99$, $M=4.3\times10^6M_\odot$,
$\dot{M}=10^{-7}M_\odot\,{\rm yr}^{-1}$, $\eta_{\rm Kerr}^{\max}=1.3928$, and
$P_{\rm extr}^{\rm Kerr}/(w_0r_g^2c)=0.0355$.}
\begin{ruledtabular}
\begin{tabular}{cccccccccc}
$(\alpha_p,\delta_p)$ &
$r_{\rm I}$ &
$r_E$ &
\shortstack{$r_X$ range\\$[r_{\rm inner},r_{\rm ergo}]$} &
$\eta_{\max}$ &
$r_X^{\eta_{\max}}$ &
$\eta_{\max}/\eta_{\rm Kerr}^{\max}$ &
$\dfrac{P_{\rm extr}}{w_0r_g^2c}$ &
$P_{\rm extr}\;(\mathrm{erg\,s^{-1}})$ &
$\dfrac{L_{\rm{bol}}}{P_{\rm extr}}$\\
\hline
\multicolumn{10}{c}{\textbf{M87} }\\
\hline
$(0.30,7.50)$ & 2.3340 & 2.2950 &
$[2.020,2.278]$ & 1.0694 & 2.0200 & 0.9090 &
0.0604 & $4.875\times10^{41}$ & 72\\
$(0.30,7.75)$ & 2.3791 & 2.2927 &
$[2.033,2.275]$ & 1.0538 & 2.0328 & 0.8957 &
0.0465 & $1.095\times10^{41}$ & 330\\
$(0.30,8.00)$ & 2.4111 & 2.2906 &
$[2.048,2.270]$ & 1.0399 & 2.0481 & 0.8839 &
0.0342 & $4.787\times10^{40}$ & 753\\
$(0.30,8.25)$ & 2.4350 & 2.2885 &
$[2.062,2.264]$ & 1.0284 & 2.0730 & 0.8741 &
0.0242 & $2.349\times10^{40}$ & 1536\\
$(0.30,8.50)$ & 2.4535 & 2.2864 &
$[2.075,2.256]$ & 1.0195 & 2.1047 & 0.8666 &
0.0165 & $1.445\times10^{40}$ & 2499\\
$(0.30,8.75)$ & 2.4680 & 2.2845 &
$[2.087,2.246]$ & 1.0125 & 2.1297 & 0.8607 &
0.0105 & $8.017\times10^{39}$ &4488\\
\hline
\multicolumn{10}{c}{\textbf{Sgr A$^*$}}\\
\hline
$(0.30,7.50)$ & 2.3291 & 2.3012 &
$[2.020,2.285]$ & $1.0726$ & 2.0200 & 0.7701 &
0.0645 & $7.812\times10^{37}$ &46\\
$(0.30,7.75)$ & 2.3752 & 2.2990 &
$[2.032,2.281]$ & 1.0567 & 2.0321 & 0.7587 &
0.0501 & $1.381\times10^{37}$ & 261\\
$(0.30,8.00)$ & 2.4078 & 2.2968 &
$[2.047,2.277]$ & 1.0424 & 2.0468 & 0.7484 &
0.0372 & $5.732\times10^{36}$ &629\\
$(0.30,8.25)$ & 2.4321 & 2.2947 &
$[2.061,2.272]$ & 1.0306 & 2.0733 & 0.7399 &
0.0266 & $3.016\times10^{36}$ & 1196\\
$(0.30,8.50)$ & 2.4509 & 2.2926 &
$[2.075,2.264]$ & 1.0215 & 2.1057 & 0.7334 &
0.0186 & $1.724\times10^{36}$ &2094\\
$(0.30,8.75)$ & 2.4657 & 2.2907 &
$[2.086,2.255]$ & 1.0144 & 2.1304 & 0.7283 &
0.0123 & $9.888\times10^{35}$ & 3657\\
\end{tabular}
\end{ruledtabular}
\end{table*}


\subsection{Predicted luminosity in physical units}
\label{sec:cgs}

To restore the physical units from the  dimensionless form in Eq.~(\ref{eqn: extracted power main}), we first define the area in units of the gravitational radius,
$A_{\rm inf}=\mathcal{A}_{\rm inf}r_{\rm g}^{2}$ with
$r_{\rm g}=GM/c^{2}$, restoring the inflow velocity scale $c$, and eliminating
the enthalpy density in favor of the upstream magnetization in Gaussian units in Eq.~(\ref{eq:sigma0}), the extracted power $ P^{\rm cgs}_{\rm ext}$ in cgs becomes 
\begin{equation}
  P^{\rm cgs}_{\rm ext}
  =\underbrace{\left[\frac{-\epsilon_{-}^{\infty}}{\sigma_{0}}\,
    \mathcal{A}_{\rm inf}\,U_{\rm inf}\right]}_{\displaystyle\equiv\;\mathcal{X}}
   \times\frac{B_{0}^{2}}{4\pi}
   \left(\frac{GM}{c^{2}}\right)^{2}c .
  \label{eq:Pcgs}
\end{equation}
All of the spacetime physics has been collected into the single dimensionless
number
\begin{equation}
  \mathcal{X}(\boldsymbol{\Theta}_{\rm WH},\sigma_{0},\xi,r_{X})
  \equiv\frac{-\epsilon_{-}^{\infty}}{\sigma_{0}}\,
   \mathcal{A}_{\rm inf}\,U_{\rm inf}
  \label{eq:Xdef}
\end{equation}
and everything else is dimensional. Evaluating the coefficient,
\begin{equation}  \frac{1}{4\pi}\left(\frac{GM_{\odot}}{c^{2}}\right)^{2}c
  =5.202\times10^{19}\;{\rm cm^3\,s^{-1}},
  \label{eq:coef}
\end{equation}
so that, since $1\;{\rm G}^{2}=1\;{\rm erg\,cm^{-3}}$ in Gaussian units, the luminosity radiated in an observing band $b$ is
\begin{align}
  L^{(b)}_{\rm flare}&=\epsilon^{(b)}_{\rm rad}\,
    \mathcal{P}(M,B_{0})\,\mathcal{X},
  \label{eq:Lflare}\\
  \mathcal{P}(M,B_{0})&\equiv5.202\times10^{19}
    \left(\frac{M}{M_{\odot}}\right)^{2}
    \left(\frac{B_{0}}{\rm G}\right)^{2}\;{\rm erg\,s^{-1}},
  \label{eq:pref}
\end{align}

where $\epsilon^{(b)}_{\rm rad}=f_{b}f_{\rm nt}\le1$ collects the fraction
$f_{\rm nt}$ of extracted power deposited in non-thermal particles and the
fraction $f_{b}$ radiated into the band. We emphasize that
$\eta_{\rm CA}$ of Sec.~VII is not itself a radiative efficiency:
it identifies the region in which rotational energy is being extracted and
measures the degree of plasma energization, but a band-limited comparison
requires the additional factor $\epsilon^{(b)}_{\rm rad}$.

\subsection{Benchmark sources}
\label{sec:benchmarks}

We consider four classes of source, in decreasing order of relevance.

\paragraph{Sgr~A$^{*}$.}
The Galactic Center source is the cleanest benchmark available. Its near-infrared
and X-ray flares occur on horizon-scale timescales and are routinely attributed
to particle acceleration by turbulence or reconnection
\cite{Baganoff2001,Genzel2003,DoddsEden2011,Neilsen2013,Ponti2015,Dexter2020}.
Typical X-ray flares reach $L_{X}\sim10^{34}$--$10^{35}\;{\rm erg\,s^{-1}}$ with
durations from several hundred seconds to a few hours
\cite{Neilsen2013,Ponti2015}; the brightest events reach a few
$10^{35}\;{\rm erg\,s^{-1}}$, including the $3.6\times10^{35}$ XMM-Newton flare
of \cite{Porquet2003} and the $5.2\times10^{35}$ $2$--$10$~keV flare
reported from simultaneous JWST, NuSTAR and VLA monitoring, whose delayed radio
counterpart was interpreted in terms of a reconnecting current sheet and a
flux-rope ejection \cite{YusefZadeh2026}. Interferometric astrometry with
GRAVITY resolves the flare centroid on a looped trajectory of
$\simeq150\,\mu$as with a period of $45\pm15$~min, placing the emission at
$6$--$10\,r_{\rm g}$ \cite{GRAVITY2018}, a direct measurement of the emission
radius rather than an inference from variability. We adopt
$M=(4.297\pm0.012)\times10^{6}M_{\odot}$ at $R_{0}=8.277$~kpc
\cite{GRAVITY2022}.

The upstream field is the dominant systematic. Polarimetric modeling of the
2018 July 28 flare requires a field of order $100$~G at the orbital radius of
the emitting hotspot \cite{GRAVITY2020}, whereas accretion-flow models at the
low end give $\sim10$~G. Since $L\propto B_{0}^{2}$ by Eq.~\eqref{eq:Lflare} we
therefore carry $B_{0}\simeq10$--$100$~G explicitly rather than adopting a
fiducial value; the consequences are traced in
Sec.~\ref{sec:result}.

\paragraph{M87$^{*}$.}
M87$^{*}$ provides a high-mass counterpart with an independently measured
near-horizon field. We adopt
$M=(6.5\pm0.7)\times10^{9}M_{\odot}$ and $D=16.8$~Mpc \cite{EHT2019VI}, with
$B\sim1$--$30$~G and $n_{e}\sim10^{4}$--$10^{7}\,{\rm cm^{-3}}$ from EHT
polarimetry \cite{EHT2021VIII}. During 2010 April, VERITAS detected day-scale
very-high-energy (VHE) flaring with a peak integral photon flux
$F_{N}(>E_{0})=(2.71\pm0.68)\times10^{-11}\,{\rm cm^{-2}\,s^{-1}}$ above
$E_{0}=350$~GeV, a peak photon index $\Gamma=2.19\pm0.07$, and an exponential
flux decay time of $0.90^{+0.22}_{-0.15}$~d \cite{Aliu2012}.

Converting an integral photon flux to an energy flux requires the spectral
shape. For $dN/dE=n_{0}(E/E_{0})^{-\Gamma}$,
\begin{align}
  F_{N}(>E_{0})&=\frac{n_{0}E_{0}}{\Gamma-1}\qquad(\Gamma>1),\notag\\
  F_{E}(>E_{0})&=\frac{n_{0}E_{0}^{2}}{\Gamma-2}\qquad(\Gamma>2),
  \label{eq:FNFE}
\end{align}
so that the normalization cancels in the ratio,
\begin{equation}
  F_{E}(>E_{0})=F_{N}(>E_{0})\,\frac{\Gamma-1}{\Gamma-2}\,E_{0} .
  \label{eq:FE}
\end{equation}

Eq.~\eqref{eq:FE} is singular at $\Gamma=2$, and the measured index lies
only $2.7\sigma$ above that value, so the conversion factor is strongly
non-Gaussian: a Monte Carlo over the quoted errors returns a median
$L_{\rm iso}=3.2\times10^{42}\;{\rm erg\,s^{-1}}$ with a $95\%$ interval
$[1.4,10.1]\times10^{42}$, the upper end of which is generated by draws with
$\Gamma\to2^{+}$ rather than by the data. Imposing a physical upper cutoff,
\begin{equation}
  F_{E}(E_{0},E_{\max})
  =F_{N}(>E_{0})E_{0}(\Gamma-1)\,
   \frac{(E_{\max}/E_{0})^{2-\Gamma}-1}{2-\Gamma},
  \label{eq:FEcut}
\end{equation}
regularizes the estimate for every $\Gamma$ and reduces to Eq.~\eqref{eq:FE} as
$E_{\max}\to\infty$ for $\Gamma>2$. Taking $E_{\max}=5$~TeV, the last
well-measured spectral point, we obtain
\begin{equation}
  L_{\rm VHE,iso}=\bigl(1.27\pm0.32\bigr)\times10^{42}\;{\rm erg\,s^{-1}},
  \label{eq:LM87}
\end{equation}
which is the value used below. We note that the approach of
Eq.~\eqref{eq:FEcut} to Eq.~\eqref{eq:FE} is controlled by
$(E_{\max}/E_{0})^{2-\Gamma}=(E_{\max}/E_{0})^{-0.19}$ and is therefore
extremely slow: the residual is still $5.9\%$ at $E_{\max}=10^{6}$~TeV. Quoting
the uncut value amounts to extrapolating the measured spectrum over tens of
decades in energy.

\paragraph{Cygnus X-1.}
A stellar-mass system tests the $M^{2}$ scaling of Eq.~\eqref{eq:Lflare} over eight
decades in mass. Three unusually bright INTEGRAL flares on 2023 July~10 lasted
of order ten minutes and reached peak $1$--$100$~keV luminosities
$(1.1$--$2.6)\times10^{38}\;{\rm erg\,s^{-1}}$ \cite{Thalhammer2025}, with
earlier hard X-ray outbursts of comparable peak luminosity \cite{Hurley2002}.
We adopt $M=21.2\pm2.2M_{\odot}$ at $D=2.22$~kpc \cite{MillerJones2021}.

\paragraph{Blazars.}
Minute-timescale gamma-ray flares in blazars are frequently discussed in terms
of relativistic reconnection, but their observed luminosities are strongly
Doppler boosted and the emission site is generally placed in the jet rather than
at the compact object. The 2006 TeV flare of PKS 2155-304 showed variability on
$\simeq200$~s and an apparent luminosity $\sim10^{47}\;{\rm erg\,s^{-1}}$,
requiring a Doppler factor $\delta_{\rm D}\gtrsim100$ \cite{Aharonian2007}; the
2015 June outburst of 3C 279 reached $\sim10^{49}\;{\rm erg\,s^{-1}}$ with flux
doubling in under five minutes and a minimum bulk Lorentz factor
$\Gamma_{\rm b}\simeq35$, rising to $\simeq120$ under equipartition
\cite{Ackermann2016}. Apparent and intrinsic luminosities are related by
\begin{equation}
  L_{\rm int}\simeq\frac{L_{\rm iso}}{\delta_{\rm D}^{\,p}},
  \qquad
  p=\begin{cases}3,&\text{discrete blob},\\4,&\text{steady jet}.\end{cases}
  \label{eq:beam}
\end{equation}
We take $p=4$ throughout, and quote the blazar sheet lengths in the comoving
frame, where $t_{\rm emit}=\delta_{\rm D}t_{\rm obs}$. In
Table~\ref{tab:scales} the Doppler factor is unity for every source except
these two, where the minimum value required by the observed variability is
used; the two blazar masses are order-of-magnitude estimates, so those rows are
indicative only.

\subsection{Which sources can probe the throat}
\label{sec:diagnostics}

Before any luminosity is compared, it must be established that a source could in
principle be emitting from within a few $r_{\rm g}$. Two model-independent
diagnostics decide this. The first is the Eddington ratio: a source radiating
far above $L_{\rm Edd}=1.257\times10^{38}(M/M_{\odot})\;{\rm erg\,s^{-1}}$
cannot be doing so isotropically. The second is the causality bound on the size
of the emitting region,
\begin{equation}
  R\;\le\;\frac{c\,\Delta t\,\delta_{\rm D}}{1+z},
  \label{eq:causality}
\end{equation}
expressed in units of $r_{\rm g}$. Table~\ref{tab:scales} collects both,
together with $r_{\rm g}$, the light-crossing time
$t_{\rm g}=r_{\rm g}/c=4.925\times10^{-6}(M/M_{\odot})$~s, and $L_{\rm Edd}$.

Three entries are decisive. The apparent luminosity of 3C 279 exceeds its
Eddington limit by a factor $\simeq160$, which establishes independently of any
model that its emission is beamed; PKS 2155-304 sits at $0.8L_{\rm Edd}$, with
the same implication. Both are horizon-scale by Eq.~\eqref{eq:causality} only after
a Doppler factor $\gtrsim50$ has been inserted, without it they give
$R/r_{\rm g}\simeq0.03$, which is impossible, and a region that is
horizon-sized in the frame of a flow moving at $\Gamma_{\rm b}\gtrsim35$ is not
located at the throat. Conversely, Cygnus X-1's ten-minute flares correspond to
$5.7\times10^{6}$ light-crossing times, so that Eq.~\eqref{eq:causality} permits an
emitting region of $5.7\times10^{6}r_{\rm g}$: these events are not
horizon-scale by any measure. Only Sgr~A$^{*}$ and M87$^{*}$ remain, and for
Sgr~A$^{*}$ the astrometric localization at $6$--$10\,r_{\rm g}$
\cite{GRAVITY2018} is an order of magnitude tighter than the timescale bound.

\begin{table*}[t]
	\caption{Physical scales and model-independent diagnostics for the benchmark
		sources. $r_{\rm g}=GM/c^{2}$, $t_{\rm g}=r_{\rm g}/c$,
		$L_{\rm Edd}=1.257\times10^{38}(M/M_{\odot})\;{\rm erg\,s^{-1}}$. Here $L_{\rm obs}$ is the peak luminosity in the band shown and $\Delta t$ the shortest
		well-established variability timescale in the observer frame. $R/r_{\rm g}$ is
		the causality bound Eq.~\eqref{eq:causality}.}
	\label{tab:scales}
	\begin{ruledtabular}
		\begin{tabular}{lcccccccc}
			Source & $M/M_{\odot}$ & $r_{\rm g}$ (cm) & $t_{\rm g}$ (s)
			& $L_{\rm obs}$ (erg\,s$^{-1}$) & Band & $L_{\rm obs}/L_{\rm Edd}$
			& $\delta_{\rm D}$ & $R/r_{\rm g}$\\
			\hline
			Sgr A$^{*}$ & $4.297\times10^{6}$ & $6.35\times10^{11}$ & $21.2$
			& $5.2\times10^{35}$ & $2$--$10$ keV & $9.6\times10^{-10}$ & $1$ & $85$\footnotemark[1]\\
			M87$^{*}$ & $6.5\times10^{9}$ & $9.60\times10^{14}$ & $3.20\times10^{4}$
			& $1.27\times10^{42}$ & $>350$ GeV & $1.6\times10^{-6}$ & $1$ & $2.4$\\
			Cyg X-1 & $21.2$ & $3.13\times10^{6}$ & $1.04\times10^{-4}$
			& $2.6\times10^{38}$ & $1$--$100$ keV & $9.8\times10^{-2}$ & $1$ & $5.7\times10^{6}$\\
			PKS 2155-304 & $\sim10^{9}$ & $1.48\times10^{14}$ & $4.93\times10^{3}$
			& $1.0\times10^{47}$ & $>200$ GeV & $0.80$ & $100$ & $3.6$\\
			3C 279 & $\sim5\times10^{8}$ & $7.38\times10^{13}$ & $2.46\times10^{3}$
			& $1.0\times10^{49}$ & $>100$ MeV & $159$ & $50$ & $1.6$\\
		\end{tabular}
	\end{ruledtabular}
	\footnotetext[1]{The causality bound. Interferometric astrometry localizes the
		Sgr~A$^{*}$ flare emission directly at $6$--$10\,r_{\rm g}$~\cite{GRAVITY2018},
		an order of magnitude tighter.}
\end{table*}

\subsection{What the observations demand}
\label{sec:demand}

\begin{figure}[t]
	\includegraphics[width=\columnwidth]{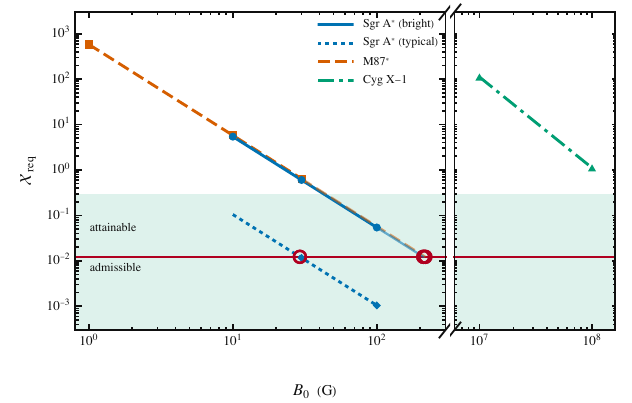}
	\caption{The factor $\mathcal{X}_{\rm req}$ of Eq.~\eqref{eq:Xreq}
		demanded by each benchmark at $\epsilon_{\rm rad}=1$, against the
		near-horizon field. Markers on the three supermassive curves are the rows
		of Table~\ref{tab:v6}; those on Cyg~X-1 are the ends of its drawn range.
		The abscissa is broken because the stellar-mass and supermassive field
		ranges lie five decades apart, and faint continuations carry the two
		supermassive curves beyond their quoted ranges. The shaded band is the
		range a Comisso--Asenjo calculation can plausibly deliver. Horizontal
		line:
		$\sup\mathcal{X}_{\max}=0.0122$. Open circles: the threshold
		fields of Eq.~\eqref{eq:Bth}, $B_{0}=29.2$, $210.2$ and $217.2$~G.}
	\label{fig:Xreq}
\end{figure}

Inverting Eq.~\eqref{eq:Lflare}, each source demands of the model
\begin{equation}
  \mathcal{X}_{\rm req}
  =\frac{L^{(b)}_{\rm obs}}{\epsilon^{(b)}_{\rm rad}\,\mathcal{P}(M,B_{0})} ,
  \label{eq:Xreq}
\end{equation}
which for $\epsilon^{(b)}_{\rm rad}=1$ is the smallest value the mechanism must
supply; any realistic radiative efficiency scales it up by
$1/\epsilon^{(b)}_{\rm rad}$. Table~\ref{tab:v6} lists
$\mathcal{X}_{\rm req}$ over the field ranges quoted in
Sec.~\ref{sec:benchmarks}.
Fig.~\ref{fig:Xreq} shows that requirement source by source. Each curve is
drawn over the field range appropriate to its source, the markers are the rows
of Table~\ref{tab:v6}, and the abscissa is broken because the stellar-mass and
supermassive ranges lie five decades apart. Both Sgr~A$^{*}$ classes appear,
since the bright and the typical flare differ only in $L_{\rm obs}$ and so only
in the height of the curve. The Sgr~A$^{*}$ and M87$^{*}$ curves nearly coincide
where their plotted ranges overlap, which is not an artifact of the drawing: the
intercept of each depends only on $L_{\rm obs}/M^{2}$, and the two sources agree
in that combination to $7\%$ by numerical accident rather than by any scaling
law.

The shaded band on that figure marks the range a Comisso--Asenjo calculation can
plausibly deliver; it is drawn for orientation, and the comparison between it
and what this metric supplies is made below.

A horizontal line appears on this figure whose justification will be established in the remainder of the section. It is included here to provide a reference threshold for interpreting the curves.
 The line is $\sup\mathcal{X}_{\max}=1.22\times10^{-2}$, the largest factor the metric
supplies anywhere in the shape plane at a budget of one ADM mass
(Secs.~\ref{sec:ceiling} and \ref{sec:result}). It is
horizontal, and spans both panels, because $\mathcal{X}_{\max}$ is
dimensionless and carries no mass: the ceiling is the same for a stellar-mass
source and a supermassive one. Writing
$\mathcal{L}=L_{\rm obs}/(M/M_{\odot})^{2}$ and $k_{0}$ for the coefficient of
Eq.~\eqref{eq:coef}, so that
$\mathcal{X}_{\rm req}=\mathcal{L}/[k_{0}(B_{0}^2]$, a source falls
below the solid line only to the right of a threshold field
\begin{equation}
  B^{\rm th}_{0}
   =\Bigl[\frac{\mathcal{L}}{k_{0}\,\sup\mathcal{X}_{\max}}\Bigr]^{1/2},
  \label{eq:Bth}
\end{equation}
marked by the open circles at $29.2$, $210$ and $217$~G. Eq.~\eqref{eq:Bth}
is the same construction that would put those crossings at $42.5$ and $43.9$~G
against the upper edge $\mathcal{X}_{\rm att}=0.3$ of the attainable band, with
the metric's own ceiling in place of that edge. The two differ by the single
factor $[\mathcal{X}_{\rm att}/\sup\mathcal{X}_{\max}]^{1/2}=4.95$, the same for
every class, so the metric and the exotic-matter budget together are a factor
$24.5$ more restrictive in $\mathcal{X}$ than the reconnection estimate alone.
Table~\ref{tab:v6} is the arithmetic of that factor, source by source.
The last two thresholds coincide to the width of the marker, which is the $7\%$
agreement in $L_{\rm obs}/M^{2}$ appearing again, and the faint continuations on
Fig.~\ref{fig:Xreq} carry the two supermassive curves out to them. The Cyg~X-1
threshold lies at $9.53\times10^{8}$~G, a decade beyond the plotted range.

Only two of the four inputs to Eq.~\eqref{eq:Xreq} are measured.
$L^{(b)}_{\rm obs}$ and $M$ are observed; $\epsilon^{(b)}_{\rm rad}$ is set to
unity, which makes every entry the smallest value the mechanism could supply;
and $B_{0}$, the near-horizon field, is not measured at all. Since
$\mathcal{X}_{\rm req}\propto B_{0}^{-2}$, the one decade of uncertainty in the
field of Sgr~A$^{*}$ becomes exactly two decades in the demand, and it is the
dominant systematic in everything that follows.

\subsection{What the metric can supply}
\label{sec:supply}

The metric of Eq.~(\ref{eqn:canonical}) with the functions of Eq.~(\ref{parameters}) carries five parameters:
the throat radius $r_{0}$, the two shape parameters $\alpha_{p}$ and
$\delta_{p}$ of the lapse, the flare-out exponent $\gamma_{p}$, the angular
factor $K$, and the angular momentum $J$. Three of them are not available as
knobs here, and the reasons are set out rather than passed over.

$r_{0}$ is fixed by the measured mass. The ADM mass is
$m_{\rm ADM}=r_{0}/2$, so once a source is named, $r_{0}$ is set. $\gamma_{p}$ does not enter the orbit structure. It enters the metric
only through $g_{rr}$, and $g^{rr}$ divides out of the circular-orbit
condition, so the Keplerian angular velocity, the velocity measured by the
zero-angular-momentum observer, the static limit surface, the photon orbit and
the innermost stable orbit are all independent of it. It is a degree of freedom
of the spacetime that the orbit problem cannot see. It is not, however, absent
from the ceiling: the proper volume element behind Eq.~\eqref{eq:Eexo} carries
$(1-b/r)^{-1/2}$, and the reduction of that integral to
$\sqrt{r-r_{0}}\,r^{-9/2}$ uses $b\equiv r_{0}$. Eq.~\eqref{eq:thetawh}
accordingly fixes $\gamma_{p}=0$ throughout, and Sec.~\ref{sec:caveats} shows that
the budget permits no other choice.

$K$ is held at unity, following the choice made in Eq.~(\ref{parameters}). $K$ rescales
the angular geometry through $R=rK$ and so would move the inflow area directly;
relaxing it is a separate question and is not attempted here.

What remains is the pair $(\alpha_{p},\delta_{p})$ and the spin
$a=J/m_{\rm ADM}^{2}$. Carrying the energy at infinity of Eq.~(\ref{eqn: asymptotic_energy_compact}) through without fixing any efficiency by hand, the factor the model delivers at spin $a$
is
\begin{equation}
  \mathcal{X}_{\rm mod}(a)
  =\frac{U_{\rm inf}\,\hat{\gamma}_{K}\,a^{2}}
        {\lambda^{2}N\bigl(r_{\rm SLS}\bigr)\sqrt{\sigma_{0}}}
   \Bigl[1-\frac{2N_{0}\mathcal{B}(a)}{a\sqrt{\sigma_{0}}}\Bigr],
  \label{eq:Xmod}
\end{equation}
with $N_{0}=e^{-(1+\alpha_{p})}$ the lapse at the throat and
$\lambda=M_{\infty}/m_{\rm ADM}$ the ratio of the far-field to the ADM mass. A
source is reproduced when $\mathcal{X}_{\rm mod}(a)=\mathcal{X}_{\rm req}$.

Two conventions inside Eq.~\eqref{eq:Xmod} should be named. The inflow area is
$\mathcal{A}_{\rm inf}=2J/[N(r_{\rm SLS})\,r_{\rm g}^{2}]=2a/[\lambda^{2}N(r_{\rm SLS})]$, the branch of Eq.~(\ref{eq:Ainf}) selected by
the outer photon-orbit threshold $a_{**}$ of the preceding sections. And
$U_{\rm inf}=0.1$, the canonical collisionless reconnection rate
\cite{ComissoBhattacharjee2016,Liu2017}, with $\sigma_{0}=100$ throughout.
Section~\ref{sec:result} examines the magnetization dependence: every ratio in
Table~\ref{tab:v6} grows with $\sigma_{0}$, so the conclusions are monotone in
it and $\sigma_{0}=100$ is the most favorable value in the decade
$10^{2}$--$10^{3}$ considered here.

\label{sec:illposed}

Eq.~\eqref{eq:Xmod} grows without bound: at large spin
$\mathcal{X}_{\rm mod}\to U_{\rm inf}a^{2}/(\lambda^{2}\sqrt{\sigma_{0}})$, and
$a$ is not bounded above for this object, since it is not a black hole and no
extremality condition limits it. Matching a luminosity therefore never fails. For any $(\alpha_{p},\delta_{p})$ whatever, and for any
$\mathcal{X}_{\rm req}$ whatever, a spin exists that supplies it. Asked in that
form, the question has a one-parameter family of answers and excludes nothing.

The equation acquires content only when the spin is bounded, and the bound must
come from outside the observations, or the argument is circular: a ceiling built
from $L_{\rm obs}$, $M$, $B_{0}$ or $\epsilon_{\rm rad}$ would be the
observation setting the standard against which it is then judged. We therefore
take a bound that involves none of them.

\subsection{Exotic-matter budgets and derived spin limits}
\label{sec:ceiling}

The rotating solution is not vacuum. Computing the Einstein tensor of Eq.~(\ref{eqn:canonical})
and projecting on the zero-angular-momentum frame, the energy density, which
vanishes identically in the static case, becomes
\begin{equation}
  \rho=-\frac{9J^{2}\sin^{2}\theta\,(r-r_{0})}{8\pi r^{7}\mathcal{N}^{2}} ,
  \label{eq:rho}
\end{equation}
negative everywhere outside the throat and carrying the spin as $J^{2}$ with no
other $a$-dependence anywhere in the expression. Integrating against the proper
volume element,
\begin{equation}
  \bigl|E_{\rm exotic}\bigr|=3J^{2}\mathcal{I}
   =3\,a^{2}\,m_{\rm ADM}^{4}\,\mathcal{I},
  \quad
  \mathcal{I}=\int_{r_{0}}^{\infty}\!\frac{\sqrt{r-r_{0}}}
                                          {r^{9/2}\mathcal{N}^{2}}\,dr ,
  \label{eq:Eexo}
\end{equation}
which converges at both ends. The negative energy required to support the source grows quadratically with the spin parameter $a$. Requiring that the object not
demand more negative energy than its own ADM mass,
$|E_{\rm exotic}|\le m_{\rm ADM}$, gives a ceiling
\begin{equation}
  a\;\le\;a_{\max}(\alpha_{p},\delta_{p})
   =\frac{1}{\sqrt{3\,m_{\rm ADM}^{3} \mathcal{I}(\alpha_{p},\delta_{p})}}
  \label{eq:amax}
\end{equation}
that depends on the shape parameters and on nothing else. No luminosity, no
field, no mass measurement and no radiative efficiency enters
Eq.~\eqref{eq:amax}, which is what makes it admissible as a test of
Eq.~\eqref{eq:Xreq}.

\paragraph{Choice of exotic-matter measure and its significance.} The wormhole literature
usually quantifies exotic content by a volume integral of $\rho+p_{r}$, the
combination the flare-out condition forces
negative~\cite{VisserKarDadhich2003}. For this spacetime that
quantifier is spin-blind. The $J^{2}$ term in $p_{r}$ cancels $\rho$ exactly,
leaving
\begin{equation}
  8\pi r^{2}\bigl(\rho+p_{r}\bigr)=u-2u^{2}+2s(1-u),
  \label{eq:necr}
\end{equation}
with $u=r_{0}/r$ and $s=\alpha_{p}\delta_{p}u^{\delta_{p}}$, in which $J$ does not
appear, identically, for every $r$, $\theta$ and $a$: a
wormhole spinning at $a=10^{3}$ violates the radial null energy condition at
its throat by exactly as much as one at rest. Eq.~\eqref{eq:Eexo} uses the
weak-energy integral instead, which is the measure the spin does move, and that
choice is what lets Eq.~\eqref{eq:amax} exist at all. It should be read as a
deliberate convention, not as the only one available.

The ceiling is far from uniform. Over the grid $\alpha_{p}\in\{0.2,0.6,1,3\}$,
$\delta_{p}\in\{1,2,3,5.5,8\}$ it runs from $a_{\max}=0.183$ at $(3,1)$ to
$1.974$ at $(0.2,8)$, a factor of $10.8$. It is largest at small $\alpha_{p}$
and large $\delta_{p}$, which is the same corner of the plane that minimizes
$\mathcal{I}$ and therefore maximizes the power extracted per unit of exotic
energy. The shape that maximizes the extracted power per unit of exotic energy is also the shape that tolerates the most spin, and two otherwise independent
arguments select it. The choice $\delta_{p}=1$ gives the smallest ceiling at
every $\alpha_{p}$.

\begin{table*}[t]
	\caption{What each benchmark demands of the model, and what the metric can
		supply. $\mathcal{P}$ is the dimensional prefactor of Eq.~\eqref{eq:pref} and
		$\mathcal{X}_{\rm req}$ follows from Eq.~\eqref{eq:Xreq} at
		$\epsilon_{\rm rad}=1$. The last five columns give the shape
		$(\alpha_{p},\delta_{p})$ that meets $\mathcal{X}_{\rm req}$ at the least
		cost in exotic matter, that is at the smallest $a_{\rm req}/a_{\max}$, the
		spin it needs there, the ceiling Eq.~\eqref{eq:amax} allows, their ratio,
		and $\kappa=(a_{\rm req}/a_{\max})^{2}$. Grid:
		$\alpha_{p}\in\{0.2,0.6,1,3\}$, $\delta_{p}\in\{1,2,3,5.5,8\}$. Parameters: $\sigma_{0}=100$, $U_{\rm inf}=0.1$, $K=1$.}
	\label{tab:v6}
	\small
	\setlength{\tabcolsep}{4.2pt}
	\begin{ruledtabular}
		\begin{tabular}{lccccccc c}
			Source & $B_{0}$ (G) & $\mathcal{P}$ (erg\,s$^{-1}$) & $\mathcal{X}_{\rm req}$
			& $(\alpha_{p},\delta_{p})$ & $a_{\rm req}$ & $a_{\max}$
			& $a_{\rm req}/a_{\max}$ & $\kappa$ needed\\
			\hline
			Sgr~A$^{*}$ (bright) & $10$ & $9.61\times10^{34}$ & $5.41$ & $(0.2,\,8)$ & $42.75$ & $1.974$ & $21.66$ & $469$\\
			Sgr~A$^{*}$ (bright) & $30$ & $8.64\times10^{35}$ & $0.602$ & $(0.2,\,8)$ & $13.75$ & $1.974$ & $6.966$ & $48.5$\\
			Sgr~A$^{*}$ (bright) & $100$ & $9.61\times10^{36}$ & $0.0541$ & $(0.2,\,8)$ & $4.11$ & $1.974$ & $2.082$ & $4.34$\\
			Sgr~A$^{*}$ (typical) & $30$ & $8.64\times10^{35}$ & $0.0116$ & $(0.2,\,3)$ & $1.929$ & $1.879$ & $1.027$ & $1.05$\\
			Sgr~A$^{*}$ (typical) & $100$ & $9.61\times10^{36}$ & $1.04\times10^{-3}$ & $(0.6,\,3)$ & $0.6904$ & $1.525$ & $0.4528$ & $0.205$\\
			M87$^{*}$ & $1$ & $2.2\times10^{39}$ & $578$ & $(0.2,\,8)$ & $466.4$ & $1.974$ & $236.3$ & $5.58\times10^{4}$\\
			M87$^{*}$ & $10$ & $2.2\times10^{41}$ & $5.78$ & $(0.2,\,8)$ & $44.22$ & $1.974$ & $22.4$ & $502$\\
			M87$^{*}$ & $30$ & $1.98\times10^{42}$ & $0.642$ & $(0.2,\,8)$ & $14.22$ & $1.974$ & $7.203$ & $51.9$\\
		\end{tabular}
	\end{ruledtabular}
\end{table*}

\subsection{Observational constraints and parameter-space viability}
\label{sec:result}

The quantitative comparison between observational demand and the model's 
physical constraints is summarized in Table~\ref{tab:v6}. For each row of the benchmark set it
gives the shape that meets $\mathcal{X}_{\rm req}$ at the least cost in exotic
matter, that is at the smallest $a_{\rm req}/a_{\max}$, the spin
that shape needs, the ceiling Eq.~\eqref{eq:amax} allows there, and the budget
that would be needed to admit the row. Since $a_{\max}\propto\sqrt{\kappa}$ for a
budget $|E_{\rm exotic}|\le\kappa\,m_{\rm ADM}$, that budget is
$\kappa=(a_{\rm req}/a_{\max})^{2}$, and a row is admitted at
$\kappa=1$ exactly when its ratio is below unity.

\paragraph{Seven rows over budget.}
Seven of the eight rows require more negative energy than a budget of
one ADM mass permits.
At the best shape available, the bright Sgr~A$^{*}$ flare at $B_{0}=10$~G needs
$22$ times the spin that budget permits, and M87$^{*}$ at $1$~G needs $236$
times it. Even at the top of the field range, where the demand is weakest, the
bright flare still needs twice the permitted spin. These are not exclusions in
the sense of a theorem violated: nothing forbids a larger budget, and the last
column quantifies the negative energy required rather than a prohibition.

\paragraph{One row survives.} The typical Sgr~A$^{*}$ flare at $B_{0}=100$~G is met at
$a=0.690$ against a ceiling of $1.525$, using a fifth of the budget. Nor does it
depend on a fortunate choice of shape: nineteen of the twenty grid points admit
it, the single exception being $(3,1)$, where the ceiling is tightest on the
whole grid. It is the faintest entry in the set, and the only one the model
reproduces without exceeding its own energy budget.

\paragraph{One row sits on the boundary.} The typical flare at $30$~G misses by
$2.7\%$, $a_{\rm req}/a_{\max}=1.027$. That is well inside the
systematics of the problem, and we report it as undecided rather than excluded.

\begin{figure*}[t]
	\includegraphics[width=\textwidth]{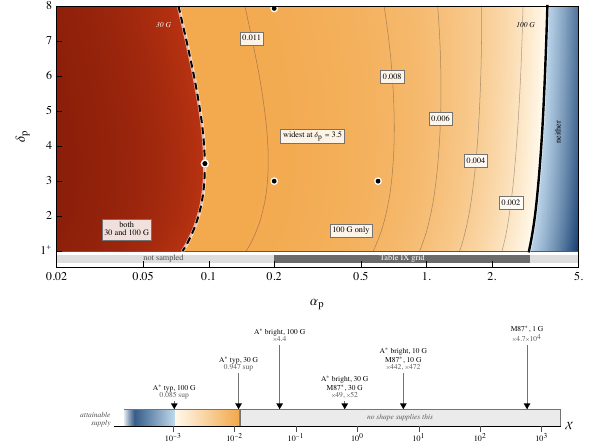}
	\caption{\emph{Upper panel}: the margin
		$\log_{10}\bigl[\mathcal{X}_{\max}(\alpha_{p},\delta_{p})/
		\mathcal{X}_{\rm req}\bigr]$ for the one benchmark that survives, over
		the shape plane at $\sigma_{0}=100$, $U_{\rm inf}=0.1$, $K=1$, on the
		generic $\delta_{p}>1$ branch;
		$\mathcal{X}_{\max}=\mathcal{X}_{\rm mod}\bigl(a_{\max};\alpha_{p},
		\delta_{p}\bigr)$ is the largest value Eq.~\eqref{eq:Xmod} attains at
		the ceiling Eq.~\eqref{eq:amax}. The ramp steps at each of the two
		demands, so the three named regions are those in which both benchmarks
		are reproduced at $\kappa=1$, the $100$~G row alone is, and neither is.
		The heavy curves are those two level sets, dashed for $30$~G and solid
		for $100$~G; the thin curves are labeled in $\mathcal{X}_{\max}$
		itself; the marker on the dashed curve is its widest point in
		$\alpha_{p}$. The bar below the axis is the $\alpha_{p}$ range the grid
		of Table~\ref{tab:v6} samples, and the three points are its optimal
		shapes. \emph{Lower panel}: supply against demand on one
		$\mathcal{X}$ axis. The colored block is what any shape can supply, in
		the same ramp as the map, ending at $\sup\mathcal{X}_{\max}=1.22\times10^{-2}$; its left end fades because that edge is the plotted
		window and not an infimum. Triangles are the eight benchmark demands,
		each labeled with its ratio to that supremum. A$^{*}$ is Sgr~A$^{*}$.  }
	\label{fig:Xsupply}
\end{figure*}

\paragraph{The grid does not exhaust the plane.} Fig.~\ref{fig:Xsupply} maps the
supply over the shape plane, and is the parameter-space map of this section:
it shows, shape by shape, which benchmarks the model reproduces and which it
cannot. Since $\mathcal{X}_{\rm mod}$ increases with $a$
everywhere above the extraction floor, testing
$\mathcal{X}_{\max}\equiv\mathcal{X}_{\rm mod}(a_{\max})$ against the demand is
the same test as comparing $a_{\rm req}$ with $a_{\max}$, and the two agree on
all $160$ shape--benchmark pairs. The map then says more than the table can.
The supply saturates at $\mathcal{X}_{\max}\to1.22\times10^{-2}$ as
$\alpha_{p}\to0$, and six of the eight benchmarks demand more than that, so
they are excluded not only at the twenty sampled shapes but at every
$(\alpha_{p},\delta_{p})$ with $\delta_{p}>1$, and a fortiori on the edge
$\delta_{p}=1$, where $\mathcal{X}_{\max}$ is lower by $(1+\alpha_{p})^{2}$. The undecided row is the
interesting case: it is admitted, but only for $\alpha_{p}\lesssim0.096$,
outside the range the grid covers. What Table~\ref{tab:v6} records as a
$2.7\%$ miss is in part a statement about where the grid was placed.
That saturation value, $\sup\mathcal{X}_{\max}$, is the solid line already
drawn on Fig.~\ref{fig:Xreq}: read against it, the excluded rows are the
markers standing above the line, and the threshold fields of
Eq.~\eqref{eq:Bth} are the fields at which their curves would come down to it.
The lower panel of Fig.~\ref{fig:Xsupply} puts the same comparison on a single
axis: the six excluded rows stand above the supremum by factors running from
$4.4$ to $4.7\times10^{4}$.

Fig.~\ref{fig:Xsupply} shows four features of the supply surface that bear on admissibility.

\paragraph{Surviving boundary geometry.} The boundary of the surviving row runs from $\alpha_{p}=2.96$ at $\delta_{p}\!\to\!1^{+}$ to $3.60$ at $\delta_{p}=8$, straddling $\alpha_{p}=3$ (the right edge of the grid). This explains why $(3,1)$ is the single sampled shape that fails it. The failure is not marginal: because $\delta_{p}=1$ represents a separate family branch with $\lambda=2(1+\alpha_{p})$ rather than $2$, $\mathcal{X}_{\max}$ drops by $(1+\alpha_{p})^{2}=16$ at $\alpha_{p}=3$, placing that shape a factor of $16.6$ below demand.

\paragraph{Undecided row boundary.} The undecided row exhibits the opposite behavior. Its boundary sits at $\alpha_{p}\lesssim0.096$, far to the left of the grid, where the surface clears demand only near the small-$\alpha_{p}$ edge. The supply saturates at $1.22\times10^{-2}$ against a demand of $1.16\times10^{-2}$, yielding a $5.6\%$ headroom.

\paragraph{Non-monotonicity of the $30$~G contour.} The $30$~G boundary is not monotone in $\delta_{p}$: it bows outward to reach a maximum admissible range at $\alpha_{p}=0.0961$ and $\delta_{p}\simeq3.5$ (the point marked on the contour). This maximum is shallow (falling by only $0.08\%$ at $\delta_{p}=3.25$ and $0.23\%$ at $3.75$), indicating that while an optimal lapse exponent exists, it is weakly constrained.

\paragraph{Insensitivity to the flare-out exponent.} The exponent $\delta_{p}$ has minimal influence in the region deciding admissibility. Across $1^{+}\le\delta_{p}\le8$ at fixed $\alpha_{p}$, the supply moves by just $1.7\%$ along the $30$~G boundary and $42\%$ along the $100$~G boundary. Consequently, $\delta_{p}$ is nearly powerless in determining viability, becoming significant only where supply lies orders of magnitude below benchmark demands.

Two further features follow. The best shape is not always the one
with the highest ceiling: the surviving row is met most easily at $(0.6,3)$
rather than at $(0.2,8)$, because the demanded spin varies across the plane as
well. And raising the magnetization does not help. Every ratio in
Table~\ref{tab:v6} grows by roughly $\sqrt{10}$ per decade of $\sigma_{0}$, so
the excluded rows stay excluded and the surviving row survives;
magnetization cannot restore a source the geometry excludes.

\paragraph{A rate, not a limit.}
The budget fixes a rate rather than an absolute limit. Since
$P_{\rm extr}\propto a^{2}$ and
$\bigl|E_{\rm exotic}\bigr|\propto a^{2}$ carry the same exponent, the extracted
power per unit of exotic energy assembled is asymptotically constant. That
statement holds wherever the budget is set, and it is the form in which this
calculation bears on the comparison with an extremal Kerr hole: Kerr's
$a\le M$ is imposed by the vacuum field equations without any matter source,
whereas the absence of any such bound here requires a negative-energy content
that grows at exactly the rate the extracted power does.

\paragraph{The field dominates everything.} $B_{0}$ is not measured, and
$\mathcal{X}_{\rm req}\propto B_{0}^{-2}$, so the four decades
Table~\ref{tab:v6} spans in the ratio come from the field alone, against a
factor of $10.8$ from the entire shape plane. Wherever the exotic-matter budget
is set, the uncertainty that decides these rows is the near-horizon field.

\paragraph{Fixed-spin cut.}
A cut at fixed spin makes the first of those concrete.
Table~\ref{tab:cut} holds the spin at $a=0.65$, for which $\kappa<0.2$ at every
shape it lists, and walks the shape from $(0.2,8)$ to
$(0.7,5)$. The ceiling falls along that path, $a_{\max}=1.974$ to $1.582$, and
the supply nonetheless \emph{rises}, from $9.16\times10^{-5}$ to
$6.49\times10^{-4}$: the extraction floor falls faster than the ceiling does, so
the shape whose ceiling is highest delivers the least at a modest spin. No
benchmark is met anywhere on the cut, the best shape falling short of the
weakest demand by a factor $1.60$ in $\mathcal{X}$, which is $13\%$ in
$a$. What is nearly constant along the cut is the required budget:
$\kappa(a_{\rm req})$
varies by $2.3\%$ across the six shapes, a cancellation between a rising
$\mathcal{I}$ and a falling $a_{\rm req}^{2}$. That constancy belongs to the
path rather than to the plane, where the same quantity spans a factor of four.

\begin{table*}[t]
	\caption{The fixed-spin cut, at $a=0.65$. Here $a_{*}$ is the photon
		orbit at the throat and $a_{\rm floor}$ the extraction floor.
		$\mathcal{X}_{\rm mod}$ is what the held spin delivers,
		$\mathcal{X}_{\rm req}^{\min}=1.04\times10^{-3}$ the least demanding
		benchmark in the set, and $\kappa=(a/a_{\max})^{2}=|E_{\rm exotic}|/m_{\rm ADM}$, the negative energy required at that spin in units of the ADM mass. The last two columns are the spin that would meet
		$\mathcal{X}_{\rm req}^{\min}$ and the budget it requires. $\sigma_{0}=100$,
		$U_{\rm inf}=0.1$, $K=1$.}
	\label{tab:cut}
	\small
	\setlength{\tabcolsep}{4.4pt}
	\begin{ruledtabular}
		\begin{tabular}{lcccccccc}
			$(\alpha_{p},\delta_{p})$ & $a_{*}$ & $a_{\rm floor}$
			& $\mathcal{X}_{\rm mod}(0.65)$
			& $\mathcal{X}_{\rm req}^{\min}/\mathcal{X}_{\rm mod}$ & $a_{\max}$
			& $\kappa(0.65)$ & $a_{\rm req}$ & $\kappa(a_{\rm req})$\\
			\hline
			$(0.2,\,8)$ & $0.3213$ & $0.6110$ & $9.16\times10^{-5}$ & $11.357$ & $1.9740$ & $0.1084$ & $0.9090$ & $0.2120$\\
			$(0.3,\,7.5)$ & $0.4088$ & $0.5605$ & $1.90\times10^{-4}$ & $5.484$ & $1.9163$ & $0.1151$ & $0.8853$ & $0.2134$\\
			$(0.4,\,7)$ & $0.4603$ & $0.5268$ & $2.64\times10^{-4}$ & $3.944$ & $1.8512$ & $0.1233$ & $0.8598$ & $0.2157$\\
			$(0.5,\,6)$ & $0.4463$ & $0.4908$ & $3.89\times10^{-4}$ & $2.675$ & $1.7612$ & $0.1362$ & $0.8138$ & $0.2135$\\
			$(0.6,\,5.5)$ & $0.4442$ & $0.4716$ & $5.03\times10^{-4}$ & $2.068$ & $1.6757$ & $0.1505$ & $0.7772$ & $0.2151$\\
			$(0.7,\,5)$ & $0.4263$ & $0.4468$ & $6.49\times10^{-4}$ & $1.604$ & $1.5822$ & $0.1688$ & $0.7367$ & $0.2168$\\
		\end{tabular}
	\end{ruledtabular}
\end{table*}

\subsection{Parameter dependencies, model validity, and physical limits}
\label{sec:caveats}

The ceiling Eq.~\eqref{eq:amax} is a normalization, not a theorem. Nothing forbids a wormhole whose exotic content exceeds its own ADM mass. To evaluate how relaxing this threshold affects model viability, the final column of Table~\ref{tab:v6} reports the required budget factor $\kappa$: at $\kappa=10$ the bright flare at $100$~G and the typical flare at $30$~G are readmitted and the rest are not, while M87$^{*}$ at $1$~G would need $\kappa=5.6\times10^{4}$, a throat carrying fifty-six thousand times its own mass in negative energy. The claim is conditional and should be read as one: at a budget of one ADM mass, these shapes and no others.

Two things this section does not claim. It does not claim that the exotic
matter is available. Quantum inequalities constrain traversable geometries far
more sharply than any budget used here: Ford and Roman conclude that quantum
field theory is unlikely to permit macroscopic static traversable
wormholes~\cite{FordRoman1996}, and at the throat radii of the present sources
the negative-energy band their bound allows would be some $28$ to $30$ orders
of magnitude thinner than the throat itself. Nor is the integrated total a
sharp diagnostic on its own: appropriately chosen wormholes can be supported by
arbitrarily small quantities of exotic matter~\cite{VisserKarDadhich2003},
although applying the quantum inequalities to those models rules out or
severely constrains the macroscopic ones~\cite{FewsterRoman2005}. Geometries
engineered to satisfy the Ford--Roman constraints have also been
constructed~\cite{Kuhfittig2004}. What Eq.~\eqref{eq:amax} does is quantify the
negative energy a given spin requires within one fixed family. It does not
adjudicate whether that family is realizable, and it is a far weaker condition
than the ones just named.

Generalizing the flare-out exponent does not relax the spin ceiling; it collapses it to zero.
Equation~\eqref{eq:Eexo} evaluates both the energy density and the proper
volume element at $\gamma_{p}=0$. Recomputing the Einstein tensor of Eq.~(\ref{eqn:canonical}) at
general $\gamma_{p}$ and projecting it on the same frame splits the density in
two,
\begin{equation}
  \rho=\frac{b'(r)}{8\pi r^{2}}
   -\frac{9J^{2}\sin^{2}\theta}{8\pi r^{6}\mathcal{N}^{2}}
     \Bigl(1-\frac{b}{r}\Bigr) ,
  \label{eq:rhogamma}
\end{equation}
which returns Eq.~\eqref{eq:rho} at $b\equiv r_{0}$, since $b'$ then vanishes
and $(1-r_{0}/r)/r^{6}=(r-r_{0})/r^{7}$. Both terms work against relaxing
$\gamma_{p}$, and the second of them reverses a conclusion that the volume
element alone would support.

Equation~\eqref{eq:rhogamma} is derived rather than quoted. Because the ZAMO four-velocity is the unit normal to the constant-$t$ slice, $\rho$ is fixed by the Hamiltonian constraint $16\pi\rho={}^{(3)}\!R+K^{2}-K_{ij}K^{ij}$, in which
${}^{(3)}\!R=2b'(r)/r^{2}$ supplies the static term and $K_{ij}K^{ij}$,
nonzero only through the frame dragging, the rotational one; the slices are
maximal, so $K=0$. 

The rotational term carries a factor $(1-b/r)$ that the volume element's
$(1-b/r)^{-1/2}$ reduces to a net $(1-b/r)^{1/2}$, so $\mathcal{I}$
\emph{increases} with $\gamma_{p}$, by a factor $1.322$ at $\gamma_{p}=1$, and
the ceiling falls rather than rises. The static term is zero at $\gamma_{p}=0$
and negative as soon as $b'$ is, and its integral is available in closed form:
substituting $x=(r_{0}/r)^{1+\gamma_{p}}$ turns it into a Beta function, giving
what we will call the \emph{flare-out penalty},
\begin{equation}
  \bigl|E_{\rm static}\bigr|
   =\sqrt{\pi}\,\frac{\Gamma(1+z)}{\Gamma\bigl(z+\tfrac{1}{2}\bigr)}\,
    m_{\rm ADM} ,
  \qquad
  z=\frac{\gamma_{p}}{1+\gamma_{p}} ,
  \label{eq:Estatic}
\end{equation}
which runs from $1$ as $\gamma_{p}\to0^{+}$ to $2$ as $\gamma_{p}\to\infty$. It
is a penalty the flare-out condition makes unavoidable, incurred by the shape
function alone and charged ahead of any spin.
At a budget of one ADM mass the flare-out penalty alone exhausts that budget for every $\gamma_{p}>0$, leaving nothing for spin. The ceiling is then
not merely lower off $\gamma_{p}=0$ but zero, and restoring its $\gamma_{p}=0$
value at $\gamma_{p}=1$ would take $\kappa=2.89$. The choice $\gamma_{p}=0$
made in Eq.~\eqref{eq:thetawh} is accordingly the only one the budget permits,
and the verdicts of Sec.~\ref{sec:result}, every one of which is computed there,
are unchanged.

The $\gamma_{p}\to0^{+}$ limit of the penalty is a genuine discontinuity rather
than a removable one, and of the same kind as the step in $\lambda$ at
$\delta_{p}=1$. At $\gamma_{p}=0$ the static density vanishes identically, so
$|E_{\rm static}|=0$; for small positive $\gamma_{p}$ the density is
$O(\gamma_{p})$ over a range whose integral diverges logarithmically, and the
product tends to unity. Integrating and taking the limit do not commute.

The required spin values exceed the regime of validity assumed in the power-supply model.
The $a_{\rm req}$ column of Table~\ref{tab:v6} spans $0.69$ to $466$, while the
reconnection treatment of the preceding sections, and the energy at infinity and
inflow area of Eq.~(\ref{eqn: asymptotic_energy_compact}) and Eq.~(\ref{eq:Ainf}) that feed Eq.~\eqref{eq:Xmod}, are set up with spins of order unity in mind. Two observations limit the consequences. The
exclusions are decided by Eq.~\eqref{eq:amax}, in which no reconnection physics
appears at all: whatever $\mathcal{X}_{\rm mod}$ does at $a=466$, the ceiling
remains $a_{\max}\le1.974$ across the whole grid. And the extrapolation is used
in the direction generous to the model, since Eq.~\eqref{eq:Xmod} grows as
$a^{2}$ without bound, so any correction that slowed that growth would raise
$a_{\rm req}$ and deepen the exclusions. A correction in the other direction
would have to raise the supply delivered at the ceiling by at least a factor
$4.42$, and by $4.72\times10^{4}$ for M87$^{*}$ at $1$~G, before any row changed
side. The entries of the $a_{\rm req}$ column are therefore to be read as the
spins the extrapolated model requires, not as claims about the flow at those
spins.

Two of the inputs push the same way. Setting $\epsilon_{\rm rad}=1$ makes every
$\mathcal{X}_{\rm req}$ a floor and every $a_{\rm req}$ a lower bound, so a
realistic radiative efficiency strengthens the exclusions rather than weakening
them. The field $B_{0}$ does the opposite and is the reason the table spans four
decades in the ratio: the weakest demand in the set and the strongest differ by
the field alone.

Finally, the admissible region has now been mapped rather than sampled, but
only in the $(\alpha_{p},\delta_{p})$ plane and at fixed $\sigma_{0}$,
$U_{\rm inf}$ and $K$. The boundaries drawn in Fig.~\ref{fig:Xsupply} are level
curves of a two-parameter surface; how they move with the magnetization, and
with $K$, the one metric function held fixed throughout, is the natural next
calculation.

\subsection{Plunging Region Observational Constraints}
\label{sec:plunging-obs}

Section~\ref{sec:benchmarks} and Table~\ref{tab:CA_plunging} give the power extracted by reconnection in the plunging region at six shapes, and Fig.~\ref{fig:different-xi} compares it with the disk luminosity. Here we place that power on the same footing as the benchmarks of Sec.~\ref{sec:benchmarks}, and then follow it across the shape plane. Three properties of the calculation fix how it is to be compared with data.

First, the supply is a fraction of the accretion power. Substituting the
enthalpy density of Eq.~\eqref{eq:phi_c} into Eq.~\eqref{eq:Pextr_cgs}, and writing the reconnection
radius as $r=\tilde r\,r_g$ and the area as $A_{\rm in}=\tilde A\,r_g^2$, every factor of $r_g$ cancels:
\begin{equation}
P_{\rm extr}=\mathcal{X}(r_X)\,\dot M_0c^2,\qquad
\mathcal{X}=-\epsilon_-^\infty\,
\frac{\hat v_K^2\,\phi_c^2\,\tilde A\,U_{\rm in}}{16\pi^3\sigma_0\,\tilde r^{\,4}\,Q^2},
\label{eq:plunging-X}
\end{equation}
with
\begin{equation}
Q=\hat v^{\phi}\sin\xi_B+\hat\gamma_K\hat v^{r}\cos\xi_B,\qquad
\tilde A=\big[\min(r_{\rm I},r_E)\big]^2-r_0^2,
\label{eq:plunging-Q}
\end{equation}
where $r_E$ is the static limit and the velocities and field angle are those of Eqs.~\eqref{eqn: radial plunging velocity}--\eqref{eqn:xi_B}. The plunging-region power depends on the shape, the spin and $(\phi_c,\sigma_0,U_{\rm in})$, but not on the mass. A benchmark of luminosity $L$ therefore demands $\mathcal{X}_{\rm req}=L/(\dot M_0c^2)$ of its own source. With the accretion rates of Table~\ref{tab:scales}, $\dot M_0c^2=5.663\times10^{43}$ and $5.663\times10^{39}$\,erg\,s$^{-1}$ for M87$^*$ and Sgr~A$^*$. The M87$^*$ VHE flare, $1.27\times10^{42}$\,erg\,s$^{-1}$, then demands
$\mathcal{X}_{\rm req}=2.24\times10^{-2}$, and the brightest Sgr~A$^*$ X-ray flare of Table~\ref{tab:scales}, $5.2\times10^{35}$\,erg\,s$^{-1}$, demands
$9.18\times10^{-5}$. The quiescent bolometric bound on Sgr~A$^*$,
$10^{36}$\,erg\,s$^{-1}$~[53], corresponds to $1.77\times10^{-4}$. The
thin-disk $L_{\rm bol}$ of Table~\ref{Table:Sgr_M87_result} corresponds to $0.638$, the same for both sources because $L_{\rm bol}\propto\dot M_0$.

Second, extraction is confined to a reconnection window. Energy is extracted where $\epsilon_-^\infty<0$. That holds from close to the throat out to a radius $r_{\rm up}$, at which $\epsilon_-^\infty=0$ and which lies inside the static limit. The inner edge is set by the requirement that the accelerated plasmoid escape. Its four-velocity
$u_+=\gamma_{\rm out}\big(e_{[0]}+v_{\rm out}(\cos\xi_B\,e_{[3]}+\sin\xi_B\,e_{[1]})\big)$ of Eq.~(\ref{eqn:u_pm}) carries the conserved energy and angular momentum $e_+=N\hat u^t_++r\omega\,\hat u^\phi_+$ and $\ell_+=r\,\hat u^\phi_+$. Moving ballistically, the plasmoid then obeys

\begin{equation}
g_{rr}\,(u^r)^2=\frac{(e_+-\omega\ell_+)^2}{N^2}-1-\frac{\ell_+^2}{r^2}\equiv\mathcal{R}(r).
\label{eq:plunging-R}
\end{equation}

It escapes if it is unbound, $e_+\ge1$, if $\mathcal{R}>0$ everywhere
outside the launch radius, and, when it is launched inward, if $\mathcal{R}$ vanishes before the throat, so that it turns around. The last condition matters because a plasmoid that reaches the throat passes to the other side and is lost to an observer on this one.
We define $r_{\rm esc}$ as the smallest launch radius from which the plasmoid escapes. For every shape in Table~VII, the plasmoid is launched inward, and $r_{\rm esc}$ is the radius below which it reaches the throat without turning.
The reconnection window is $[r_{\rm esc},r_{\rm up}]$.
The decelerated plasmoid must leave this side as well. Near a black hole it falls through the horizon; here a plasmoid with negative energy at infinity that stayed outside the throat would remain in the ergoregion, and its energy would not be removed. Applied to $u_-$, the four-velocity of Eq.~\eqref{eqn:u_pm} with the lower sign, Eq.~\eqref{eq:plunging-R} shows that at every shape and every launch radius in the window the decelerated plasmoid is launched outward on a retrograde orbit, turns back inside the static limit, and returns with $\mathcal{R}>0$ all the way to the throat. It therefore crosses the throat, and its negative energy leaves this side.

Third, efficiency and power peak at different radii. The efficiency of Eq.~\eqref{eqn:eta_ca} is largest at a radius $r_X^{\eta_{\max}}$ near the inner edge of the window. For $\delta_p\le8.00$ that is the edge itself, because $\eta$ falls monotonically across the window. The power of Eq.~\eqref{eq:plunging-X}, in contrast, peaks at a radius $r_\star$ close to $r_{\rm up}$. There $|\epsilon_-^\infty|$ is small, but $Q^2$ has fallen faster still, because $\hat v^r$ and $\xi_B$ vanish at the ISCO. The two radii are at least $0.047\,r_g$ apart at every shape. The luminosity comparison below uses the power at $r_\star$, $\mathcal{X}_{\max}=\max_{r_X}\mathcal{X}$.

\begin{table*}[t]
\caption{The plunging-region supply at the shapes of Table~VII
($\alpha_p=0.30$), at $a=0.99$, $\sigma_0=100$, $\phi_c=50$, $U_{\rm in}=0.1$ and $g=0.49$. $r_{\rm esc}$ and $r_{\rm up}$ bound the reconnection window; $\eta_{\max}$ is attained at $r_X^{\eta_{\max}}$ and the power at $r_\star$. For $\delta_p\le8.00$ the efficiency maximum lies on the inner edge of the window, $r_X^{\eta_{\max}}=r_{\rm esc}$. The last column is the supply in units of the Sgr~A$^*$ bright-flare demand. Radii are in units of $r_g$.}

\label{tab:plunging-VIII}
\begin{ruledtabular}
\begin{tabular}{c c c c c c c c c c}

$\delta_p$ & $r_{\rm esc}$ & $r_{\rm up}$ & $\eta_{\max}$ & $r_X^{\eta_{\max}}$ & $r_\star$ & $\mathcal{X}_{\max}$ & $P_{\rm M87^*}$ & $P_{\rm Sgr\,A^*}$ & $\mathcal{X}_{\max}/\mathcal{X}^{\rm Sgr\,A^*}_{\rm req}$ \\
 & & & & & & & (erg\,s$^{-1}$) & (erg\,s$^{-1}$) & \\
\hline
7.50 & 2.0171 & 2.2790 & 1.0701 & 2.0171 & 2.2501 & $8.61\times10^{-3}$ & $4.875\times10^{41}$ & $4.875\times10^{37}$ & 93.7 \\
7.75 & 2.0326 & 2.2755 & 1.0538 & 2.0326 & 2.2217 & $1.93\times10^{-3}$ & $1.095\times10^{41}$ & $1.095\times10^{37}$ & 21.1 \\
8.00 & 2.0476 & 2.2706 & 1.0399 & 2.0476 & 2.2023 & $8.45\times10^{-4}$ & $4.787\times10^{40}$ & $4.787\times10^{36}$ & 9.2 \\
8.25 & 2.0617 & 2.2643 & 1.0284 & 2.0733 & 2.1895 & $4.50\times10^{-4}$ & $2.549\times10^{40}$ & $2.549\times10^{36}$ & 4.9 \\
8.50 & 2.0747 & 2.2562 & 1.0195 & 2.1050 & 2.1816 & $2.55\times10^{-4}$ & $1.445\times10^{40}$ & $1.445\times10^{36}$ & 2.8 \\
8.75 & 2.0866 & 2.2460 & 1.0125 & 2.1299 & 2.1772 & $1.42\times10^{-4}$ & $8.017\times10^{39}$ & $8.017\times10^{35}$ & 1.5 \\
\end{tabular}
\end{ruledtabular}
\end{table*}

\begin{figure}[t]
\includegraphics[width=\columnwidth]{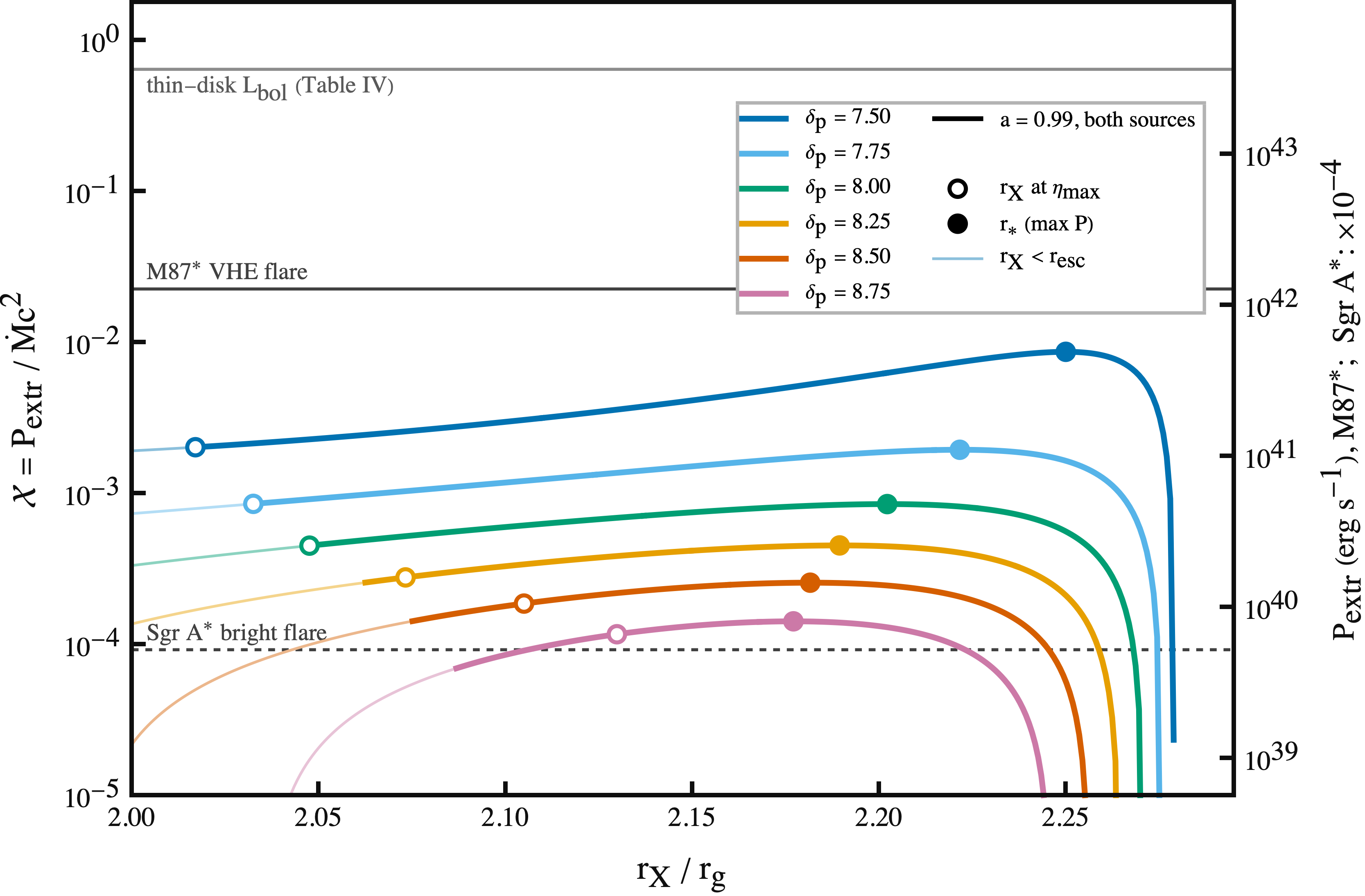}
\caption{Radial profile of the plunging-region supply,
$\mathcal{X}=P_{\rm extr}/(\dot M_0c^2)$ of Eq.~\eqref{eq:plunging-X}, for the six shapes of Table~VII at $a=0.99$, $\sigma_0=100$, $\phi_c=50$, $U_{\rm in}=0.1$. Each curve is pale below $r_{\rm esc}$ and runs to $r_{\rm up}$, where $\epsilon_-^\infty=0$. Open circles mark
$r_X^{\eta_{\max}}$ and filled circles $r_\star$. Horizontal lines are the Sgr~A$^*$ bright-flare demand (dotted), the M87$^*$ VHE demand and the thin-disk $L_{\rm bol}$ of Table~IV. The right axis gives $P_{\rm extr}$ for M87$^*$; for Sgr~A$^*$ it is $10^{-4}$ times smaller.}
\label{fig:plunging-profiles}
\end{figure}

Table~\ref{tab:plunging-VIII} and Fig.~\ref{fig:plunging-profiles} give the results. Across the six shapes $\mathcal{X}_{\max}$ falls from $8.6\times10^{-3}$ at $\delta_p=7.50$ to $1.42\times10^{-4}$ at $8.75$. Sgr~A$^*$ flares can therefore be powered: every shape exceeds the Sgr~A$^*$ flare demand, by a factor of $94$ at $\delta_p=7.50$ falling to $1.5$ at $8.75$. The M87$^*$ VHE flare cannot, since every shape falls short of it, by factors from $2.6$ to $158$.

These verdicts set the band luminosity equal to the extracted power, that is, the band efficiency $\epsilon^{(b)}_{\rm rad}$ of Sec.~\ref{sec:cgs} is set to unity, so they are necessary conditions. A band efficiency below unity raises every demand by $1/\epsilon^{(b)}_{\rm rad}$, and the Sgr~A$^*$ margin at $\delta_p=8.75$ is lost for $\epsilon^{(b)}_{\rm rad}<0.65$. The verdicts also depend on the adopted accretion rates. Because $\mathcal{X}$ does not depend
on $\dot M_0$, every demand scales as $\dot M_0^{-1}$. The Sgr~A$^*$ rate, $10^{-7}\,M_\odot\,{\rm yr}^{-1}$, lies near the top of the range
$2\times10^{-9}$ to $2\times10^{-7}\,M_\odot\,{\rm yr}^{-1}$ allowed by Faraday rotation~\cite{Marrone_2007}. All six shapes supply the flare only for $\dot M_0\ge6.5\times10^{-8}\,M_\odot\,{\rm yr}^{-1}$, and at the lower end of the range only the shape with $\delta_p=7.50$ does. For M87$^*$ a lower rate only widens the shortfall: the first shape would meet the VHE demand at $\dot M_0=2.6\times10^{-3}\,M_\odot\,{\rm yr}^{-1}$, almost three times the upper limit $9.2\times10^{-4}\,M_\odot\,{\rm yr}^{-1}$ of ~\cite{Kuo_2014}.

The quiescent bound on Sgr~A$^*$ is exceeded at five of the six shapes. If the plunging-region dissipation were steady and fully radiated, it would therefore overproduce the quiescent luminosity of Sgr~A$^*$. The mechanism at these shapes is compatible with the data only if it is intermittent or radiatively inefficient, which is the regime in which flares are observed. 
The thin-disk model of Table~\ref{Table:Sgr_M87_result}, meanwhile, radiates
$L_{\rm bol}=0.638\,\dot M_0c^2$, which for M87$^*$ exceeds the
plunging-region supply by factors of $74$ to $4505$. That luminosity belongs to the model, not to the sources. For Sgr~A$^*$ it is
$3.6\times10^{39}$\,erg\,s$^{-1}$, $3.6\times10^{3}$ times the quiescent bound, and both sources are understood to accrete through hot, radiatively inefficient flows~\cite{YuanNarayan14}. The thin disk is used here for the kinematics it fixes at the ISCO, where the plunge starts, and $\mathcal{X}$ is the power that reconnection makes available, not the power radiated. The same radiative inefficiency that reconciles the disk with the quiescent bound therefore applies to the plunging region.
Since $\mathcal{X}\propto\phi_c^2$, the sub-MAD value $\phi_c=20$ of Fig.~\ref{fig:different-xi} lowers every entry by $\log_{10}(0.16)=-0.80$\,dex. Only the three shapes with $\delta_p\le8.00$ then still supply the Sgr~A$^*$ flare.

\begin{figure*}[t]
\includegraphics[width=0.75\textwidth]{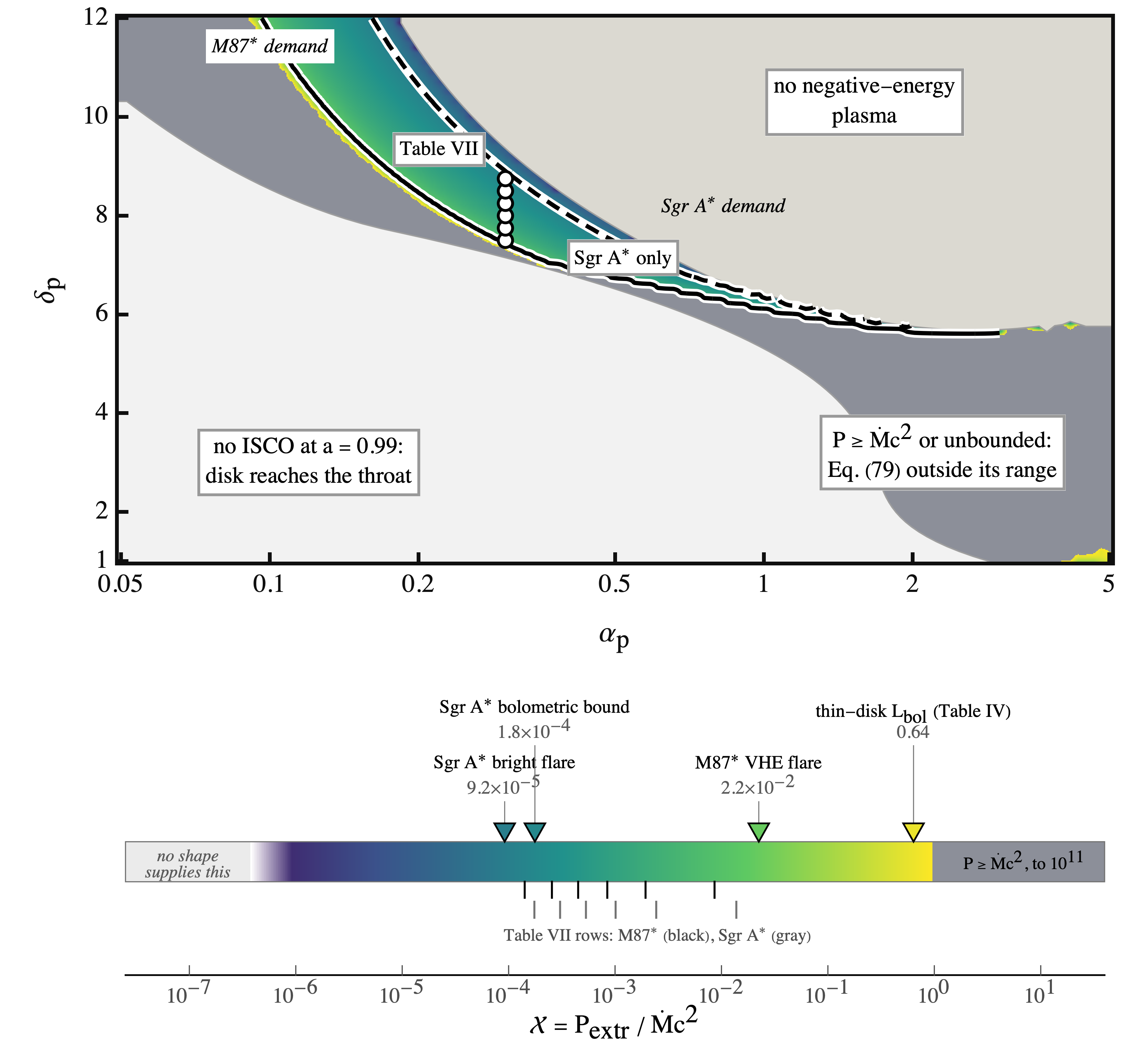}
\caption{\emph{Upper panel}: the plunging-region supply
$\mathcal{X}_{\max}(\alpha_p,\delta_p)$ of Eq.~\eqref{eq:plunging-X} at
$a=0.99$, $\sigma_0=100$, $\phi_c=50$, $U_{\rm in}=0.1$, $g=0.49$, on a
$128\times112$ grid, on one sequential color scale in $\log_{10}\mathcal{X}_{\max}$ from $10^{-7}$ to $1$. Heavy curves, haloed in white, are the level sets at the Sgr~A$^*$ (dashed) and M87$^*$ (solid) flare demands: neither flare is supplied where $\mathcal{X}_{\max}$ is below the dashed level, only Sgr~A$^*$ between the two levels, and both above the solid level. Near-white: no ISCO at
this spin, so no plunging region. Warm gray: no negative-energy plasma. Mid gray: {Eq.~(\ref{eq:w0_Mdot})} gives $P_{\rm extr}\ge\dot M_0c^2$, the adopted cut, or an unbounded power. The edges of the two light regions are the computed ISCO and negative-energy boundaries, and the color inside the band is interpolated between grid shapes. Open circles are the shapes of Table~VII. \emph{Lower panel}: supply and demand on one $\mathcal{X}$ axis. The colored block is the finite supply below $\mathcal{X}=1$ on the same scale, and serves as its key; its left end fades because that edge is set by the map window. Triangles are the demands; ticks below the block are the Table~VII rows, M87$^*$ at $a=0.99$ in black and Sgr~A$^*$ at $a=0.9999$ in gray.}
\label{fig:plunging-map}
\end{figure*}

We now follow the supply across the shape plane. Fig.~\ref{fig:plunging-map} repeats the construction of Fig.~\ref{fig:Xsupply} for the plunging region. It evaluates $\mathcal{X}_{\max}$ on a $128\times112$ grid over $0.05\le\alpha_p\le5$ and $1\le\delta_p\le12$ at $a=0.99$, and draws the two flare demands as its level sets. Below and to the left in the plane, circular orbits are stable down to the throat at this spin; the disk reaches the throat, and there is no
plunging region. Above and to the right, the plunging plasma never carries negative energy. Between them, finite supply lies in a narrow diagonal band, and Table~\ref{tab:CA_plunging} is a vertical cut through it.
Over most of the band, the verdict of Table~\ref{tab:plunging-VIII} holds: the Sgr~A$^*$ flare is supplied, and the M87$^*$ flare is not. Two thin edges differ. Along the upper edge, next to the region without negative-energy plasma, a sliver supplies neither. Along the lower edge, a strip one or two grid cells wide supplies both. That strip borders the zone in which Eq.~(\ref{eq:w0_Mdot}) loses control. Because $w_0\propto Q^{-2}$, the supply grows without bound wherever $Q\to0$, that is, where the radial field component, $B^{\hat r}\propto Q$, vanishes. In 1933 of the 3074 cells with finite supply, $\mathcal{X}_{\max}>1$, by up to eleven orders of magnitude. A supply above $\dot M_0c^2$ is not forbidden in itself, since the energy is drawn from the rotation of the spacetime, and magnetically arrested flows onto black holes reach about $1.4\,\dot M_0c^2$~\cite{Tchekhovskoy2011}.
Values this large are nonetheless unphysical, because they come from the divergence of $w_0$ at fixed flux, not from the extraction itself. The median $|Q(r_\star)|$ in those cells is $2.5\times10^{-6}$, against $0.11$ where $\mathcal{X}_{\max}<0.1$. These cells are drawn as a single zone in Fig.~\ref{fig:plunging-map}. They mark where Eq.~\eqref{eq:w0_Mdot} needs a regulator, such as a cap on $P_{\rm extr}$ at a fraction of $\dot M_0c^2$ or a floor on $|Q|$ taken from the flux profiles of magnetically arrested flows~\cite{Tchekhovskoy2011}.
The cut at $\mathcal{X}=1$ used in Fig.~\ref{fig:plunging-map} is such a choice, not a conservation limit. These cells are not a prediction. The M87$^*$ verdict in the adjacent strip is correspondingly not robust; the Sgr~A$^*$ verdict, set well inside the band, is.

Three approximations bound these statements. The escape criterion treats the plasmoids as ballistic test bodies leaving with the outflow velocity of \cite{ComissoAsenjo2021Reconnection}; a magnetized plasmoid continues to feel the field, so $r_{\rm esc}$ is a kinematic estimate. The area $\tilde A$ of Eq.~\eqref{eq:plunging-Q} is the order-of-magnitude cross-section of \cite{ComissoAsenjo2021Reconnection}, taken over $[r_0,\min(r_{\rm I},r_E)]$, which is wider
than the window. Restricting it to the window, $\tilde A=r_{\rm up}^2-r_{\rm esc}^2$, lowers $\mathcal{X}_{\max}$ by 11 percent
at $\delta_p=7.50$ and by 43 percent at $8.75$. The Sgr~A$^*$ margin at
$\delta_p=8.75$ then falls below unity, and the other five shapes still supply the flare. Every verdict within a factor of order unity of its demand is therefore uncertain by the area alone. And $\phi_c$ has no GRMHD calibration for a horizonless rotating spacetime. Through the factor $\phi_c^2$ it is the dominant uncertainty in every entry of Table~\ref{tab:plunging-VIII}, as it is in the field $B_0$ for the benchmarks of Sec.~\ref{sec:result}.

The other two parameters matter less. $\mathcal X$ is proportional to
$U_{\rm in}$; we take $U_{\rm in}=0.1$, of the order of the collisionless reconnection rate, and a collisional rate of order $0.01$~\cite{ComissoAsenjo2021Reconnection} would lower every entry by one decade, leaving only the two shapes with $\delta_p\le7.75$ above the Sgr~A$^*$ flare demand. The magnetization enters through $v_{\rm out}$ and $\epsilon_-^\infty$ as well as through the explicit $1/\sigma_0$, and the net dependence is weak and not monotonic. For $30\le\sigma_0\le1000$ the supply at $\delta_p=7.50$ stays within a factor of $1.8$ of its value at $\sigma_0=100$, which is close to its maximum, and $r_{\rm esc}$ moves by less than $2\times10^{-4}\,r_g$. No value of $\sigma_0$
in $[10,1000]$ supplies the M87$^*$ flare; all six shapes supply the Sgr~A$^*$ flare for $50\le\sigma_0\le300$; and for $\sigma_0\le20$ the shapes with $\delta_p\ge8.50$ extract no energy at all.


\section{CONCLUSION}\label{sec:con}
In this work, we have obtained several interesting results that have been discussed in various sections throughout the manuscript. Here, we conclude the important ones:
\begin{enumerate}
\item We investigated orbital dynamics, disk emission, and Energy extraction via Magnetic reconnection in the TWH, emphasizing the influence of redshift parameters $(\alpha_p,\delta_p)$. The location of inner stable circular orbits exhibits a non-trivial dependence on WH parameters as seen in Table.~\ref{tab:prograde_isco}. The resulting orbital structure establishes the geometric basis for examining both radiative properties of accretion flows and rotational energy. 
\item Using the thin accretion disk formalism, we examined the radial distributions of the emitted energy flux, disk temperature, and spectral luminosity with the rotating WH. These properties are sensitive to WH parameters; consequently, the WH geometry produces distinct thermal and radiative characteristics as seen in Fig.~\ref{fig:Flux}. In particular, for two different sources Sgr A$^*$ and M87 the peak spectral energy output $[ \nu L_{\nu}]_{\rm{max}}$ exhibits a variation of $[0.1735*10^{39} - 2.308*10^{39}]$ and $[0.1731*10^{43} - 2.308*10^{43}]$, respectively within the investigated domain, indicating the observable imprints on the thin-disk spectrum.
\item Further investigating the Magnetic reconnection mechanism, we first considered stable circular orbits. The efficiency near the WH throat for $(\alpha_p,\delta_p)=(1,1)$ was much higher than the KBH efficiency for the same mass in the extremal Kerr limit as seen in \ref{efficiency vs r}. Also, $\eta_{\rm{CA}}$ increasing monotonically with $\alpha_p$ while it decreases monotonically with $\delta_p$ as in Fig.~\ref{efficiency vs different para}. Table.~\ref{tab:CA_circular} shows that the efficiency $\eta_{\rm{CA}}>1$ which is $\sim77 \%$ of $\eta_{\rm{KBH}}$ in the extremal limit for given parameters. Meanwhile, $P_{\rm{extr}}$ is about $8 \%$ of $P^{KBH}_{\rm{extr}}$. Also, for $(\alpha_p,\delta_p)=(1,1)$ for extremal Kerr limit $\eta_{\rm{CA}}>\eta_{\rm{KBH}}$, but $P_{\rm{extr}}$ is $\sim80\%$. 
\item Extending the analysis to plunging plasma, the plasma radial velocity $U^{\rm{r}}=0$ near ISCO and attains a non-monotonic inward velocity, unlike KBH, which has a negative monotonic velocity\cite{Chen2024}. Notably, the reconnection efficiency $\eta$ and extracted power $P_{\rm{extr}}$ attain their maximum at different radii, demonstration higher efficiency don't necesarrily imply greater extracted power.  Efficiency $\eta>1$ with reconnection point $r_{\rm{X}}$ for these given parameter sets for the extremal Kerr limit in Fig.~\ref{Plunging orbit images}. Comparing the same sources in Table.~\ref{tab:CA_plunging}, for the near-Kerr extremal Limit the extracted power as compared to the calculated peak spectral luminosity is less than 2.5$\%$ and 4$\%$ for M87 and SgrA* respectively. Whereas the observed peak luminosity is around 2 orders of magnitude less than the calculated extracted power.

\item Among the astrophysical sources considered, Sgr A* with the typical X-ray flare luminosity of $10^{34}-10^{35}$ with magnetic field range of $(10\text{-}100G)$ in a constrained emission radius of  $6-10\,r_g$  provided the most direct test for near-horizon reconnection in Table~\ref{tab:v6}. M87* with estimated VHE luminosity of $(1.27\pm0.32)\times10^{42} \,\mathrm{erg\,s^{-1}}$ in a field range of $(1\text{-}30G)$ in Table~\ref{tab:scales}, provides a necessary benchmark in the high-mass regime. Cygnus $X\text{-}1$, with a peak X$-$ray Luminosity of $(1.1\text{-}2.6)\times10^{38}\,\mathrm{erg\,s^{-1}}$ extends the comparison to the stellar-mass system testing $M^2$ scaling, where PKS 2155-304 and 3C 279, with apparent luminosities of approximately $10^{47}$ and, $10^{49}$ extend the comparison to relativistic reconnection in Table~\ref{tab:scales}. Although the selected sources span an 8.5-order-of-magnitude range in mass, the emission location and relativistic beaming favor Sgr A* and M87* as primary benchmarks for near-throat reconnection.

\item  The adopted exotic-matter energy budget restricts the maximum dimensionless reconnection power to $\chi_{\rm{max}}= 1.22\times10^{-2}$ as $\alpha_p$ approaches 0, which imposes a limit approximately 24.5 times lower than the upper reference of the reconnection estimate alone. The minimum upstream magnetic fields required to account for the brightest X-ray flare of Sgr A* and the VHE flare of M87* are approximately $210\,G $and $217\,G$, respectively, exceeding their observational field ranges as seen in Fig.~\ref{fig:Xreq}. Nevertheless, a weaker upstream magnetic field substantially increases the reconnection demand ${\chi}_{\mathrm{req}}$ required to reproduce the observed luminosities, which remains the major systematic limitation for the observational comparison. 

\item In the absence of a Kerr-like extremal condition,  we derived a finite and geometry-dependent spin ceiling by requiring that the negative energy necessary to sustain the TWH does not exceed its ADM mass. Also, the smaller $\alpha_p$ and large $\delta_p$ favor the higher spin limit and asymptotic extractable power, where spin varies from $(a,\alpha_p,\delta_p)\in(0.183,3,1)-$ ($1.974,0.2,8)$ in Table~\ref{tab:v6} . For fixed geometrical and plasma parameters, the integrated exotic-matter energy $E_{\rm{exotic}}$ and $P_{\rm{extr}}$ having $a^2$ dependence, yield $P_{\rm{extr}}/E_{\rm{exotic}}=constant$ for higher $a$ limit. The constraint gives an independent criterion for observed luminosity without exceeding the exotic-matter budget.

\item  In one ADM mass budget, the typical Sgr A$^*$ at a magnetic field of 100$G$ is reproduced across 19 out of 20 sampled geometries, with only 20$\%$  of the prescribed energy budget or $\kappa_{\rm{req}}\simeq0.205$ in Table~\ref{tab:cut} ,  and the corresponding benchmark at $B_0=30G$ marginally exceeds permissible spin by $2.7\%$ within the parameter space, characterized by $\alpha_p\leq0.0906$ as seen in Fig.~\ref{fig:Xsupply} , whereas the remaining six benchmarks exceeded the supply cap of $1.22\times10^{-2}$ by $4.4 $ to $4.7\times10^4$.  In particular, the VHE flare of M87* at $1G$ requires the exotic matter energy of $5.6\times10^4 \,m_{\rm{ADM}}$ , indicating that even the relaxed exotic energy range cannot accommodate the observational demand.

\item In the near-throat analysis of the Plunging region, comparing with the preceding theoretical calculation in Table~\ref{Table:Sgr_M87_result} and \ref{tab:CA_plunging} reveals that $L_{\rm{bol}}$ exceeds the max extracted power $P_{\rm{extr}}$ by a factor of $74-4500$ across different parameter combinations. Also, the theoretically estimated $L_{\rm{bol}}$ exceeds its observational upper bound ($L_{\rm{bol}}/L_{\rm{bol}}^{obs}$) by approximately 3600 times, in Table~\ref{Table:Sgr_M87_result} and \ref{tab:scales} indicating the limitation of the thin disk approximation. Another favourable result for Sgr A* is that $(P_{\rm extr}^{\max}/L_{\rm bol}^{\rm obs}\simeq1.5\text{–}94)$ for Sgr A* and $(0.0063\text{-}0.384)$ for M87*. All six investigated parameter combinations provide sufficient power to account for the Sgr A* X-ray flare at the adopted accretion rate and unit radiative efficiency. Conversely, the predicted power falls short for M87* VHE luminosity demand by factors of $2.6-158$. 

\end{enumerate}

\section{Acknowledgement}
PS and HN acknowledge the support of the Anusandhan National Research Foundation (ANRF) through the Science and Engineering Research Board (SERB) Core Research Grant (Grant No. CRG/2023/008980).

We thank the authors of \cite{Wang:2026ltm} for a stimulating parallel study. We became aware of their work only while finalizing this manuscript, which appeared on arXiv after our results had been obtained and was completely unknown to us during the development of this project. However, as discussed in Sec. \ref{sec:Intro}, the two studies are complementary and address different parameter regimes and contexts.

\appendix

\section{Hamilton--Jacobi Formalism and Geodesic Equations}
\label{app:HJ}

The conserved specific energy $( \tilde{E})$ and specific angular momentum $( \tilde{L})$, associated with the temporal and axial symmetries of the spacetime, respectively, are given by
\begin{equation}
p_t = -\tilde{E} = g_{tt} \dot{t} + g_{t\phi} \dot{\phi}, \qquad
p_\phi = \tilde{L} = g_{t\phi} \dot{t} + g_{\phi\phi} \dot{\phi},
\label{eq:conserved}
\end{equation}
where $\dot{t}=\partial {t}/{\partial{\tau}}$. The radial dynamics can be obtained from the Hamilton-Jacobi formalism for a test particle of mass $\mu$, where the action is given as
\begin{equation}
    S = \frac{1}{2}\mu^2\tau + \mathcal{W}(x^\mu)
\end{equation} 
and the characteristic Hamiltonian function $\mathcal{W}(x^{\mu})$ is given as
\begin{equation}
     \mathcal{W} = -\tilde{E} t + \tilde{L}\phi + \mathcal{W}_r(r) + \mathcal{W}_\theta(\theta)
\end{equation}
The conjugate momenta $p_r = \partial_r \mathcal{W} = \mathcal{W}'_r$ and $p_\theta = \partial_\theta \mathcal{W} = \mathcal{W}'_\theta$ are obtained using the covariant Hamiltonian-Jacobi equation $-\mu^2 = g^{\mu\nu} (\partial_\mu \mathcal{W}) (\partial_\nu \mathcal{W})$, expanded over an orthogonal region,
\begin{equation}
    -\mu^2 = g^{tt}\tilde{E}^2 - 2g^{t\phi} \tilde{E} \tilde{L} + g^{\phi\phi}\tilde{L}^2 + g^{rr}(\mathcal{W}'_r)^2 + g^{\theta\theta}(\mathcal{W}'_\theta)^2
    \label{HJ equation expanded}
\end{equation}
{Applying separation of variables and equating Eq.~~\ref{HJ equation expanded}, the radial and polar parts are separated by introducing the Carter constant $Q$, and the polar and radial equations become,}
\begin{equation}
     \begin{aligned}
    (\mathcal{W}'_\theta)^2 &\equiv \mathcal{T}(\theta) = Q - \tilde{L}^2 \csc^2\theta, \\
    (\mathcal{W}'_r)^2 &\equiv \mathcal{Z}(r) = \frac{1}{g^{rr}} \bigg[ -\mu^2 - g^{tt}\tilde{E}^2 + 2g^{t\phi} \tilde{E} \tilde{L}\\
     &  \hspace{2cm}- g^{\phi\phi}\tilde{L}^2 -g^{\theta\theta}\mathcal{T}(\theta) \bigg].
\end{aligned}
 \end{equation}
Relating the four velocity coordinates with action momentum via $\dot{r} =g^{rr}p_r= g^{rr} \mathcal{W}'_r$, we obtain $(\dot{r})^2 = g_{rr}^{-1} \mathcal{ZZ}(r)$. Applying metric inversion identity between $(t,\phi)$ , we obtain $g_{rr}(\dot{r})^2$ as
\begin{equation}
\begin{aligned}
     g_{rr}(\dot{r})^2    & =V_{eff}(r) 
\end{aligned}
\end{equation}

which yields:
\begin{equation}
    V_{eff}(r) = -\mu^2 + \frac{\tilde{E}^2 g_{\phi\phi} + 2 \tilde{E} \tilde{L} g_{t\phi} +\tilde{L}^2 g_{tt}}{g_{t\phi}^2 - g_{tt}g_{\phi\phi}} - g^{\theta\theta}\mathcal{T}(\theta).
    \label{eqn: General effective potential equation}
\end{equation}

For equatorial plane motion,($\theta = \pi/2$, $\dot{\theta} = 0$, and $Q = 0$) eliminates the polar term ($\mathcal{T}(\theta) = 0$). Thus for stable circular orbits $(\dot{r}=0)$, the condition $V_{eff}(r)$ implies: 
\begin{equation}
    \tilde{E}^2 g_{\phi\phi} + 2 \tilde{E} \tilde{L} g_{t\phi} + \tilde{L}^2 g_{tt} = g_{t\phi}^2 - g_{tt}g_{\phi\phi}. \label{eq:Veff_zero}
\end{equation}
Using Keplerian angular velocity $\Omega_K = \dot{\phi}/\dot{t}$, the relation between conserved quantities in Eq.~\ref{eq:conserved} yields, 
\begin{equation}
    \tilde{L} = -\left( \frac{g_{t\phi} + \Omega_K g_{\phi\phi}}{g_{tt} + \Omega_K g_{t\phi}} \right) \tilde{E}. \label{eq:L_relation}
\end{equation}
For equatorial circular motion, the Keplerian angular velocity $\Omega_K$ in a stationary and axisymmetric spacetime becomes 
 \begin{equation}
    \Omega_K = \frac{-\partial_r g_{t\phi} \pm \sqrt{(\partial_r g_{t\phi})^2 - \partial_r g_{tt} \partial_r g_{\phi\phi}}}{\partial_r g_{\phi\phi}},
    \label{eqn:General Kepler velocity}
\end{equation}
where the $\pm$ sign corresponds to co-rotating and counter-rotating circular orbits, respectively. .Substituting Eq.~\eqref{eq:L_relation} into~\eqref{eq:Veff_zero} and factoring the metric determinant $(g_{t\phi}^2 - g_{tt}g_{\phi\phi})$,  the conserved energy becomes

\begin{equation}
\begin{aligned}
    \tilde{E} 
    &= \frac{-g_{tt}-\Omega_K g_{t\phi}}
    {\sqrt{-g_{tt}-2\Omega_K g_{t\phi}
    -g_{\phi\phi}\Omega_K^2}} \\
    &= \frac{\mathcal{N}^{2}+\omega\mathcal{Y}}
    {\sqrt{\mathcal{K}}}.
\end{aligned}
\label{eqn: conserved E and L specific}
\end{equation}
Using the relation given in Eq.~\eqref{eq:L_relation}, the conserved specific angular momentum reduces to
\begin{equation}
    \tilde{L}=\frac{\mathcal{Y}}{\sqrt{\mathcal{K}}}.
\end{equation}
Here, the  auxiliary functions $\mathcal{Y}(r)$ and $\mathcal{K}(r)$ are defined as
\begin{equation}
\label{eqn:aux func}
\begin{aligned}
    \mathcal{Y}(r)&\equiv r^{2}(\Omega_K-\omega),\\
    \mathcal{K}(r)&\equiv \mathcal{N}^{2}
    -r^{2}(\Omega_K-\omega)^{2}.
\end{aligned}
\end{equation}
These functions facilitate the subsequent analytical treatment of the thin-disk radiative flux.

\bibliographystyle{apsrev4-1}  
\bibliography{Bib}
\end{document}